\documentclass[draft]{agujournal2019}
\usepackage{url} %this package should fix any errors with URLs in refs.
\usepackage{lineno}
\usepackage{natbib} 
\usepackage[finalnew]{trackchanges}
\usepackage{soul}
\usepackage{amssymb}
\usepackage{amsmath}
\draftfalse

\journalname{JGR: Planets}

\begin{document}

%%%%%%%%%%%%%%%%%%%%%%%%%%%%%%%%%%%%%%%%%%%%%%%
%  TITLE
%
% (A title should be specific, informative, and brief. Use
% abbreviations only if they are defined in the abstract. Titles that
% start with general keywords then specific terms are optimized in
% searches)
%
%%%%%%%%%%%%%%%%%%%%%%%%%%%%%%%%%%%%%%%%%%%%%%%

% Example: \title{This is a test title}

\title{A new entry model for iron meteoroids: observational signatures and links to I-type micrometeorites}

%%%%%%%%%%%%%%%%%%%%%%%%%%%%%%%%%%%%%%%%%%%%%%%
%
%  AUTHORS AND AFFILIATIONS 
%
%%%%%%%%%%%%%%%%%%%%%%%%%%%%%%%%%%%%%%%%%%%%%%%

% Authors are individuals who have significantly contributed to the
% research and preparation of the article. Group authors are allowed, if
% each author in the group is separately identified in an appendix.)

% List authors by first name or initial followed by last name and
% separated by commas. Use \affil{} to number affiliations, and
% \thanks{} for author notes.
% Additional author notes should be indicated with \thanks{} (for
% example, for current addresses).

% Example: \authors{A. B. Author\affil{1}\thanks{Current address, Antartica}, B. C. Author\affil{2,3}, and D. E.
% Author\affil{3,4}\thanks{Also funded by Monsanto.}}

\authors{M.~Vovk\affil{1,2}, P.~G.~Brown\affil{1,2}, D.~Vida\affil{1,2}, M.~Campbell-Brown\affil{1,2}, Z.~Aubry\affil{1}, J.~Domagala-Tang\affil{1},  M.~Mazur\affil{1,2}}

%R.~L.~Dewsnap\affil{1},

% \affiliation{1}{First Affiliation}
% \affiliation{2}{Second Affiliation}
% \affiliation{3}{Third Affiliation}
% \affiliation{4}{Fourth Affiliation}

\affiliation{1}{Department of Physics and Astronomy, University of Western Ontario, 1151 Richmond Street, London, Ontario N6A 3K7, Canada}
\affiliation{2}{Institute for Earth and Space Exploration, University of Western Ontario, Perth Drive, London, Ontario N6A 5B8, Canada}
%(repeat as many times as is necessary)

% Corresponding author mailing address and e-mail address:

% (include name and email addresses of the corresponding author.  More
% than one corresponding author is allowed in this LaTeX file and for
% publication; but only one corresponding author is allowed in our
% editorial system.)

% Example: \correspondingauthor{First and Last Name}{email@address.edu}

\correspondingauthor{Maximilian Vovk}{mvovk@uwo.ca}

%%%%%%%%%%%%%%%%%%%%%%%%%%%%%%%%%%%%%%%%%%%%%%%
% KEY POINTS
%%%%%%%%%%%%%%%%%%%%%%%%%%%%%%%%%%%%%%%%%%%%%%%
%  List up to three key points (at least one is required)
%  Key Points summarize the main points and conclusions of the article
%  Each must be 140 characters or fewer with no special characters or punctuation and must be complete sentences

% Example:
% \begin{keypoints}
% \item	List up to three key points (at least one is required)
% \item	Key Points summarize the main points and conclusions of the article
% \item	Each must be 140 characters or fewer with no special characters or punctuation and must be complete sentences
% \end{keypoints}

\begin{keypoints}
\item High speed video and an erosion fragmentation model show that molten droplet shedding dominates light production for iron meteors.
\item Principal fits favor high bulk densities for millimeter scale iron rich meteoroids similar to I type micrometeorites but prior dependent.
\item This iron meteoroid population affects estimates of meteoroid mass influx, atmospheric metal supply, and spacecraft impact risk.
\end{keypoints}

%%%%%%%%%%%%%%%%%%%%%%%%%%%%%%%%%%%%%%%%%%%%%%%
%
%  ABSTRACT and PLAIN LANGUAGE SUMMARY
%
% A good Abstract will begin with a short description of the problem
% being addressed, briefly describe the new data or analyzes, then
% briefly states the main conclusion(s) and how they are supported and
% uncertainties.

% The Plain Language Summary should be written for a broad audience,
% including journalists and the science-interested public, that will not have 
% a background in your field.
%
% A Plain Language Summary is required in GRL, JGR: Planets, JGR: Biogeosciences,
% JGR: Oceans, G-Cubed, Reviews of Geophysics, and JAMES.
% see http://sharingscience.agu.org/creating-plain-language-summary/)
%
%%%%%%%%%%%%%%%%%%%%%%%%%%%%%%%%%%%%%%%%%%%%%%%

%% \begin{abstract} starts the second page

\begin{abstract}
% context heading (optional)
{The daily mass influx of extraterrestrial material to Earth remains poorly constrained because most models assume rocky, chondritic particles, even though many low-velocity meteors exhibit iron-dominated spectra and light curves characteristic of flash heating and droplet-spraying ablation.}

% aims heading (mandatory)
{We constrain the bulk density and composition of small iron-rich meteoroids and evaluate how this dense population fits into the meteoroid--micrometeorite cycle and influences mass-influx estimates, atmospheric metal chemistry, and spacecraft risk.}

% methods heading (mandatory)
{We analyze 15 iron candidates observed with the Canadian Automated Meteor Observatory (CAMO) mirror-tracking system and high-sensitivity Electron Multiplying CCD (EMCCD) cameras. Their trajectories, dynamics, and calibrated light curves are modeled with a droplet-spraying ablation model. Physical parameters are inferred by dynamic nested sampling, and meteoroid masses are constrained by thermal and energetic tests requiring complete melting before spraying.}

% results heading (mandatory)
{Our modeling reproduces the high-resolution observations, showing that efficient erosion and droplet shedding dominate the luminosity, while main-body ablation is minor. Posterior distributions in our dataset yield meteoroid masses of $6\cdot10^{-6}$--$4\cdot10^{-4}$~kg, sizes of 1--5~mm, and, under the physically motivated principal density prior, effective bulk densities clustering around $\sim\!5700_{-1400}^{+1700}$~kg\,m$^{-3}$. A broader-prior sensitivity test retains a population-level preference for dense solutions but shows that individual density estimates can be prior dependent. These principal-analysis densities exceed typical chondritic values but fall below pure iron, implying heterogeneous Fe-S-Ni composites and troilite--metal intergrowths. The inferred properties align with I-type micrometeorites and dense meteoritic inclusions, providing a direct dynamical link between iron meteors and material reaching Earth's surface.}

\end{abstract}

\section*{Plain Language Summary}
% Enter your Plain Language Summary here or delete this section.
% Here are instructions on writing a Plain Language Summary: 
% https://www.agu.org/Share-and-Advocate/Share/Community/Plain-language-summary

Every day, Earth is hit by tons of tiny pebble-sized particles, some of which produce visible meteors (“shooting stars”), yet we still don’t know precisely how much arrives or what it is made of. Most models assume these particles are rocky. However, many slow meteors look different: their light and colors indicate they are iron-rich and behave more like hot, spraying droplets than fragmenting stones.

We study 15 of these iron-rich meteors. Using a tracking system and very sensitive cameras, we measure their trajectories and how their brightness changes over time. We then run simulations to match the observations, \change{testing droplet-shedding}{that include droplet shedding} during flight. This lets us estimate size, mass, and density.

We find that these millimeter-sized meteoroids, with masses ranging from a few to a few hundred milligrams, are extremely dense, about twice the density \change{of typical rocky meteorites}{usually assumed for rocky meteoroids} and consistent with an iron-rich, metal-like mixture. Their inferred densities \change{match}{are similar to those of} rare iron-rich cosmic dust grains collected on Earth, linking bright iron meteors in the sky to particles that reach the ground. This hidden population could alter estimates of extraterrestrial mass influx, metal delivery to the upper atmosphere, and impact risk to satellites and spacecraft.

%%%%%%%%%%%%%%%%%%%%%%%%%%%%%%%%%%%%%%%%%%%%%%%
%
%  BODY TEXT
%
%%%%%%%%%%%%%%%%%%%%%%%%%%%%%%%%%%%%%%%%%%%%%%%

%%% Suggested section heads:
% \section{Introduction}
%
% The main text should start with an introduction. Except for short
% manuscripts (such as comments and replies), the text should be divided
% into sections, each with its own heading.

% Headings should be sentence fragments and do not begin with a
% lowercase letter or number. Examples of good headings are:

% \section{Materials and Methods}
% Here is text on Materials and Methods.
%
% \subsection{A descriptive heading about methods}
% More about Methods.
%
% \section{Data} (Or section title might be a descriptive heading about data)
%
% \section{Results} (Or section title might be a descriptive heading about the
% results)
%
% \section{Conclusions}

%Text here ===>>>

\section{Introduction}

\change{Estimates}{Published estimates} of the daily mass influx of extraterrestrial material to Earth \change{remain uncertain by nearly two orders of magnitude, with values ranging from 5 to 300~t,d$^{-1}$}{span a wide range, from about 5 to 300~t~d$^{-1}$ depending on the observational or modeling method used} \citep{Plane2012}. Most influx models implicitly assume that this material is dominated by rocky, chondritic compositions, with bulk densities of $\sim\!2800$~kg\,m$^{-3}$ and CI-like chemistry across all sizes. In contrast, growing observational \citep{Campbell-Brown_2015, Vojacek2017, Mills2021} and in-situ impact evidence \citep{kearsley2024cosmic} suggests that \change{a substantial population of dense, Fe-bearing meteoroids increases in number near the meteoroid mass influx peak}{dense, Fe-bearing meteoroids become increasingly common near the peak of the meteoroid mass influx}. Such an iron-rich population has so far been \change{ignored}{neglected} in influx models.

At the low entry speeds ($v \lesssim 20$~km\,s$^{-1}$) that dominate the mass input to Earth \citep{Carrillo-Sanchez_2016}, \change{recent spectral surveys find that among mm to cm-sized meteoroids more than 20\% exhibit spectra dominated by Fe lines}{iron-rich meteoroids appear to make up a non-negligible fraction of the incoming population. Recent spectral surveys show that 3.6\% of cm- and dm-sized fireballs have spectra dominated by Fe lines} \citep{Vojacek2020}, while \citet{Mills2021} \add{found that about 20\% of smaller mm-sized meteoroids with velocities below 15~km\,s$^{-1}$ were iron meteoroids}.  \remove{Spacecraft in-situ measurements independently support this picture: hypervelocity impact analyzes of the returned Hubble Space Telescope radiator surface indicate that nearly 90\% of craters larger than 50~$\mu$m were produced by micrometeoroids of asteroidal origin, dominated by Mg- and Fe-rich silicates, iron sulfides, and metallic Fe–Ni grains . Together, these studies point to a dynamically and chemically important reservoir of Fe-rich meteoroids at small sizes, especially at the entry speeds most relevant for Earth’s meteoroid mass balance.}%\citep{kearsley2024cosmic}

Despite this, the physical properties and composition of small iron-rich meteoroids remain poorly constrained. Most existing constraints rely on indirect arguments or assume end-member compositions such as pure iron (bulk density $\sim\!7800$~kg\,m$^{-3}$). Stratospheric micrometeorites show the presence \add{of }heterogeneous Fe–S–Ni composites and troilite-rich material ranging from 4700 to 7100~kg\,m$^{-3}$ \citep{love_densities_1994}\add{. Recovered I-type micrometeorites on Earth are commonly found in oxidized form, largely composed of w\"ustite $\mathrm{FeO}$ and magnetite $\mathrm{Fe_3O_4}$ }\citep{genge2008classification}, and deep-sea I-type \change{micrometeorites collections}{micrometeorite collections} reveal similar bulk densities ranging from 4200 to 5900~kg\,m$^{-3}$ \citep{feng_internal_2005}. However, a direct \change{linkage}{link} between these particles and iron meteoroids observed in the atmosphere has not yet been quantitatively established.

%In particular, there has been no systematic survey in which the physical properties of mm-sized Fe-rich meteoroids are inverted from high-resolution meteor observations using a physically consistent ablation framework.

The likely origins of these Fe-rich meteoroids connect them to the long-term collisional evolution of the inner Solar System. \change{Carbonaceous and ordinary chondrites dominate the main belt and contain metal- and sulfide-rich chondrules, some reaching millimeter scales }{Chondrites contain metal- and sulfide-rich components, including large nodules that can reach mm to cm scales }\citep{rubin_formation_1999}. Over Gyr timescales, we expect collisional fragmentation and comminution \citep{herzog1999isotopic} to preferentially preserve these refractory, mechanically robust phases, while more fragile silicate matrices are progressively destroyed. Dense Fe-bearing grains can then evolve via Poynting–Robertson drag onto near-circular Earth-crossing orbits. \change{Similar Fe-rich phases have been detected in Wild~2 dust returned by Stardust}{Cometary material also contains rare Fe-rich phases, for example in Stardust track 98 (Heiiji) from comet Wild~2, although these are micron-sized particles and less directly applicable to the mm-sized meteoroid population} \citep{iida_threedimensional_2010}\change{, and iron meteoroids with strong Fe lines are observed on both asteroidal and cometary orbits. This suggests a common origin in collisionally processed fragments from both the asteroid belt and cometary reservoirs, reflecting wide spread radial mixing in the early solar nebula of iron rich material}{. Meteors with strong Fe lines are found mainly on asteroidal orbits, with a small fraction on cometary orbits} \citep{Vojacek2020,Mills2021}.

Characterizing this Fe-rich meteoroid population has implications beyond meteoritics. Dense projectiles deliver larger momentum and penetrate spacecraft shielding more deeply than lower-density grains of the same mass \citep{Christiansen2001,moorhead2020nasa}, affecting risk estimates for satellites and crewed spacecraft. In Earth’s atmosphere, the composition and density of incoming meteoroids govern ablation heights, metal injection profiles, and the resulting mesospheric chemistry \citep{helmer1998model,Plane2003_earthlayersMeteors}. Because many chemistry and influx models assume chondritic abundances, underestimating the Fe-rich fraction could bias total mass influxes and metal partitioning between the atmosphere, surface, and oceans \citep{Johnson2001_meteorOceanOrganism}.

In this work, we present the first comprehensive survey of mm-sized Fe-rich meteoroids whose physical properties are constrained directly from \add{meteor observations with} ultra-high temporal and spatial \change{meteor observations}{resolution}\add{. Our goal is to reproduce the sudden light-curve onset of iron meteors and infer the required material properties}. We extend the erosion–fragmentation model of \citet{borovivcka2007atmospheric} using the physically consistent ablation framework of \citet{Capek2019spraying_ablation} to model the entry of iron-rich meteoroids.\add{ Because these objects lie in the small-meteoroid regime, their luminous flight is expected to occur mainly in the free-molecular to transition-flow regime rather than the continuum-flow regime of larger bodies.}

%By fitting their observed light curves and dynamics, we infer bulk densities of order $\sim\!5700_{-1400}^{+1700}$~kg\,m$^{-3}$, consistent with heterogeneous Fe–S–Ni composites and troilite-rich material, rather than pure metallic iron. These results establish a direct compositional and density link between atmospheric iron meteoroids and I-type micrometeorites, provide an orbital context for this material, and refine the bulk-density and compositional priors that should be used in models of extraterrestrial mass influx and spacecraft impact risk.

%Our model is tested on a statistically significant set of low-speed meteors, where the fraction of iron-rich candidates is highest. We aim to constrain the bulk density and fragmentation parameters of these meteoroids and discuss the implications for spacecraft design, atmospheric modeling, and global biogeochemical cycles.

% In this paper, we revisit our forecast for the 2025 Draconids to improve the robustness of our earlier prediction. For this purpose, we employed three independent models to simulate the shower's expected behaviour in October 2025 (cf. Section~\ref{sec:models}). These models were calibrated on updated observations of the Draconids, including revised meteor rates of past outbursts and new measurements of the shower's activity in 2018–2024 (cf. Section~\ref{sec:observations}). The results of our updated forecasts are presented in Section~\ref{sec:results}.

\section{Methods}\label{sec:iron_model}

All events were recorded using a combination of high-sensitivity Electron Multiplying Charge-Coupled Device (EMCCD) cameras \citep{Gural2022EMCCD} and the Canadian Automated Meteor Observatory (CAMO) mirror-tracking system, enabling precise trajectory, velocity, light curve and wake measurements essential for physical modeling \citep{vida2020new, Vida2021}. For a subset of these events, spectra were also available \citep{mazur2024camo}. We analyzed a sample of 15 iron-meteor candidates, all of which were reprocessed using the Automated Streak and Trajectory Retrieval Algorithm (ASTRA) implemented within the Raspberry Pi Meteor Station (RMS) software library \citep{Vida_2021_GMN}. ASTRA \change{employs}{uses advanced global optimization methods to fit} a moving \add{2D} Gaussian \change{approach}{ model to meteor segments in each video frame,} \add{dynamically} refining the position of the meteor leading edge \change{and to dynamically define the extraction mask along the trajectory}{using the complete track}, resulting in improved \change{centroiding}{meteor position estimates} and a more robust determination of the meteor light curve. %(Domagala-Tang et \change{A}{a}l. (in preparation)).

These 15 meteors exhibited either observable characteristics consistent with iron-rich composition or showed strong Fe spectral lines. Candidate selection was guided by the criteria defined in \citet{Capek2019spraying_ablation}. \add{For meteors where only EMCCD data were available (i.e. having no CAMO spectra), we relied solely on light-curve and trajectory observables and applied the following thresholds}:

%\citet{Mills2021}, which include low beginning heights, short trails, and early onset lightcurves. In addition to these photometric indicators, we include five events for which high-quality spectral data were available and confirmed strong Fe emission features. These are summarized in ~\ref{sec:iron_candidates}.

%\subsection{Iron Candidate Selection}\label{sec:iron_candidates}

%In the selection process of iron-rich meteoroid candidates we used trajectory and photometric filters, following the criteria given in \citet{Capek2019spraying_ablation}.\add{For meteors where only EMCCD data were available (ie having no CAMO spectra), we relied solely on light-curve and trajectory observables and applied the following thresholds}:

\begin{itemize}
    \item Light curve characterized by \remove{absolute magnitudes at beginning, peak, and end, with}\add{a sudden onset, i.e. }the peak position parameter $F \leq 0.31$ (where $F$ is the fractional height along the trajectory at which peak brightness occurs).
    \item Trail length $< 16$~km. Compared to the original cutoff in \citet{Capek2019spraying_ablation}, we increased the maximum trail length by 7 km\add{ to adjust to the characteristics of our sensor}, as this parameter is sensitive to the precise first and last detection points of the meteor, as well as to camera sensitivity.
    \item Erosion energy per unit cross-sectional area $E_{\text{s}} > 4$~MJ\,m$^{-2}$, measured from 180 km down to the altitude of first detection \citep{vojacek2019}.
\end{itemize}

\change{In addition, six candidate meteors have been identified that have been}{Six of the 15 meteors were also} observed by the CAMO spectral system \citep{mazur2024camo}\change{ and where}{; in all six,} the Fe emission line was stronger than both \change{Mg and Na,}{the Mg and Na lines,} i.e. Fe was the dominant species in the spectrum. \add{For these events, the requirement for Fe-dominated line emission superseded the photometric and dynamical filters above.} These spectrally confirmed meteors form the best-constrained subset, as they provide both photometric and compositional information. \add{Note that in many of our low-speed events, the Mg line at 518 nm is visibly obscured or polluted by the strong iron line at 516 nm, an effect noted by} \citet{borovivcka2005survey} \add{which they interpreted as wake contamination. The Mg line intensities in Table~\ref{tab:iron_candidates} are therefore likely overestimated for many events. } Our spectral measurements constrain the relative Fe, Mg, and Na emission but do not provide a useful direct constraint on Si. Consequently, Si-bearing or otherwise spectrally weak components may be present even when Fe dominates the observed spectrum. \change{The list of observables and spectral properties of meteors used in our analysis is shown in Table \ref{tab:iron_candidates}.}{Table~\ref{tab:iron_candidates} lists the observables and spectral properties of all 15 meteors.} \remove{When CAMO spectral data were available, the requirement for Fe-dominated line emission superseded the above photometric/dynamic filters.}

\begin{table*}[h!]
\centering
\caption{EMCCD photometric and CAMO spectral parameters of all 15 iron-rich meteors used in our study. 
For events with CAMO spectra, the columns Fe, Mg, and Na report relative line intensities measured from background-subtracted spectra; while the absolute values carry non-negligible uncertainty, the listed line strengths are statistically significant and not consistent with noise. 
The notation n.d. indicates cases without spectral coverage.}
\label{tab:iron_candidates}
\begin{tabular}{lcccccc}
\hline
Meteor & $E_{\text{s}}$ (MJ\,m$^{-2}$) & F & Length (km) & Fe & Mg & Na \\
\hline
20251114\_090102 & 6.30   & 0.14 & 29.32 & 0.932 & 0.052 & 0.025 \\
20240713\_031407 & 15.38  & 0.29 & 10.26 & 0.760 & 0.230 & 0.010 \\
20240712\_032806 & 17.13  & 0.30 & 4.43  & 0.927 & 0     & 0.073 \\
20240503\_032805 & 13.72  & 0.36 & 4.87  & 0.707 & 0.293 & 0     \\
20231215\_003736 & 9.34   & 0.33 & 9.15  & 0.645 & 0.258 & 0.097 \\
20230919\_034159 & 8.45   & 0.11 & 12.46 & 0.749 & 0.251 & 0     \\
20230720\_025144 & 18.72  & 0.08 & 8.84  & n.d. & n.d. & n.d. \\
20210813\_022604 & 13.74  & 0.13 & 15.64 & n.d. & n.d. & n.d. \\
20210704\_080241 & 14.21  & 0.24 & 10.69 & n.d. & n.d. & n.d. \\
20210314\_052208 & 11.68  & 0.27 & 15.20 & n.d. & n.d. & n.d. \\
20201012\_071622 & 11.92  & 0.31 & 4.19  & n.d. & n.d. & n.d. \\
20200819\_045737 & 15.19  & 0.19 & 7.48  & n.d. & n.d. & n.d. \\
20200818\_050224 & 8.85   & 0.04 & 9.70  & n.d. & n.d. & n.d. \\
20190704\_072615 & 5.38   & 0.29 & 12.37 & n.d. & n.d. & n.d. \\
20181231\_023918 & 11.03  & 0.29 & 5.62  & n.d. & n.d. & n.d. \\
\hline
\end{tabular}
\end{table*}

\add{We developed a new model to estimate the physical characteristics of the detected iron meteoroids.} Our approach draws upon two complementary meteoroid ablation models: the erosion-based fragmentation model of \citet{borovivcka2007atmospheric} and the droplet-spraying ablation model of \citet{Capek2019spraying_ablation}. \add{Both are semi-empirical, physically motivated frameworks for reproducing meteor luminosity and dynamics rather than first-principles descriptions of a single flow regime. }Both describe the same physical transition: mass loss through release of fragments or droplets after thermal ablation is triggered. %ejection of iron-rich meteoroids after surface melting, via fragmentation or droplet ejection.

In the erosion model of \citet{borovivcka2007atmospheric}, the meteoroid begins to fragment at a certain erosion height $h_e$. Rather than sudden disruption, the body undergoes quasi-continuous grain shedding. The total mass loss rate from ablation and erosion is:
\begin{equation}
    \frac{dm}{dt} = \left( \frac{dm}{dt} \right)_{\mathrm{ablation}} + \left( \frac{dm}{dt} \right)_{\mathrm{erosion}},
\end{equation}
% with the erosion term parameterized as:
% \begin{equation}
%     \left( \frac{dm}{dt} \right)_{\mathrm{erosion}} = -K \eta m^{2/3} \rho v^3,
% \end{equation}
% where $\eta$ is the erosion coefficient, $m$ the remaining mass, $\rho$ the bulk density, and $v$ the speed. The released grains are distributed according to a size spectrum and subsequently ablate independently, contributing to the total luminosity. The light curve in this model shows a steep rise once erosion begins, followed by a peak shortly before the end of the erosion phase—remarkably similar to iron meteor observations.

\noindent where the ablation coefficient $\sigma$ drives the $\left( \frac{dm}{dt} \right)_{\mathrm{ablation}}$ term and the erosion coefficient $\eta$ drives the $\left( \frac{dm}{dt} \right)_{\mathrm{erosion}}$ term. \add{In the \citet{borovivcka2007atmospheric} formalism, }the released grains are distributed according to a power law distribution (based on a mass index $s$) and subsequently ablate independently, contributing to the total luminosity. In principle, strong release of fragments under this formalism can be used to model a steep rise in the light curve,\add{ and nominally reproduce the observed characteristics of} meteors with strong iron lines. However, molten droplets released during iron meteoroid ablation do not follow a \change{Gamma}{power law} mass distribution as is usually assumed for solid material. %gamma

\citet{Capek2019spraying_ablation} explicitly examine the physical processes leading to iron droplet spraying and adopt a model whereby material is removed through aerodynamic melting and droplet ejection once the meteoroid reaches the fusion temperature of iron ($T_f = 1811$~K). At this threshold, molten iron is shed as droplets following a Nukiyama–Tanasawa distribution \citep{semiao1996spray}; each droplet then ablates and contributes to the observed luminosity. The mass loss rate is given by:
\begin{equation} \label{eq:iron_mass_loss}
    \frac{dm}{dt} = \frac{1}{\ell_f} \left\{ \frac{1}{8} \Lambda \rho_a v^3 - \left[\epsilon \sigma_B (T_f^4 - T_a^4) + K \left. \frac{\partial T}{\partial r} \right|_{r=R} \right] \right\},
\end{equation}
where $\ell_f$ is the latent heat of fusion (247~kJ\,kg$^{-1}$ for iron), $\Lambda$ is the convective heat-transfer coefficient, $\rho_a$ is the atmospheric density, $v$ is the meteoroid velocity, $\epsilon$ is the surface emissivity, $\sigma_B = 5.6697 \times 10^{-8}$~W\,m$^{-2}$\, K$^{-4}$ is the Stefan–Boltzmann constant, $T_f$ is the fusion (melting) temperature of the material, $T_a$ is the ambient atmospheric temperature, $K$ is the thermal conductivity (which varies from 80~W\,m$^{-1}$\,K$^{-1}$ at room temperature to 30~W\,m$^{-1}$\,K$^{-1}$ at the melting temperature of iron), and $\left.\frac{\partial T}{\partial r}\right|_{r=R}$ is the radial temperature gradient at the surface. This equation balances incoming kinetic energy with radiative and conductive losses. Excess energy melts the surface, enabling liquid-phase shedding. 

\remove{Both the solid particle erosion and liquid melt drop release models ultimately describe a mass loss process and a loss of surface layers. }\change{We developed a novel approach where we modify the original erosion model by allowing a release of droplets}{We combine the two approaches by modifying the original erosion model to release droplets} whose sizes follow a Nukiyama–Tanasawa distribution \citep{Capek2019spraying_ablation}, while keeping the rest of the model functionally intact, with the following changes and caveats:
\begin{itemize}
    \item Compared to chondritic objects, a 100$\times$ higher erosion coefficient $\eta$ is required to match the amount of droplets released by iron meteoroids during melting;
    
    \item Our assumptions for the drag coefficient $\Gamma = 1$ and the heat transfer coefficient $\Lambda = 1$ are identical to those in \citet{borovivcka2007atmospheric} and are valid for mm-sized iron meteoroids where drag and heat transfer do not vary drastically;

    % \item Oxidation is assumed to remain subdominant to ablation at the observed heights (\(\sim 70\)--90 km), consistent with the low pressure and the liquid iron droplet results \citep{goursat1973kinetics,Capek2019spraying_ablation}.

    \item The greatest driver of uncertainty is the luminous efficiency of iron meteoroids. To explore the range of possible physical solutions, we adopt three luminous efficiency values from the literature: the lower bound \(\tau=0.08\%\), nominal value \(\tau=0.3\%\), and the upper bound \(\tau=3\%\) of luminous efficiencies found by \citet{Capek2019spraying_ablation}. The nominal value roughly matches the luminous efficiencies of non-iron objects \citep{vida2024first}, while the upper bound is consistent with the empirical values reported by \citet{ayers1970photographic} as part of a project which used calibrated re-entering iron meteors.\add{ These three values span the range consistent with previous studies.}

    \item A Gamma-like (Nukiyama–Tanasawa) distribution is adopted for droplet diameters, following \citet{semiao1996spray} and \citet{Capek2019spraying_ablation}. For ease of interpretation, we modify the mathematical formalism in our implementation so that the distribution parameters closely mimic the usual range of power-law distribution values, as described in Section~\ref{sec:iron_mass_index}.    
    
    \item Unlike \citet{Capek2019spraying_ablation}, we leave the ablation coefficient $\sigma$ a free parameter that is directly fit to data.
\end{itemize}

From a physical standpoint, the heating trigger used in Čapek’s model (onset of surface melting) is functionally equivalent to the \change{onset of erosion height}{erosion onset height} in Borovička’s model. \change{The only difference is that the trigger}{In our model, however, this} height is not computed \change{using physical assumptions, but is directly inverted from}{from physical assumptions but inverted directly from the} observations. Due to the very sharp increase in the light curve at the onset, this point can be robustly measured in our dataset.

\add{Millimeter-sized meteoroids are expected to approach near-isothermal conditions rapidly. Physically, this implies that the entire body reaches the melting temperature at once (the object is effectively flash-heated) and that mass loss proceeds by rapid shedding of the whole mass as liquid droplets. Thus, while oxidation and crust formation may become important for larger or longer-lived bodies, they are not expected to control the observed behavior of the fully ablating mm-sized iron-rich meteoroids} \citep{Capek2019spraying_ablation}. \remove{In this work we use the temperature predictions of the ablation model to empirically measure the most physically appropriate luminous-efficiency values on an event-by-event basis, favoring solutions for total meteoroid mass that reach the iron fusion temperature at the altitude where the dominant mass loss occurs and where droplet release is inferred.}

% Once the fusion temperature is reached and melting begins, the transition to mass shedding occurs rapidly. For millimeter-scale iron meteoroids, their meteor lasts a second or less, and the thermal timescale is short enough that the details of parameters such as emissivity, conductivity, or internal temperature gradients become negligible. The dominant effect becomes the rapid conversion of kinetic energy into melting, followed by exhaustive mass loss via droplet formation.

\subsection{Discretization of a Gamma-like Mass Distribution}\label{sec:iron_mass_index}

Following the approach of \citet{Capek2019spraying_ablation}, we model the distribution of diameters of ejected droplets using a Gamma-like function defined by \citet{semiao1996spray}. \change{However, we do not use the Eq. \ref{eq:iron_mass_loss} mass loss, but we simply sample}{Instead of the mass-loss rate of Equation~\ref{eq:iron_mass_loss}, however, we sample droplet} diameters and convert them \change{into mass}{to masses} using the assumed droplet \change{density to adapt them into}{density, so that the droplets can be used directly in} the erosion model. This section describes \change{this novel}{the} formalism.

%However, it is important to note that, as in \citet{Capek2019spraying_ablation}, we did not include more advanced fluid dynamic models such as those proposed by \citet{girin2017hydrodynamic,girin2019hydrodynamic}. 
% Currently, our implementation assumes a fixed-size distribution dependent on mass index $s$ and the upper $m_u$ and lower $m_l$ erosion mass, which is sufficient for approximating iron meteoroid ablation events. Nonetheless, for our purposes of erosion simulation and to retain comparability with the quasi-continuous fragmentation approach used by \citet{borovivcka2007atmospheric}, this method is appropriate. %  but lacks the dynamic realism of Girin’s theory

\subsubsection{Droplet Mass Distribution}

The distribution of the number of droplets $N$ for a given diameter $D$ follows the relation

\begin{equation}
    dN = \frac{3D^2}{\left(D_{\text{dr}} \cdot \Gamma(5/3)\right)^3} \exp\left(-\frac{D^3}{\left(D_{\text{dr}} \cdot \Gamma(5/3)\right)^3}\right)dD,
\end{equation}

\noindent where $D_{\text{dr}}$ is the mass-mean droplet diameter and $\Gamma$ is the gamma function.

Each droplet is assumed to be spherical, with mass given by:
\begin{equation}
    m = \frac{\pi}{6} \rho_g D^3,
\end{equation}
where $\rho_g$ is the droplet density. To express the distribution in mass space, we apply a change of variables
\begin{equation}
    \frac{dN}{dm} = \frac{dN}{dD} \cdot \left| \frac{dD}{dm} \right|,
\end{equation}
\noindent with
\begin{equation}
    D(m) = \left( \frac{6m}{\pi \rho_g} \right)^{1/3}, \quad \text{and} \quad \frac{dD}{dm} = \frac{1}{3} \left(\frac{6}{\pi \rho_g}\right)^{1/3} m^{-2/3}.
\end{equation}

This leads to the droplet mass distribution:

\begin{equation} %n(m)
    n(m) = \frac{3 D(m)^2}{\left(D_{\text{dr}} \cdot \Gamma(5/3)\right)^3} \exp\left(-\frac{D(m)^3}{\left(D_{\text{dr}} \cdot \Gamma(5/3)\right)^3}\right) \cdot \frac{1}{3} \left(\frac{6}{\pi \rho_g}\right)^{1/3} \cdot m^{-2/3}.
\end{equation}

Our model\add{ implementation, based on the erosion model,} requires droplets of discrete mass and a limited range of masses. To discretize the function, we divide the mass range $[m_{l}, m_{u}]$ into logarithmically spaced bins with 10 per order of magnitude, following the approach of \citet{borovivcka2007atmospheric}. The expected number of grains per bin is computed as $n(m_i) \Delta m_i$, and the distribution is scaled to match the total eroded mass:
\begin{equation}
    \sum_i n(m_i) \, m_i \Delta m_i = M_{\text{eroded}}.
\end{equation}
To avoid any virtual mass loss, we round the number of grains in each bin to integers by shifting partial leftover masses from larger bins into additional grains in smaller bins \citep{vida2023direct}.

\subsubsection{Mean Mass from Power-law}

To ensure that the Gamma-like distribution used in our simulations does not require major conceptual changes in the numerical model, we keep the concept of the mass index as a descriptor of the most frequent mass bin in the sampled distribution. Traditionally, a power-law mass distribution is given in the form:

\begin{equation}
\frac{dN}{dm} \propto m^{-s},
\end{equation}

\noindent where \( s \) is the differential mass index, and \( m \in [m_{l}, m_{u}] \), the lower and upper grain/droplet masses, respectively. 

For the Gamma-like distribution, we define the first moment per unit mass \( \langle m \rangle \) as:

\begin{equation}\label{integral_tosolve}
\langle m \rangle = \frac{\int_{m_{l}}^{m_{u}} m \cdot m^{-s_{\Gamma}} \, dm}{\int_{m_{l}}^{m_{u}} m^{-s_{\Gamma}} \, dm}.
\end{equation}

\noindent where $s_{\Gamma}$ is the droplet \add{``equivalent''} mass index. \change{Simply put, this formulation maps the mean mass as a scaled ratio between the minimum and maximum droplet mass.}{In other words, $s_{\Gamma}$ sets where the mean droplet mass lies between $m_l$ and $m_u$.} Mimicking the \add{power-law} mass index, higher values of the droplet mass index mean that the droplet distribution is dominated by smaller particles, and vice versa. Figure~\ref{fig:gamma_vs_powerlaw_2025_nodes} shows an example that compares our droplet distribution to the power-law distribution using the same grain/droplet mass ranges and equivalent values of the distribution indices.

The integrals in Equation~\ref{integral_tosolve} yield analytical solutions, depending on the value of the droplet mass index $s_{\Gamma}$. These are:

\begin{equation} \label{integanla}
    \langle m \rangle = 
    \begin{cases}
        \displaystyle \frac{m_{u} - m_{l}}{\ln(m_{u}/m_{l})}, & \text{if } s_{\Gamma} = 1 \\[1.2em]
        \displaystyle \frac{\ln(m_{u}/m_{l})}{(1/m_{l}) - (1/m_{u})}, & \text{if } s_{\Gamma} = 2 \\[1.2em]
        \displaystyle \frac{(m_{u}^{2 - s_{\Gamma}} - m_{l}^{2 - s_{\Gamma}}) / (2 - s_{\Gamma})}{(m_{u}^{1 - s_{\Gamma}} - m_{l}^{1 - s_{\Gamma}}) / (1 - s_{\Gamma})}, & \text{otherwise}
    \end{cases}
\end{equation}

\add{The mean mass then sets the representative diameter $D_{\text{dr}}$ of the Gamma-like distribution, assuming spherical droplets of density $\rho_g$:}
\begin{equation}
D_{\text{dr}} = \left( \frac{6 \langle m \rangle}{\pi \rho_g} \right)^{1/3}.
\end{equation}

\add{In summary, this formalism keeps the entire framework of the} \citet{borovivcka2007atmospheric} \add{erosion model intact: the droplet mass distribution based on Gamma-distributed diameters is a drop-in replacement for the power-law grain mass distribution and requires no other changes or physical assumptions.}

% Once the mean mass \( \langle m \rangle \) is known, it is converted into a representative diameter \( D_{\text{dr}} \) assuming spherical particles of fixed density \( \rho_g \), via:

% \begin{equation}
% D_{\text{dr}} = \left( \frac{6 \langle m \rangle}{\pi \rho_g} \right)^{1/3}.
% \end{equation}

% This makes the two distributions directly comparable in both shape and integrated physical properties, such as total eroded mass and fragment abundance. With this we can now by changing the mass index $s$ modifying the Gamma like distribution as shown in Figure \ref{fig:gamma_vs_powerlaw}.

% \begin{figure}[!ht]
%  \centering
%     %\includegraphics[width=0.48\linewidth]{Figures/gamma_distribution_fragment_counts_s1.0-1.75.png}
%     \includegraphics[width=0.7\linewidth]{Figures/gamma_distribution_fragment_counts_s1.5-2.5.png}
%    \caption{Comparison of Gamma-like and power-law fragment distributions across mass indices for limiting mass $10^{-11}$ and $10^{-8}$ kg.}
% \label{fig:gamma_vs_powerlaw}
% \end{figure}

\subsection{Ablation vs. Melting: Implications for the Initial Light Curve}\label{sec:models_main_&_fragm}

Iron-rich meteoroids exhibit atmospheric entry dynamics distinct from typical stony bodies. Due to their high enthalpy of vaporization and high thermal conductivity, these objects resist ablation during the early trajectory; instead, the input heat is primarily conducted into the meteoroid's interior \citep{ceplecha1967spectroscopic, borovivcka2005survey}. 

Consistent with this framework, and following the approach of \citet{Capek2019spraying_ablation}, we initially modeled the luminosity as originating exclusively from molten droplet shedding. To validate this assumption, we performed comparative simulations in which the main body was also permitted to ablate using the droplet ablation coefficient. \change{The two simulations yielded negligible deviations in the resulting light curves.}{The resulting light curves differed negligibly.}

\begin{figure}[!ht]
 \centering
    \includegraphics[width=0.7\linewidth]{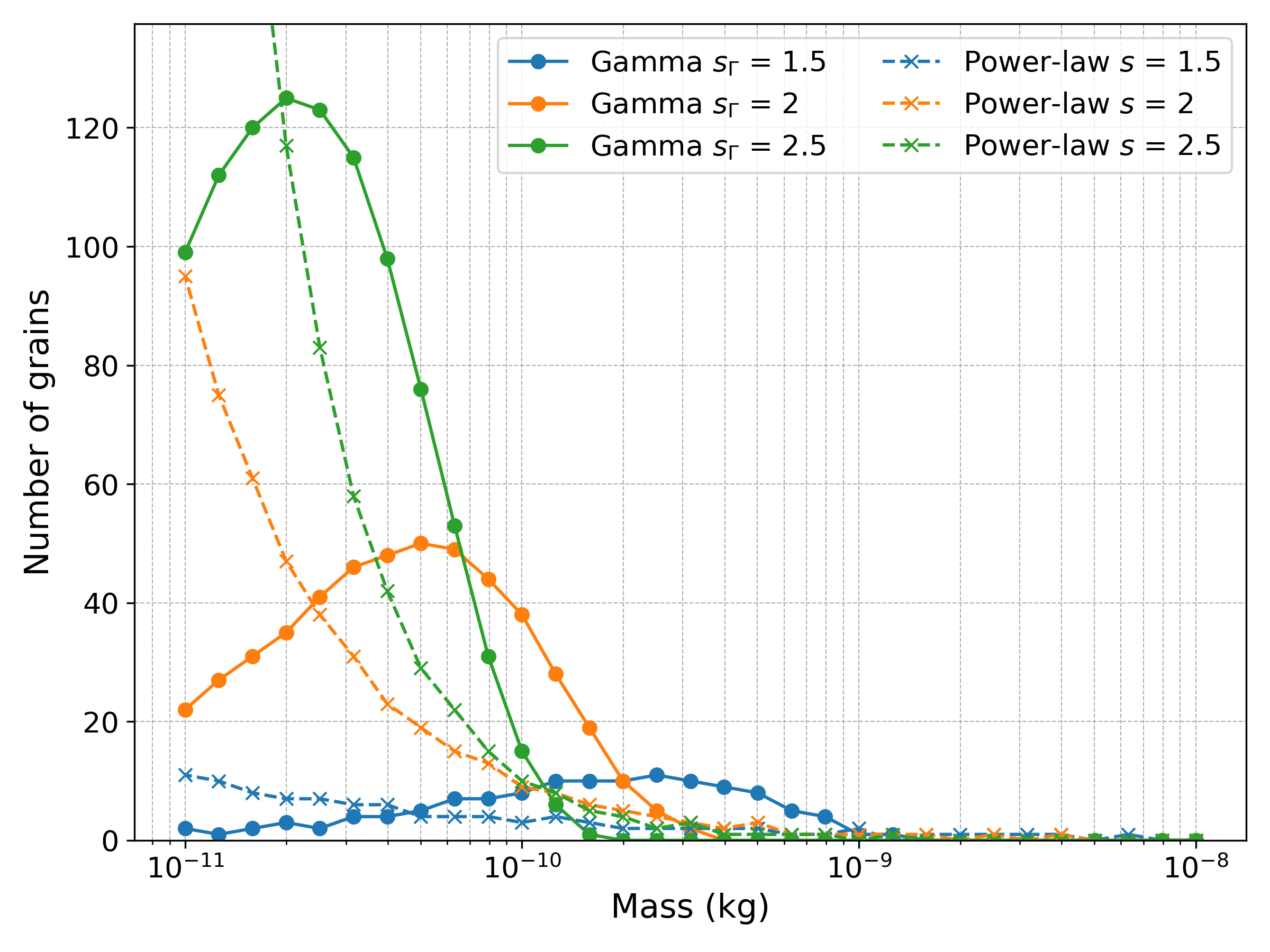}\par\smallskip
    \includegraphics[width=0.48\linewidth]{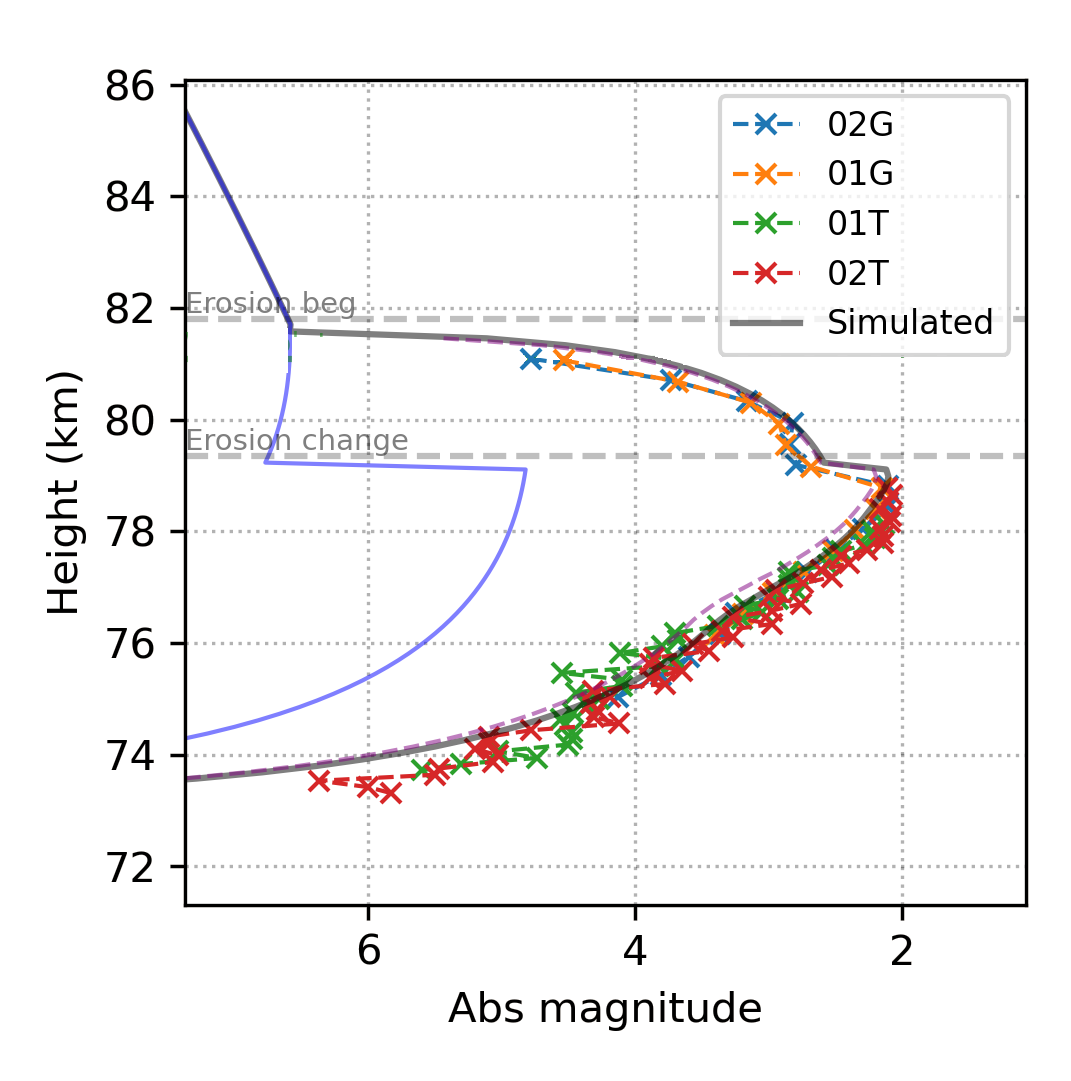}
    \includegraphics[width=0.48\linewidth]{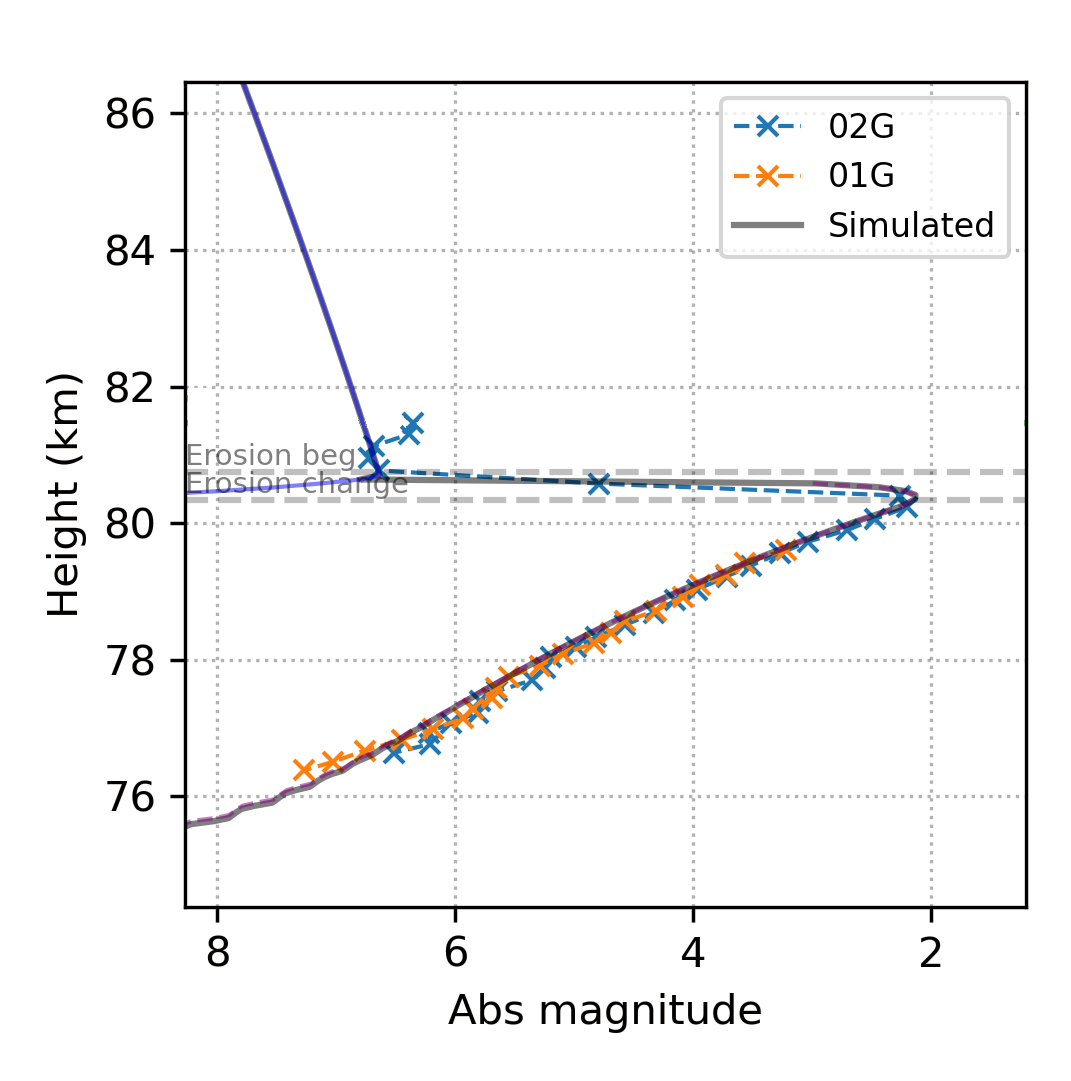}
   
 \caption{Top: Comparison of Gamma-like and power-law fragment distributions across mass indices for limiting mass $10^{-11}$ and $10^{-8}$ kg. Bottom: Simulated light curve fits to two observed iron meteors. The black line is the total simulated brightness; the blue line shows the main body contribution, and the dashed pink line shows luminosity from shed droplets. \add{At our meteoroid sizes,} \remove{the brightness contribution of }the main body is always \change{less than}{at least} an order of magnitude \change{lower than that of}{fainter than} the droplets. \add{Observed data from stations 01 and 02, recorded by the EMCCD cameras (G) and the CAMO mirror-tracking system (T), are also shown}.}
 \label{fig:gamma_vs_powerlaw_2025_nodes}
\end{figure}

As illustrated in Figure~\ref{fig:gamma_vs_powerlaw_2025_nodes}, the brightness of the main body alone (blue curve) is insufficient to account for the total observed brightness at our meteoroid sizes. Rather, the radiant energy is dominated by the droplet cloud (dashed pink curve). Consequently, we find it methodologically robust to assign a constant ablation coefficient to the total mass. \change{Supporting this approach is our observation that during data reduction of EMCCD cameras, we sometimes notice the faint, pre-molten phase, where}{This is supported by EMCCD data reduction, in which we occasionally see the faint pre-melting phase, with} the main body \change{is visible alone on several video frames. However, these video frames are typically excluded from analysis due to}{alone visible for several video frames; these frames are usually excluded from the analysis because of their} very low signal-to-noise \change{ratios.}{ratio (SNR $<$ 5).}

% \begin{figure}[!ht]
%  \centering
%     \includegraphics[width=0.48\linewidth]{Figures/image-iron1.png}
%     \includegraphics[width=0.48\linewidth]{Figures/image-iron2.png}
%    \caption{Simulated light curves for two observed iron meteors. The black line is the total simulated brightness; the blue line shows the main body contribution, and the dashed pink line shows luminosity from shed droplets. \add{At our meteoroid sizes,} the brightness contribution of the main body is always less than an order of magnitude lower than that of the droplets. \add{Actual observed data from stations 01 and 02 and EMCCD instruments (G) and the CAMO mirror tracking system (T) is also shown}.}
%  \label{fig:2025_nodes}
% \end{figure}

We therefore adopted a model where the ablation coefficient $\sigma$ applies globally, to the main body and the fragments, and is included as a free parameter in the optimization. This approach yielded better fits than fixing $\sigma$ to values appropriate for iron meteoroids found in the literature, \change{a finding that reflects iron meteoroids may be heterogeneous in composition}{which may reflect compositional heterogeneity} \add{or a part of the wake that is too faint for our systems and therefore not modeled}.

% The fact that the ablation coeff is 10x higher after the change is significant, as this is directly pointing to the fact that the main driver of initial rise is fragmentation/melting and not ablation. Demonstrating this empirically with your model is a big novelty and you should definitely talk about this in the paper. 

% To sum up - add a paragraph in the paper describing that we tried using a fixed sigma across the board, but the fits didn't work. The initial sigma always had to be 10x less, otherwise the brightness in the first part would be overestimated. This directly shows that ablation is an insignificant process for iron meteoroids during the pre-heating and melting phase.

\subsection{Bayesian inversion and selection of luminous efficiency}\label{sec:phys_tau}

For each \add{observed iron meteor}, we perform a Bayesian inversion with the \texttt{dynesty} dynamic nested sampler \citep{speagle2020dynesty}\add{, following the dynamic nested sampling (DNS) framework developed for meteor inversions by} \citet{vovk2026inferring}\add{. DNS explores the parameter space by combining the prior distribution with the data likelihood to estimate both the posterior, i.e. the probability distribution of the meteoroid's physical parameters, and the Bayesian evidence} \citep{skilling2006nested}\add{. Unlike standard nested sampling, DNS adapts the number of live points during the run, allocating more computation to the regions that most improve posterior accuracy, which improves efficiency and robustness for multi-modal and strongly covariant posteriors} \citep{higson2019dynamic}. The forward model includes two erosion stages: an initial onset near the begin height and a second stage that allows erosion properties, ablation coefficient and bulk density to change. The free parameters used in the optimization are
\[
\boldsymbol{\theta}=\bigl(
v_{0},\, m_{0},\, \rho,\, \sigma,\, h_{e},\, \eta,\;
s_{\Gamma},\, m_{l},\, m_{u},\, h_{e2},\, \rho_{2},\, \sigma_{2},\,
\eta_{2},\, \sigma_{\mathrm{lag}},\, \sigma_{\mathrm{lum}}
\bigr),
\]
where $v_0$ is the initial speed at the simulation starting height of 180~km, $m_0$ is the initial mass, and $\rho$ is the initial meteoroid bulk density, for which we adopt a prior range of 4000--8000~kg\,m$^{-3}$, based on the independently inferred Fe-rich nature of the sample rather than on the density inversion itself. The droplet density is fixed to $\rho_g=\rho$. We assume the meteor is only detected once it has entered the molten regime. The parameters $\sigma$ and $\eta$ are the ablation and erosion coefficients, respectively, with $\eta$ controlling the rate of droplet release after the melting-onset height $h_e$. The released droplet masses follow the Gamma-like diameter distribution described above, with equivalent mass index $s_{\Gamma}$ and lower and upper masses $m_l$ and $m_u$. The terms $\sigma_{\mathrm{lag}}$ and $\sigma_{\mathrm{lum}}$ capture prediction error in the lag and luminosity fits used in the log-likelihood function. The parameter ranges and prior distributions are listed in Table~\ref{tab:priors_1frg}.

As the physical properties controlling mass loss may change as melting progresses, we allow the model parameters to change at a second erosion height $h_{e2}$, since \citet{vovk2026inferring} showed that most meteors were better described by a two-stage erosion model than by a single-stage model. After this transition, the remaining main body is described by the effective bulk density $\rho_2$, ablation coefficient $\sigma_2$, and erosion coefficient $\eta_2$. We impose the physically motivated constraint $\rho_2 \geq \rho$, representing a scenario in which any porosity that may have existed in these iron particles collapses to zero once the body is fully melted. \add{Atmospheric heating and melting are known to reduce porosity and redistribute metallic material within small particles, producing a denser residual structure} \citep{kohout2014density}\add{. The parameters $\rho$ and $\rho_2$ should therefore be read as effective bulk densities of the mass-dominant material before and after the transition, not as the intrinsic density of a homogeneous body changing during flight.}

\begin{table}[h!] 
\centering 
\caption{Adopted prior distributions used as inputs for the erosion model\add{ and dynamic nested sampling algorithm}. Here,\add{ $v_{\mathrm{init}}$ is the measured initial velocity,} $h_{\text{beg}}$ denotes the measured beginning height and $h_{\text{end}}$ the end height, $h_{\text{peak}}$ the height of the light-curve peak, and $\mathcal{O}$ indicates the order of magnitude derived from the photometric mass estimate $m_{\text{photometric}}$ for the different values of luminous efficiency used.} 
% \resizebox{\columnwidth}{!}{ 
\begin{tabular}{llp{6.5cm}} 
\hline 
\textbf{Parameter} & \textbf{Distribution} & \textbf{Range or Formula} \\ 
\hline 
$v_{0}$ [km\,s$^{-1}$] & Gaussian & $\mu = v_{\mathrm{init}} +$ 100~m\,s$^{-1}$, $\sigma = 500$~m\,s$^{-1}$ \\ $m_{0}$ [kg] & Uniform & $0.1\ \mathcal{O}(m_{\text{photometric}})$ -- $20\ \mathcal{O}(m_{\text{photometric}})$ \\ 
$\rho$ [kg\,m$^{-3}$] & Uniform & 4000 -- 8000 \\ $\sigma$ [kg\,MJ$^{-1}$] & Uniform & 0.001 -- 0.1 \\ 
$h_{e}$ [km] & Uniform & ($\frac{1}{2}h_{\text{beg}} + \frac{1}{2}h_{\text{peak}}$) -- ($\frac{3}{2}h_{\text{beg}} - \frac{1}{2}h_{\text{peak}}$) \\ 
$\eta$ [kg\,MJ$^{-1}$] & Log-uniform & 10$^{-6}$ -- 100 \\ % TODO(Max): a log-uniform prior cannot start at 0 -- replace 0 with the lower bound used in the code
$s_{\Gamma}$ & Uniform & 1 -- 3 \\ 
$m_{l}$ [kg] & Log-uniform & $5\cdot10^{-12}$ -- $1\cdot10^{-9}$ \\ 
$m_{u}$ [kg] & Log-uniform & $\max\left(m_{l}, 1\cdot10^{-10}\right)$ -- $1\cdot10^{-7}$ \\ 
$h_{e2}$ [km] & Uniform & $h_{\text{end}}$ -- $\min\left(h_e, \, h_{beg}\right)$ \\ 
$\rho_{2}$ [kg\,m$^{-3}$] & Uniform & $\rho$ -- 8000 \\ 
$\sigma_{2}$ [kg\,MJ$^{-1}$] & Uniform & 0.001 -- 0.1 \\ 
$\eta_{2}$ [kg\,MJ$^{-1}$] & Log-uniform & 10$^{-6}$ -- 100 \\ % TODO(Max): same lower-bound question as for eta
$\sigma_{lag}$ [m] & Inverse Gamma & Mode from lag fit, $\alpha = 10$ \\ 
$\sigma_{lum}$ [W] & Inverse Gamma & Mode from lum fit, $\alpha = 5$ \\ 
\hline 
\end{tabular}
% } 
\label{tab:priors_1frg} 
\end{table}

% Posterior trends are broadly consistent across \(\tau\), but as expected the inferred \(m_0\) anti–correlates with \(\tau\): higher \(\tau\) requires less mass to match the observed magnitude, with secondary effects on \(\rho\), \(v_0\), and \(\eta\).% (see \S\ref{sec:iron_confront_tau}).

\remove{The model is fit to the meteor observations using the dynamic nested sampling (DNS) framework developed in \citet{vovk2026inferring}. DNS is a Bayesian inference method that explores the parameter space by combining a prior distribution, with the data likelihood, to estimate both the posterior (probable distribution of the physical parameters of the meteoroid) and the Bayesian evidence \citep{skilling2006nested}. Unlike standard nested sampling, DNS adapts the number of live points during the run, allocating more computation to the regions that most improve posterior accuracy. This adaptive strategy improves efficiency and robustness for multi-modal and strongly covariant posteriors, while still providing an evidence estimate \citep{higson2019dynamic}.}

% Assuming independent Gaussian errors, the log-likelihood for a dataset of $N$ points is
% \begin{equation}
% \label{eq:log_likelihood}
% \log\mathcal{L}\left(\boldsymbol{\Theta}\right)
% =
% -\frac{1}{2}\sum_{i=1}^{N}
% \left[
% \frac{\left(x_i-\mu_i\left(\boldsymbol{\Theta}\right)\right)^2}{\sigma_i^2}
% +\log\!\left(2\pi\sigma_i^2\right)
% \right],
% \end{equation}
% where $x_i$ are the observations, $\mu_i(\boldsymbol{\Theta})$ the corresponding model predictions, and $\sigma_i$ the assumed uncertainties.

% For the meteor dataset, we treat the photometric (light-curve) and dynamical (lag) measurements as independent constraints and define the total log-likelihood as
% \begin{equation}
% \log \mathcal{L}(\boldsymbol{\Theta})
% =
% \log \mathcal{L}_{\mathrm{lum}}(\boldsymbol{\Theta})
% +
% \log \mathcal{L}_{\mathrm{lag}}(\boldsymbol{\Theta}),
% \end{equation}
% with each term evaluated using Eq.~\ref{eq:log_likelihood}. To accommodate residual scatter not captured by the forward model, we include dataset-specific uncertainty-inflation (jitter) parameters by adopting $\sigma_{\mathrm{lum},i}=\sigma_{\mathrm{lum}}$ and $\sigma_{\mathrm{lag},i}=\sigma_{\mathrm{lag}}$ for all $i$. These nuisance parameters absorb unmodelled variance and help ensure a balanced fit to both the light curve and the lag profile. Further implementation details are provided in \citet{vovk2026inferring}.  % Here, the lag quantifies meteoroid deceleration by measuring the displacement of the observed meteor relative to a reference trajectory propagated at the initial velocity.

\subsubsection{Heat of Fusion as a Luminous Efficiency \add{($\tau$)} Discriminant}

\begin{figure}[!p]
  \centering

  \includegraphics[width=0.7\linewidth]{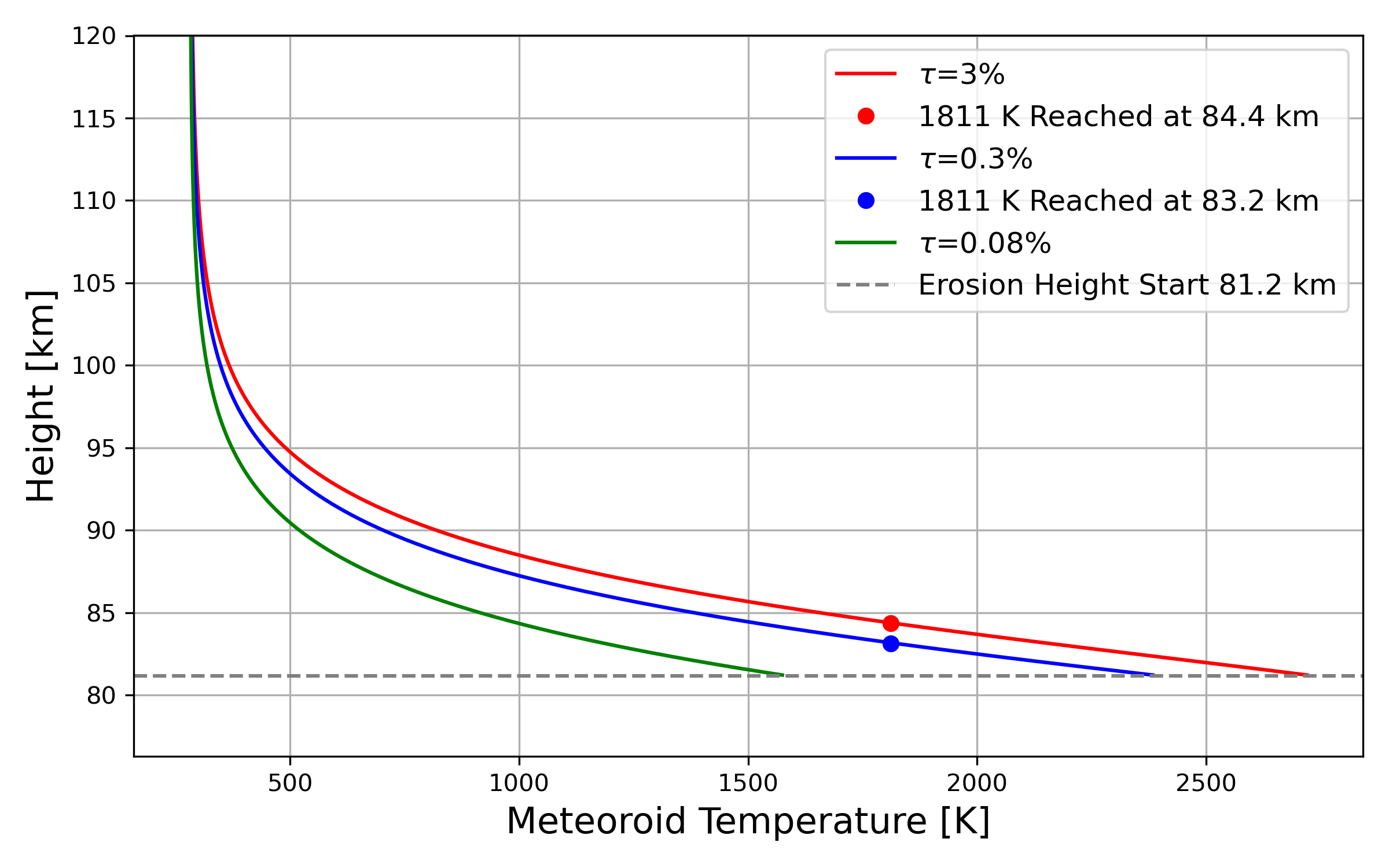}\par\smallskip

  \noindent
  \begin{minipage}[c]{0.12\linewidth}
    \raggedright \(\mathbf{\tau = 0.3\%}\)
  \end{minipage}\hfill
  \begin{minipage}[c]{0.85\linewidth}
    \centering
    \includegraphics[width=\linewidth]{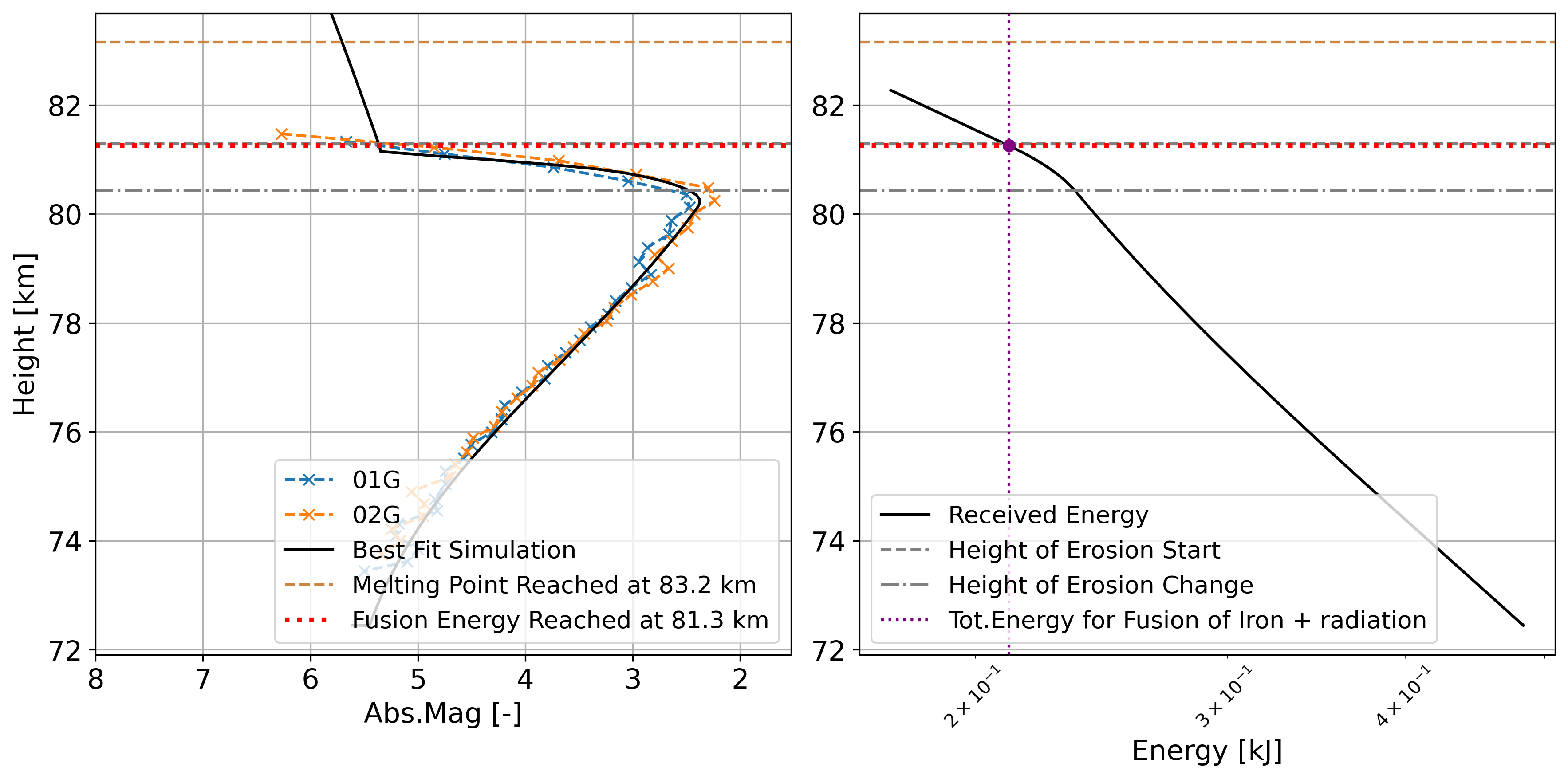}
  \end{minipage}

  \vspace{0.6em}

  \noindent
  \begin{minipage}[c]{0.12\linewidth}
    \raggedright \(\mathbf{\tau = 3\%}\)
  \end{minipage}\hfill
  \begin{minipage}[c]{0.85\linewidth}
    \centering
    \includegraphics[width=\linewidth]{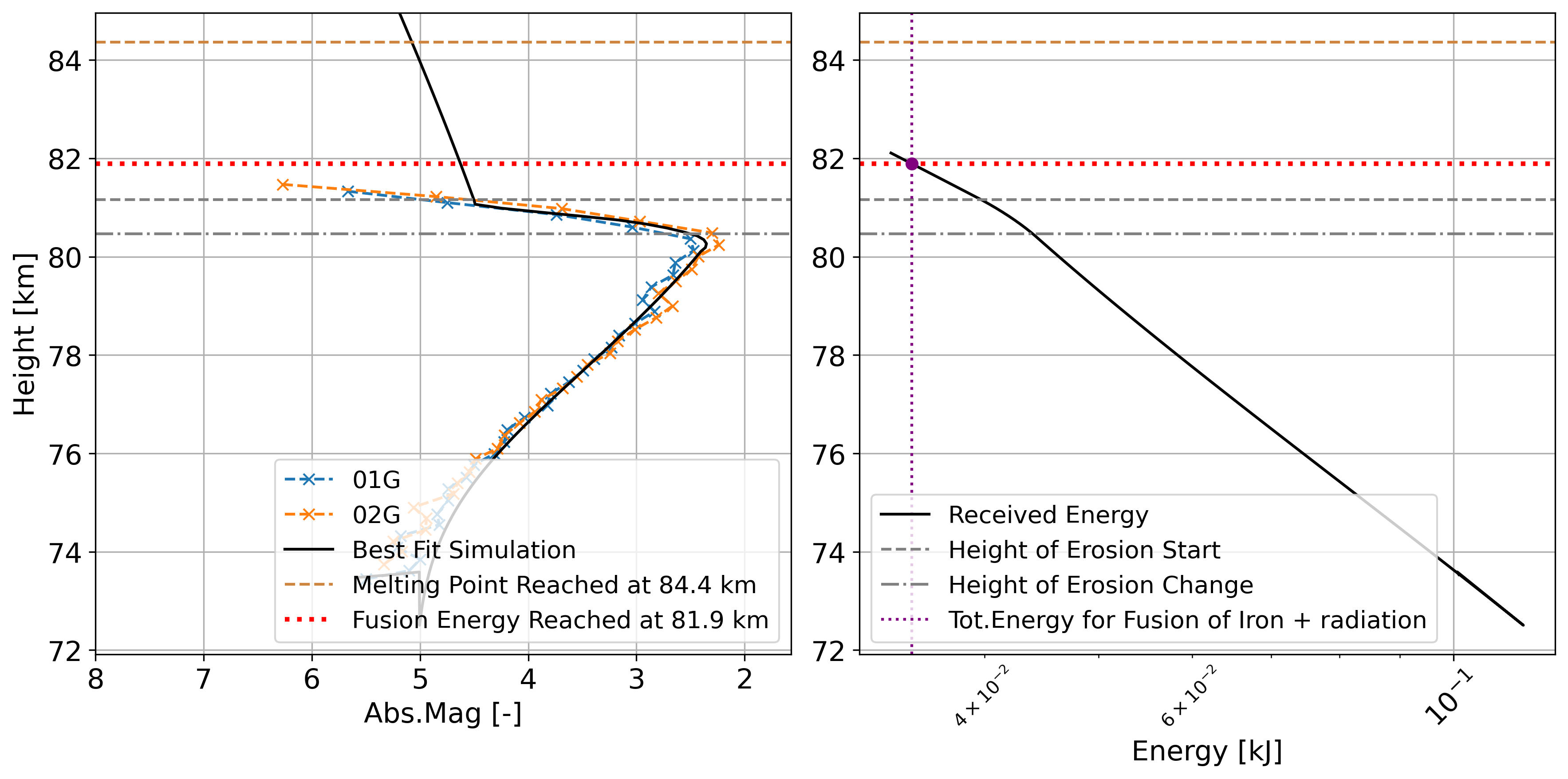}
  \end{minipage}
  
 \caption{Top: Modeled temperature evolution for meteor 20210813\_022604 assuming \(\tau=0.08\%\), \(0.3\%\), and \(3\%\). Lower \(\tau\) (corresponding to a larger \(m_0\)) heats more slowly; in this case \(\tau=0.08\%\) does not reach \(1811~\mathrm{K}\) before erosion.\add{ Dots mark where each solution reaches $1811~\mathrm{K}$, and the grey dashed line marks the modeled erosion onset height, $h_e=81.2$~km.} \change{Middle/Bottom: observed vs. simulated light curve (left) and cumulative absorbed energy (right) for $\tau = 0.3\%$ and $3\%$. In this case, the $\tau=0.3\%$ hypothesis matches best as the modeled energy threshold (red horizontal dashed line) is crossed almost exactly at the observed $h_e$, implying this set of parameters self-consistently explains the iron meteoroid becoming a liquid drop and rapidly spraying at the observed height.}{Middle and bottom: observed and simulated light curves (left) and cumulative received energy (right) for $\tau=0.3\%$ and $3\%$. The orange dashed line marks the height at which the meteoroid reaches $1811~\mathrm{K}$, and the red dotted line the height at which the received energy equals $E_{\mathrm{req}}$ plus radiative losses (purple dotted vertical line), i.e. the meteoroid is fully molten. Grey dashed and dash-dotted lines mark the erosion onset ($h_e$) and erosion change ($h_{e2}$) heights. Only for $\tau=0.3\%$ does complete melting coincide with $h_e$.}}
  \label{fig:energy_temp_lum}
\end{figure}

\change{The main driver of bias in our modeling is the unknown value of luminous efficiency for iron meteoroids. To perform a basic sensitivity analysis, we use three plausible values from the literature. To discriminate between \(\tau\) hypotheses, we require the thermodynamics to be self–consistent with an iron droplet–shedding scenario. We assume that all energy received by the meteoroid prior to the observed begin point (i.e. rapid rise in the light curve) goes into heating the body. If the amount of heat received is sufficient to reach the melting temperature $T = 1811$ K \citep{ESTIMATE2025} and to satisfy the heat of fusion, we deem the luminous efficiency hypothesis plausible. As the rapid onset of brightness at the beginning of the meteor is sharp, we use this to define a tight range of heights at which the melting begins. Ideally, the point at which the meteoroid crosses the heat of fusion threshold would exactly correspond to the point at which we observe the beginning of the rapid rise in meteor brightness.}{The largest source of systematic uncertainty in our modeling is the unknown luminous efficiency of iron meteoroids, which scales the total light production to the meteoroid mass. To bracket it, we test three values from the literature, \(\tau=\{0.08\%,\,0.3\%,\,3\%\}\) (\citealp{Capek2019spraying_ablation}; \citealp{ayers1970photographic}). For a given observed light curve, each \(\tau\) implies a different initial mass: a lower \(\tau\) requires a larger \(m_0\), which heats more slowly and must therefore penetrate deeper before it begins to melt. We use this dependence to discriminate between the \(\tau\) hypotheses by requiring the thermal history of the meteoroid to be self-consistent with droplet shedding. We assume that all energy received before the observed begin point (i.e. the rapid rise in the light curve), less the energy radiated away, goes into heating the body, and that the meteoroid breaks into a spray of droplets as soon as it is fully molten \citep{girin2017hydrodynamic}. A \(\tau\) hypothesis is therefore plausible only if, by the time the light curve rises, the meteoroid has reached the melting temperature of iron, \(T_f=1811~\mathrm{K}\) \citep{ESTIMATE2025}, and has absorbed the full latent heat of fusion. Because the onset of brightness is sharp, it constrains the melting-onset height \(h_e\) to a narrow range.}

\change{Before the observed begin point of the meteor, we compute the meteoroid temperature using the classical energy balance equation given by \cite{Campbell-Brown_Koschny_2004}, neglecting evaporative latent–heat losses prior to erosion, which should be negligible:}{We compute the meteoroid temperature \(T_m\) by integrating the classical energy balance equation of \citet{Campbell-Brown_Koschny_2004}, neglecting evaporative heat losses before erosion begins:}
\begin{equation}
\frac{dT_m}{dt}
= \frac{1}{c\,m}
\left[
\frac{1}{2}\,\Lambda\,\rho_a\,v^{3}\,A\!\left(\frac{m}{\rho}\right)^{\!2/3}
- 4\,\sigma_{\mathrm{B}}\,\epsilon\left(T_m^{4}-T_a^{4}\right)\,A\!\left(\frac{m}{\rho}\right)^{\!2/3}
\right],
\label{eq:dustball_energy_balance}
\end{equation}
\noindent where the specific heat capacity \(c=440~\mathrm{J\,kg^{-1}\,K^{-1}}\) and emissivity \(\epsilon=0.8\) \citep{ESTIMATE2025} \change{follow material properties}{are those} of iron. Here $\rho_a$ and $T_a$ are the atmospheric mass density and temperature\add{,} sampled from the NRLMSISE-00 atmosphere model \citep{Picone2002}, \remove{$\Lambda=1$ is the heat–transfer coefficient, } and \(A=1.21\) is the shape factor, here assumed to be that for a sphere.

We define \change{the absorbed energy as the total}{\(E_{\mathrm{req}}\) as the} energy needed to heat the body from \change{the}{its} equilibrium temperature at \change{1 AU of \(T_0=280~\mathrm{K}\) to \(T_{\mathrm{fus}}\) and then fully melt it:}{1~AU, \(T_0=280~\mathrm{K}\), to \(T_f\) and then melt it completely:}

\begin{equation}
    E_{\mathrm{req}} = m\left[c\,\bigl(T_f-T_0\bigr) + \frac{\Delta H_{\mathrm{fus,Fe}}}{M_{\mathrm{Fe}}}\right],
\end{equation}

\noindent where \(\Delta H_{\mathrm{fus,Fe}}\approx 13.81~\mathrm{kJ\,mol^{-1}}\) is the molar enthalpy of fusion of iron and \(M_{\mathrm{Fe}}\approx 55.845~\mathrm{g\,mol^{-1}}\) is \change{the}{its} molar mass. \change{In an ideal scenario, the point at which the time–integrated aerodynamic heating reaches \(E_{\mathrm{req}}\) (plus the radiative losses) should match the estimated height of melting onset \(h_e\), a point directly measurable by the sharp rise in the light curve.}{For a self-consistent \(\tau\), the height at which the cumulative aerodynamic heating reaches \(E_{\mathrm{req}}\) plus the energy lost to radiation should coincide with \(h_e\).}

\change{The top inset of Figure~\ref{fig:energy_temp_lum} shows the temperature evolution for an example iron meteoroid and for the three \(\tau\) values to , and the two other insets show the meteor light curve and total received energy for two $\tau$ values which produce sufficiently small mass that enable it to reach the temperature of melting prior to the observed rapid increase in brightness. The middle inset shows that at $\tau = 0.3\%$, the height at which droplets start to shed in the model (close to the observed meteor begin height) almost perfectly corresponds to the height at which the meteoroid reached sufficient fusion energy for the melting to begin.}{Figure~\ref{fig:energy_temp_lum} illustrates the procedure for meteor 20210813\_022604, for which the model places the onset of erosion at \(h_e=81.2\)~km. The top panel shows the modeled temperature for the three \(\tau\) hypotheses. The \(\tau=3\%\) and \(\tau=0.3\%\) solutions reach \(1811~\mathrm{K}\) at 84.4 and 83.2~km, i.e. 3.2 and 2.0~km above \(h_e\). The more massive \(\tau=0.08\%\) solution heats too slowly and remains below the melting temperature at \(h_e\); it cannot melt before the observed onset and is rejected.}

\add{Reaching \(1811~\mathrm{K}\), however, only marks the start of melting: the meteoroid must still absorb the latent heat of fusion before it is fully liquid and breaks into droplets. The middle and bottom panels follow this second step for the two remaining hypotheses. In the right-hand panels, the cumulative received energy grows as the meteoroid descends, and the height at which it crosses the energy required for complete melting (purple dotted line) is marked by the red dotted line. For \(\tau=0.3\%\), complete melting occurs at 81.3~km, within \(\sim\)0.1~km of \(h_e\): the meteoroid becomes fully molten exactly where the model begins to shed droplets and the observed light curve rises sharply. For \(\tau=3\%\), the smaller meteoroid is already fully molten at 81.9~km, \(\sim\)0.7~km above \(h_e\). Because we assume that a fully molten meteoroid sprays immediately, droplet shedding would then begin well above the erosion onset inferred from the light curve, so we reject \(\tau=3\%\) for this event. Since \(h_e\) is fit directly to the light curve rather than computed from the thermal model, both hypotheses reproduce the observed light curve comparably well (left panels); photometry alone cannot separate them, and only the thermal criterion does.}

\change{In essence, each luminous efficiency value represents a different meteoroid mass. As a rule of thumb, a lower \(\tau\) implies a larger initial mass \(m_0\), with the heating raising the temperature less per unit time and thus requiring deeper penetration height before the onset of melting. In this particular example, the hypothesized values of $\tau = 0.3\%$ and $\tau = 3\%$ reach the melting point a few kilometers above the derived height of melting onset, while $\tau=0.08\%$ does not reach the required temperature and is rejected from the solution. The height and energy evolution graphs for the example meteor in Figure~\ref{fig:energy_temp_lum} show that the plausible values for luminous efficiency lie between $\tau = 0.3\%$ and $\tau = 3\%$.}{For this event we therefore adopt \(\tau=0.3\%\). In principle, the same criterion could be inverted to solve for the luminous efficiency of each meteor, by finding the \(\tau\) at which complete melting coincides exactly with \(h_e\). Here we only identify which of the three hypotheses comes closest and defer a direct derivation to future work. The adopted values for all events are listed in Table~\ref{tab:iron_orbits}.}

% \begin{figure}[!ht]
%  \centering
%  \includegraphics[width=\linewidth]{Figures/20210813_022604_temperature_change_tau.png}
%  \caption{Temperature evolution for event 20210813\_022604 under \(\tau=0.08\%\) (left), \(0.3\%\) (center), and \(3\%\) (right). Lower \(\tau\) (larger \(m_0\)) heats more slowly; in this case \(\tau=0.08\%\) does not reach \(1811~\mathrm{K}\) before erosion.}
%  \label{fig:temp_lum}
% \end{figure}

% \begin{figure}[!ht]
%  \centering
%  \includegraphics[width=\linewidth]{Figures/20210813_022604_Lambda1_erosion_energy_profile.png}
%  \includegraphics[width=\linewidth]{Figures/20210813_022604_3_Lambda1_erosion_energy_profile.png}
%  \caption{Left panels: observed vs. simulated light curve for event 20210813\_022604. Right panels: cumulative absorbed energy. Top right: \(\tau=0.3\%\). Bottom Right: \(\tau=3\%\). In this case, the \(\tau=0.3\%\) hypothesis matches best as the modeled energy threshold (red horizontal dashed line) is crossed almost exactly at the observed $h_e$, implying this set of parameters self-consistently explains the iron meteoroid becoming a liquid drop and rapidly spraying at the observed height.}
%  \label{fig:energy_lum}
% \end{figure}

\section{Results}\label{sec:results}
 
\begin{figure}[p]
 \centering
 2025--2024
 \includegraphics[width=0.9\linewidth]{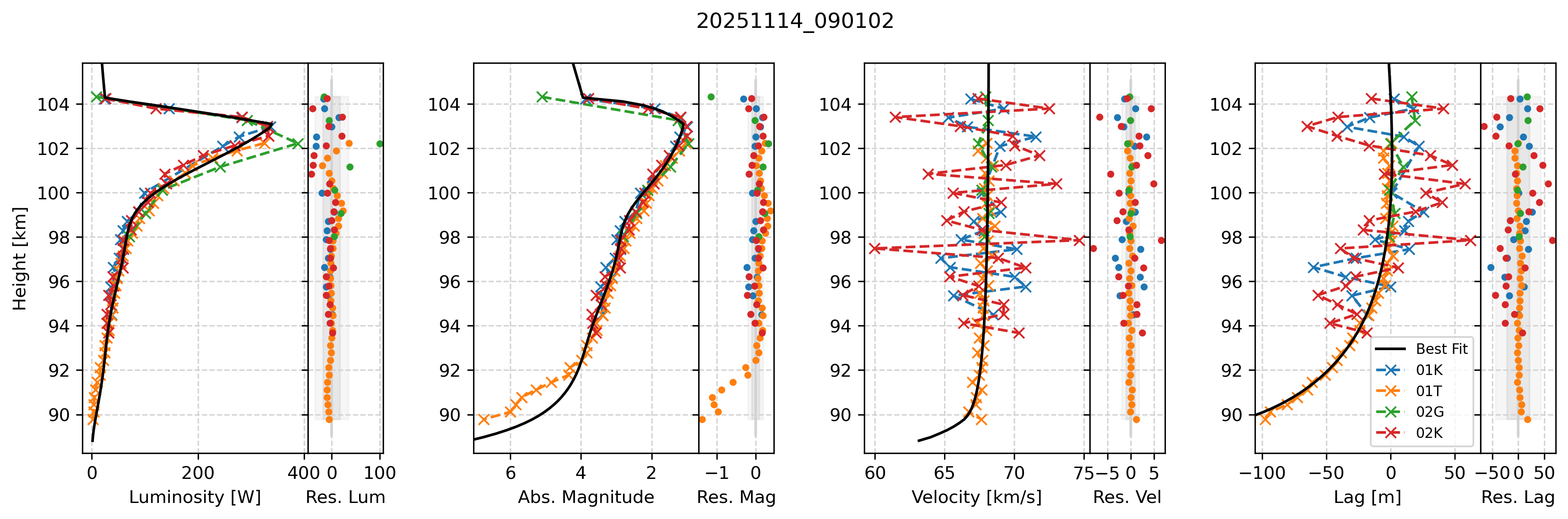}\par
 \includegraphics[width=0.9\linewidth]{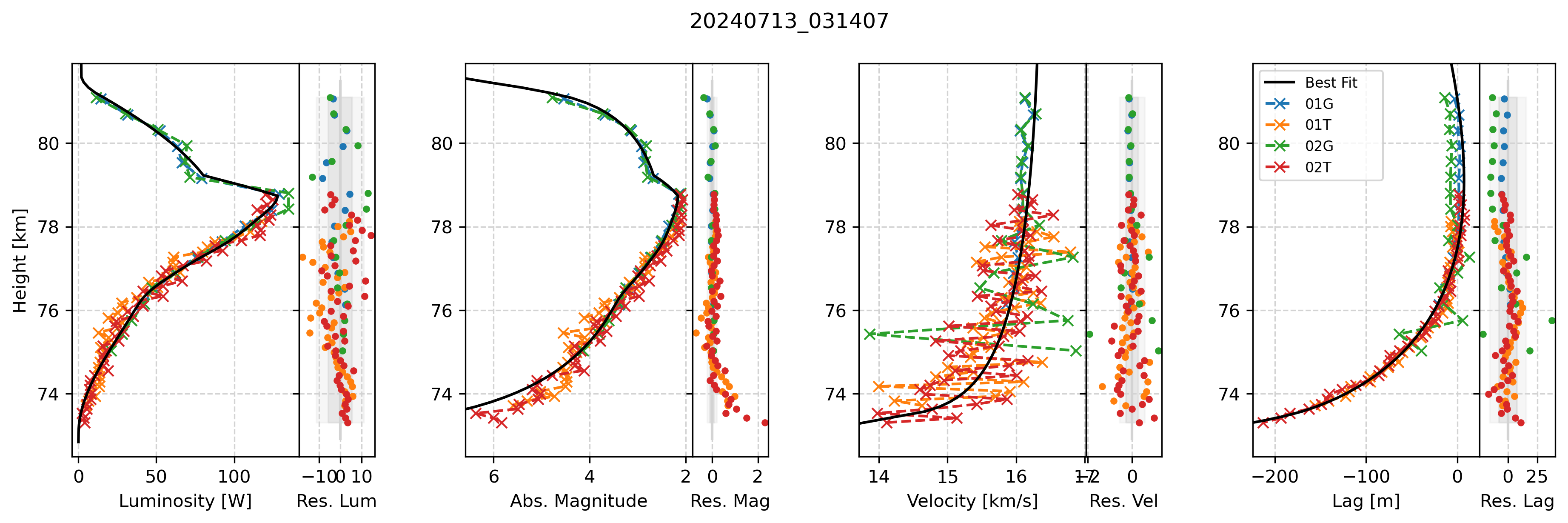}\par
 \includegraphics[width=0.9\linewidth]{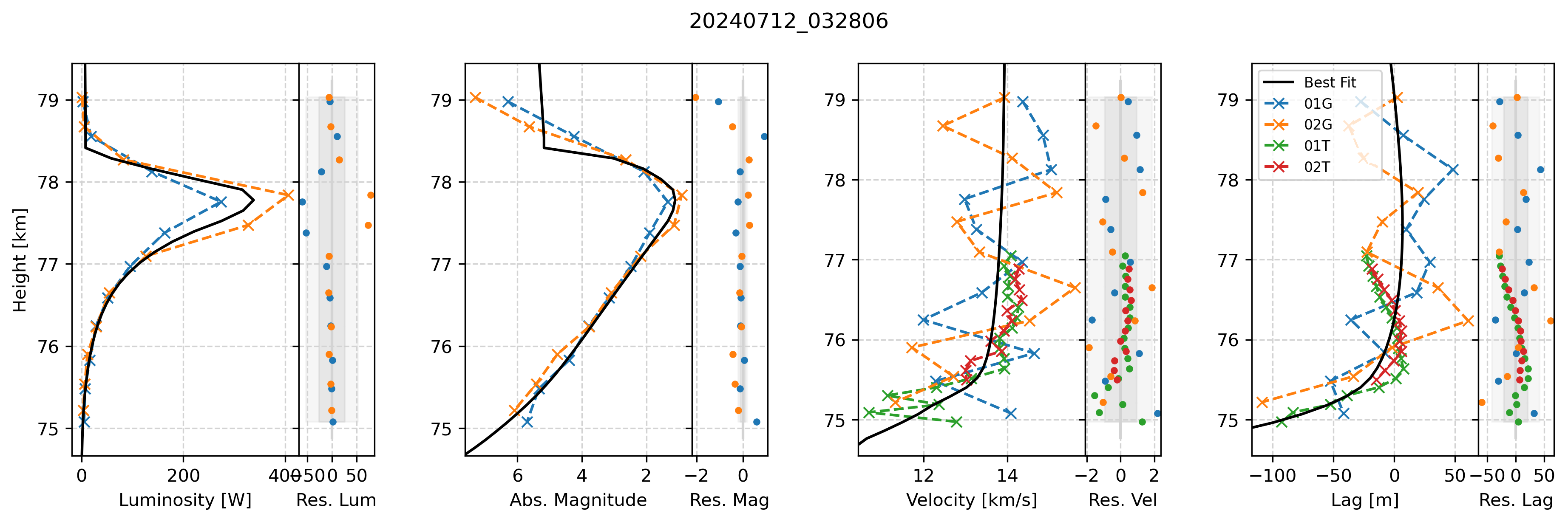}\par
 \includegraphics[width=0.9\linewidth]{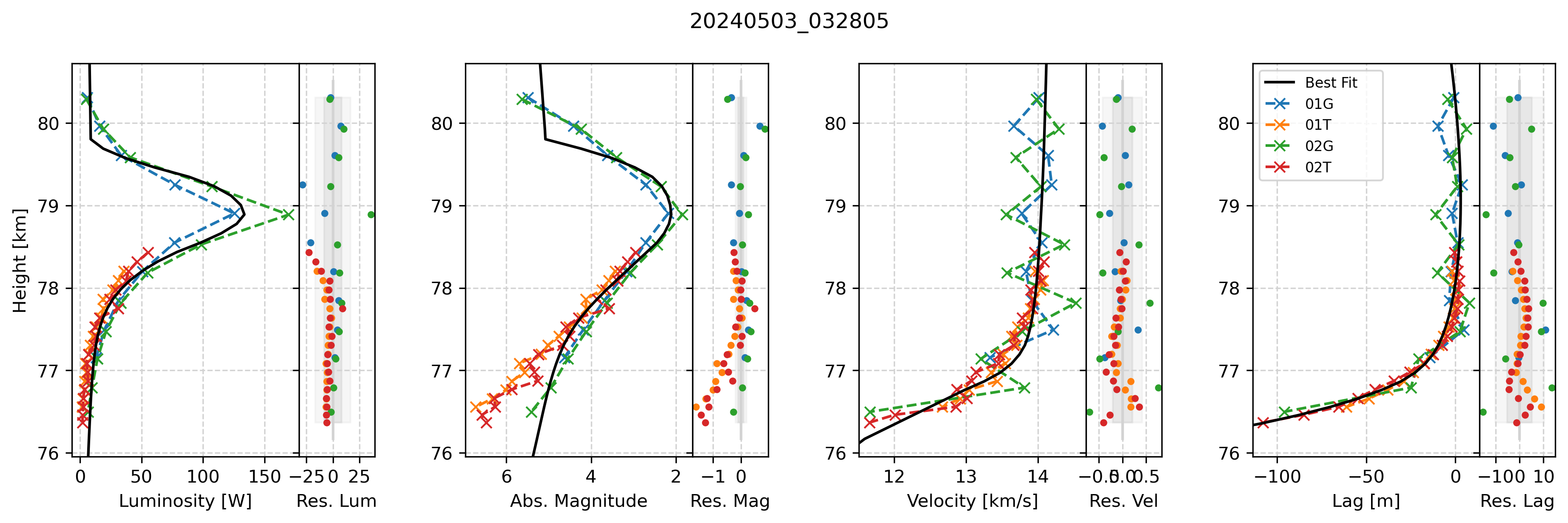}\par
 \includegraphics[width=0.9\linewidth]{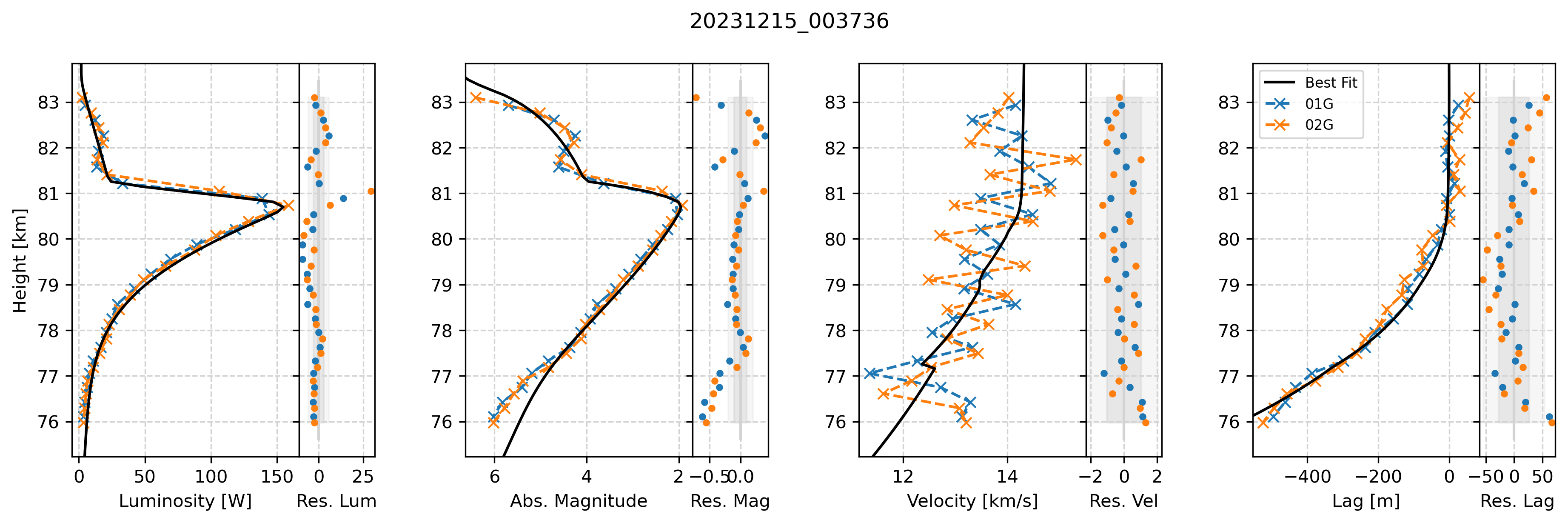}\par
 
 \caption{\change{Best-fit results for 5 iron meteors showing the simulation (solid lines) with the highest Log-Likelihood for each meteor (colored points). Each panel shows height-dependent observables: luminosity, absolute magnitude, velocity, and lag. The CAMO narrow-field camera data is (01T,02T) and the CAMO wide-field camera data is (01K,02K) while EMCCD is (01G, 02G) with 01 being Tavistock station and 02 being the Elginfield station \citep{Vida2021}.}{Best-fit results for five iron meteors: the maximum-likelihood simulation (solid lines) compared with the observations (points) as a function of height for luminosity, absolute magnitude, velocity, and lag. Labels give the station (01: Tavistock; 02: Elginfield) and the instrument (T: CAMO narrow-field; K: CAMO wide-field; G: EMCCD) \citep{Vida2021}.}}
 \label{fig:all_fits_main}
\end{figure}

Our \remove{novel }parameterization of the erosion model \remove{modified }for iron meteoroids reproduces the observed light curves and deceleration profiles \change{for all 15 analyzed}{of all 15} iron meteors without \change{any manual parameter tuning beyond setting}{manual tuning beyond} the global priors \remove{as }described in Section~\ref{sec:iron_model}. \change{Examples of these fit results shown in Figure~\ref {fig:all_fits_main} underline the precision of the solution found via this model. The remaining representative fits}{Figure~\ref{fig:all_fits_main} shows five representative fits; the remaining ten} are shown in the Supplementary material. %~\ref{sec:iron_fit}.
%, while the posterior summaries appear in~\ref{sec:iron_posteriors}. 
%Unless otherwise noted, panels display the \emph{maximum log-likelihood} simulation for each event. while the six meteors with wake measurements have their corresponding comparisons in Appendix~\ref{sec:wake};

% \begin{figure}[h!]
%  \centering
%  % 2020 → 2018
%  \includegraphics[width=0.95\linewidth]{Figures/All_plots/20240713_031407_best_fit_vs_height.png}
%  \includegraphics[width=0.95\linewidth]{Figures/All_plots/20231215_003736_best_fit_vs_height.png}
%  \includegraphics[width=0.95\linewidth]{Figures/All_plots/20210704_080241_best_fit_vs_height.png}
%  \caption{Best-fit results for 3 iron meteors showing the simulation (solid lines) with the highest Log-Likelihood for each meteor (colored points). Each panel shows height-dependent observables: luminosity, absolute magnitude, velocity, and lag. The CAMO narrow-field camera data is (01T,02T) while EMCCD is (01G, 02G) with 01 being Tavistock station and 02 being the Elginfield station \citep{Vida2021}.}
%  \label{fig:all_fits_main}
% \end{figure}

\change{For each meteor we test three fixed luminous-efficiency hypotheses, $\tau=\{0.08\%,\,0.3\%,\,3\%\}$. In most cases, all three values produce acceptable light-curve and lag fits, though $\tau=3\%$ sometimes shows slightly degraded light curve residuals. Two events %shown in~\ref{sec:iron_fit}
(20190704\_072615 and 20231215\_003736) are illustrative: $\tau=0.3\%$ yields the best purely photometric fit, yet only the $\tau=3\%$ solutions attain the required thermal budget and reach melting in the vicinity of the observed erosion height. The lower $\tau$ cases meet these thresholds significantly later (for this reason in the Table \ref{tab:iron_orbits} have a tilde). This behavior implies that the physically admissible $\tau$ for these meteors lies between $0.3\%$ and $3\%$, and, more generally, that light-curve fits alone do not uniquely determine $\tau$ in the absence of thermal constraints. Using the best matching values of $\tau$, our meteoroid initial masses span $\sim\!6\times10^{-6}$ to $\sim\!4\times10^{-4}$~kg with equivalent diameters of $\sim$1–5~mm, a size regime that dominates the atmospheric mass input. In what follows, we report physical parameters for the $\tau$ choice that satisfies both the dynamical/photometric fit and the thermal admissibility criteria for each event.}{In most cases, all three luminous efficiency hypotheses reproduce the light curve and lag equally well (i.e. within measurement uncertainty), although $\tau=3\%$ occasionally leaves slightly larger light-curve residuals. Photometry alone therefore does not determine $\tau$, and for each event we adopt the value selected by the thermal criterion of Section~\ref{sec:phys_tau}. Two events, 20190704\_072615 and 20231215\_003736, are less clear-cut: $\tau=0.3\%$ gives the best photometric fit, but only the $\tau=3\%$ solutions are small enough to melt near the observed erosion height, whereas the $\tau=0.3\%$ solutions melt significantly lower. For these two events the admissible $\tau$ lies between $0.3\%$ and $3\%$; we report the $\tau=0.3\%$ solutions and mark them with a tilde in Table~\ref{tab:iron_orbits}. With the adopted values of $\tau$, initial masses span $\sim\!6\times10^{-6}$ to $\sim\!4\times10^{-4}$~kg, corresponding to initial diameters of $\sim$1–5~mm, a size range that contributes a significant fraction of the atmospheric mass input.}

\begin{figure}[h!]
 \centering
 \includegraphics[width=\linewidth]{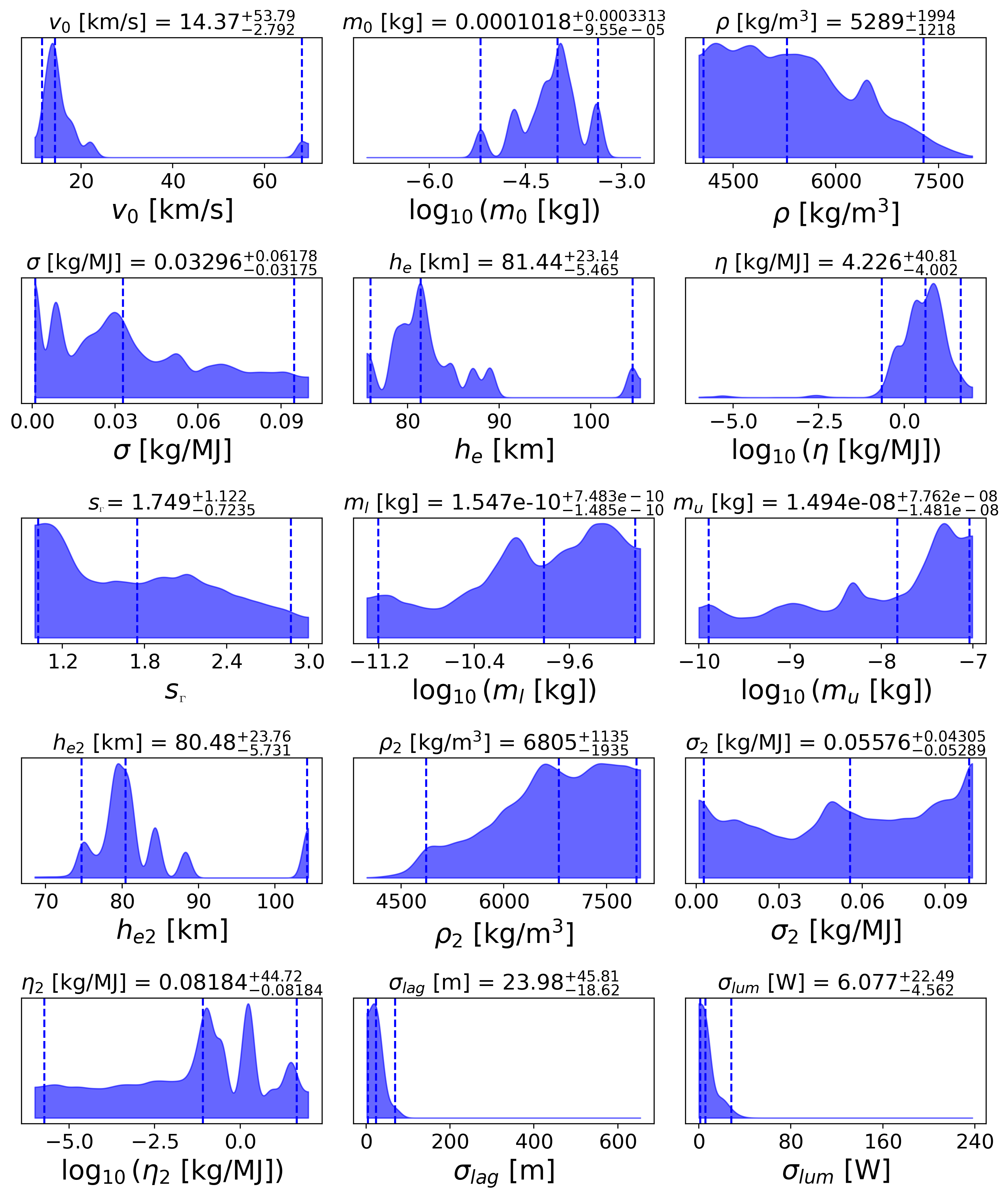} %upsi i did not change this image
 
 \caption{\add{Combined }posterior distributions of the physical parameters for all 15 iron \change{meteoroid candidates. The 2 dashed lines are the 2.5 percentile}{meteoroids. Dashed lines mark the 2.5th percentile, the median, and the 97.5th percentile; the values above each panel give} the median and the \change{97.5 percentile, and the given values above each graph show the median and the 95 credible intervals.}{95\% credible interval.}}
 \label{fig:all_distr}
\end{figure}

\change{Compared to}{The erosion coefficient $\eta$ averages $\sim$3.5~kg\,MJ$^{-1}$, an order of magnitude higher than for} cometary meteoroids \citep{Vojacek2017}, \change{the erosion coefficient $\eta$ is higher by a factor of ten on average ($\sim3.5$ kg/MJ), demonstrating that the droplet spraying process is extremely efficient at mass removal}{showing that droplet spraying removes mass} from the main \change{body. After}{body very efficiently. Beyond} the erosion change height $h_{e2}$, the second-stage coefficient $\eta_{2}$ \change{in most events collapses toward near-zero, implying that most bulk}{collapses to near zero in most events. We interpret this as the end of melt-driven droplet shedding: most of the} mass is removed during the initial sharp rise in brightness, \change{while subsequent brightness is dominated by ablation of previously released droplets rather than continued spraying from}{and the subsequent luminosity comes from ablation of the droplets already released rather than from continued spraying by} the main body.

In contrast, the ablation coefficient $\sigma$, the droplet mass \change{index, and erosion}{index $s_{\Gamma}$, and the droplet} mass limits ($m_{l},\,m_{u}$) \change{show large event-to-event variations}{vary widely between events,} with no clear \change{concentrations; these parameters mainly fine-tune the detailed}{concentration. These parameters fine-tune the} timing and shape of the light curves and lags, whereas the \change{global}{overall} morphology (rapid rise, bright peak, steep decline) is \change{governed}{set} by the onset and \change{subsequent collapse of droplet-driven mass loss.}{collapse of droplet shedding.} The full posterior distributions \remove{of these parameters }are shown in \change{Fig.~\ref{fig:all_distr}.}{Figure~\ref{fig:all_distr}.}

\change{Effective bulk densities are found by weighting the mass remaining at the erosion-height transition}{We compute an effective bulk density for each event by weighting the two densities by the fraction of the initial mass lost before, and remaining at, the second erosion height, $m_{\mathrm{h_{e2}}}$:}

\begin{equation}
\rho_{\mathrm{eff}} =
\rho \left(\frac{m_{\mathrm{0}} - m_{\mathrm{h_{e2}}}}{m_{\mathrm{0}}}\right)
+
\rho_{2} \left(\frac{m_{\mathrm{h_{e2}}}}{m_{\mathrm{0}}}\right).
\end{equation}

\begin{figure}[!ht]
 \centering
 \includegraphics[width=0.7\linewidth]{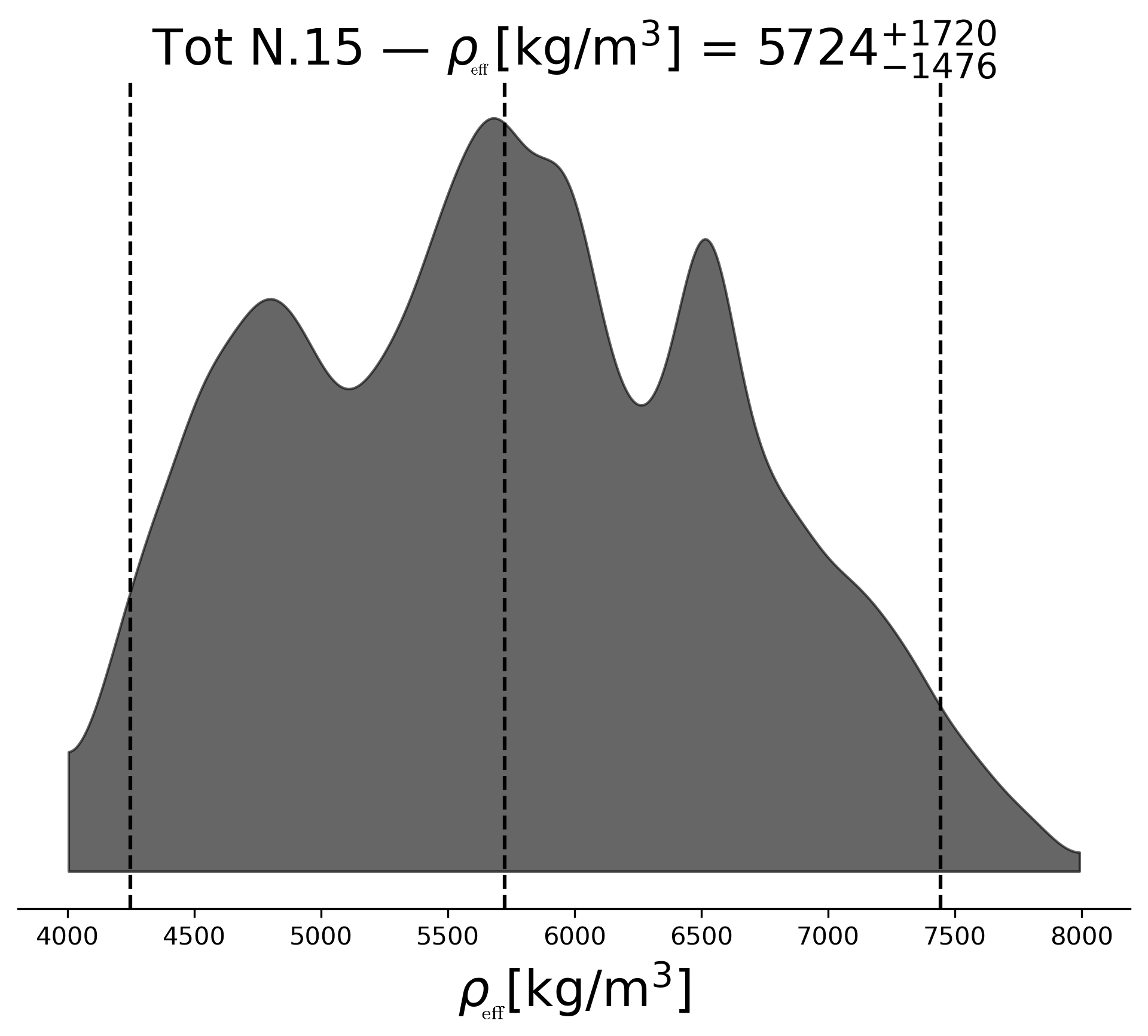}
 
 \caption{Posterior distribution of bulk densities for the two erosion stage model, weighted by the remaining mass at the onset of stage~2. The combined distribution under the principal density prior peaks near $5700~\mathrm{kg\,m^{-3}}$.}
 \label{fig:low_rho_distr}
\end{figure}

\noindent Under the physically motivated principal density prior, these cluster around $\sim\!5700$~kg\,m$^{-3}$ (sample mean $5724$~kg\,m$^{-3}$), with a 95\% credible interval of $\sim\!4200$--$7400$~kg\,m$^{-3}$ (Figure~\ref{fig:low_rho_distr}): substantially higher than typical chondritic values, yet systematically below pure iron. The broader-prior test in Section~\ref{subsec:iron_coeffs} preserves a population-level preference for dense solutions but shows that individual densities can become weakly identifiable; the principal-analysis interval is therefore conditional on the adopted prior.

\begin{figure}
 \centering
 
\begin{minipage}{0.45\linewidth}
   \centering
   \small 20251114\_090102\\
   \includegraphics[width=\linewidth]{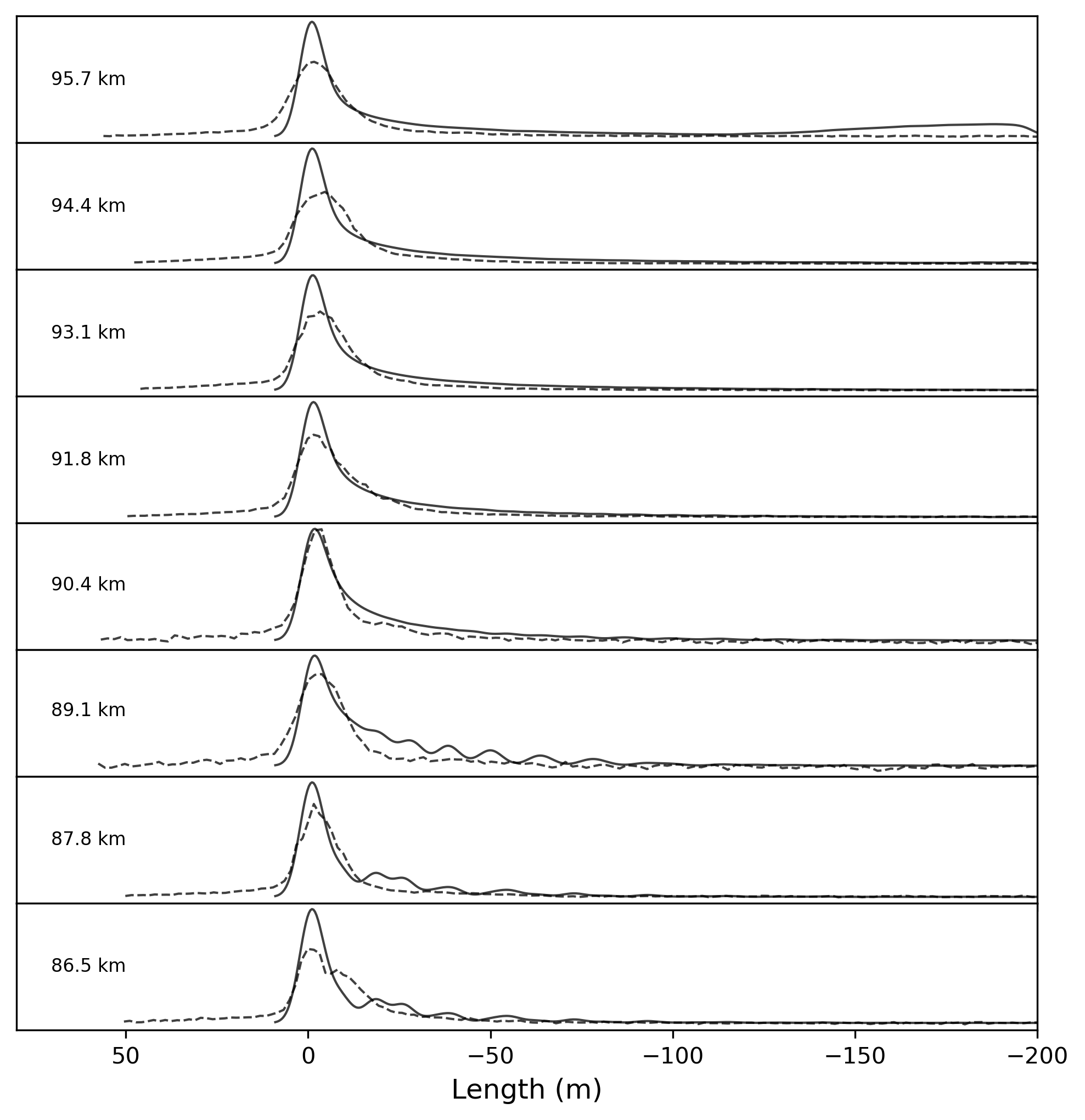}
\end{minipage}
\hfill
\begin{minipage}{0.45\linewidth}
   \centering
   \small 20240713\_031407\\
   \includegraphics[width=\linewidth]{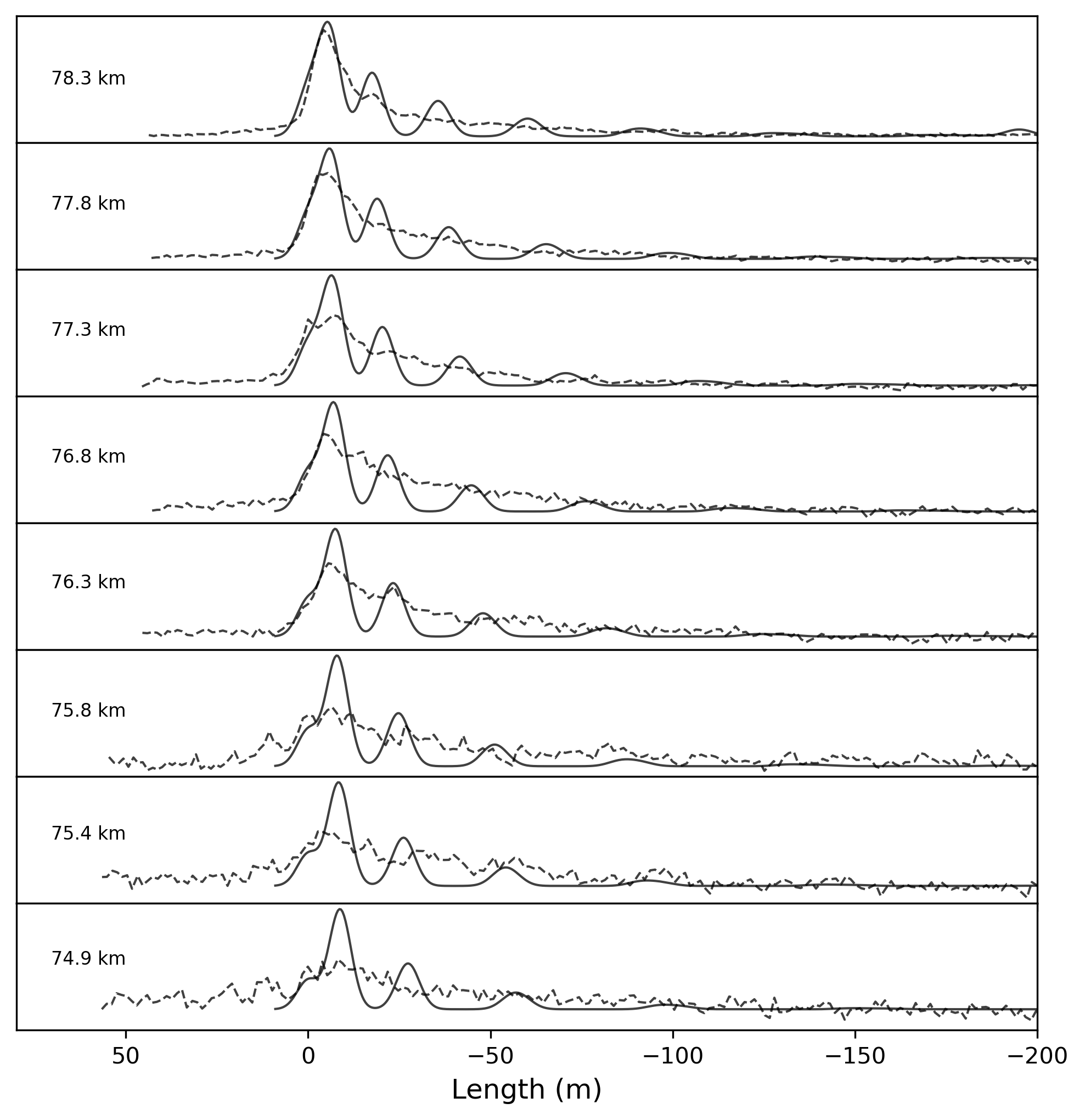}
\end{minipage}\par\smallskip

\begin{minipage}{0.45\linewidth}
   \centering
   \small 20240712\_032806\\
   \includegraphics[width=\linewidth]{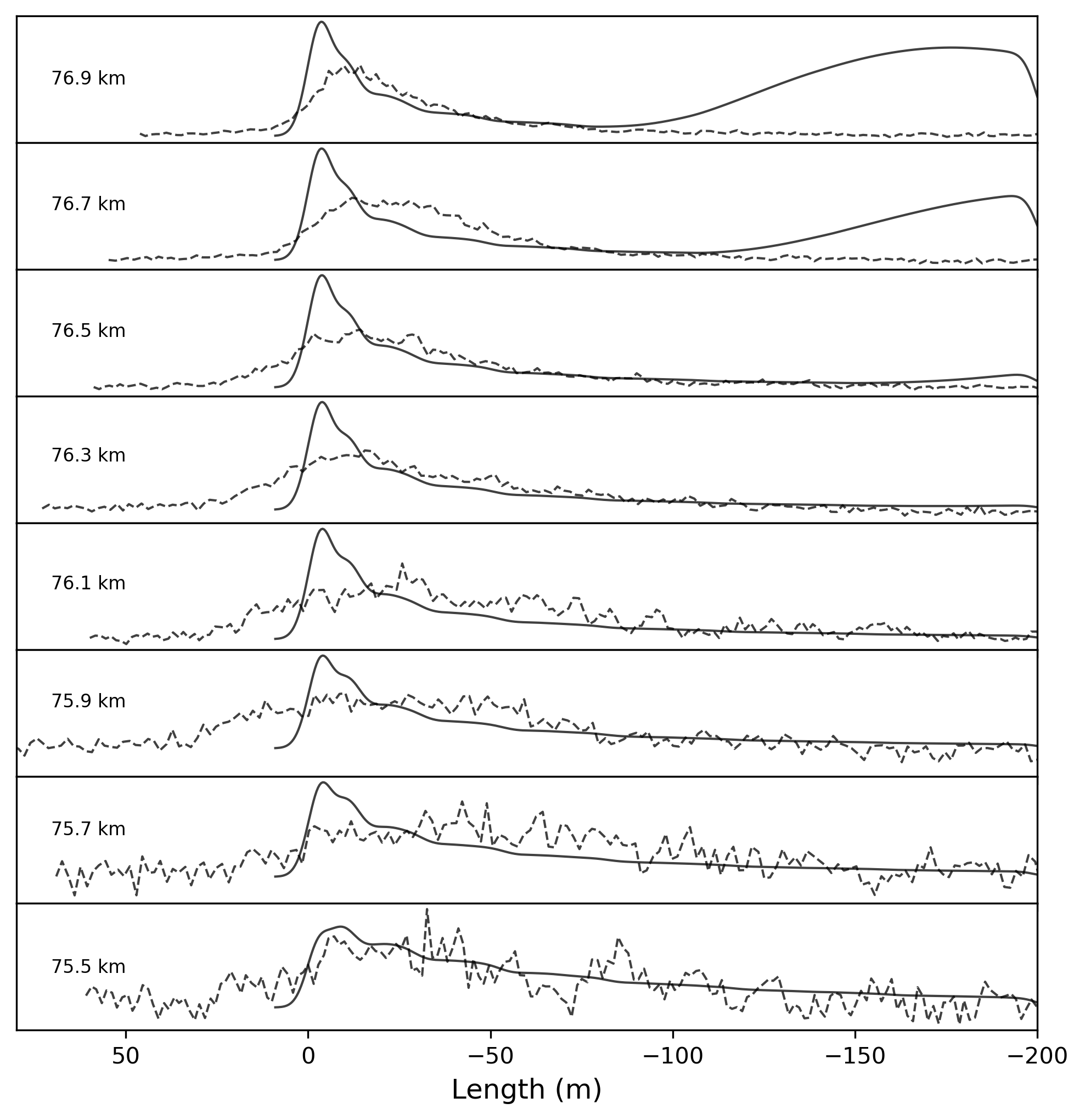}
\end{minipage}
\hfill
\begin{minipage}{0.45\linewidth}
   \centering
   \small 20240503\_032805\\
   \includegraphics[width=\linewidth]{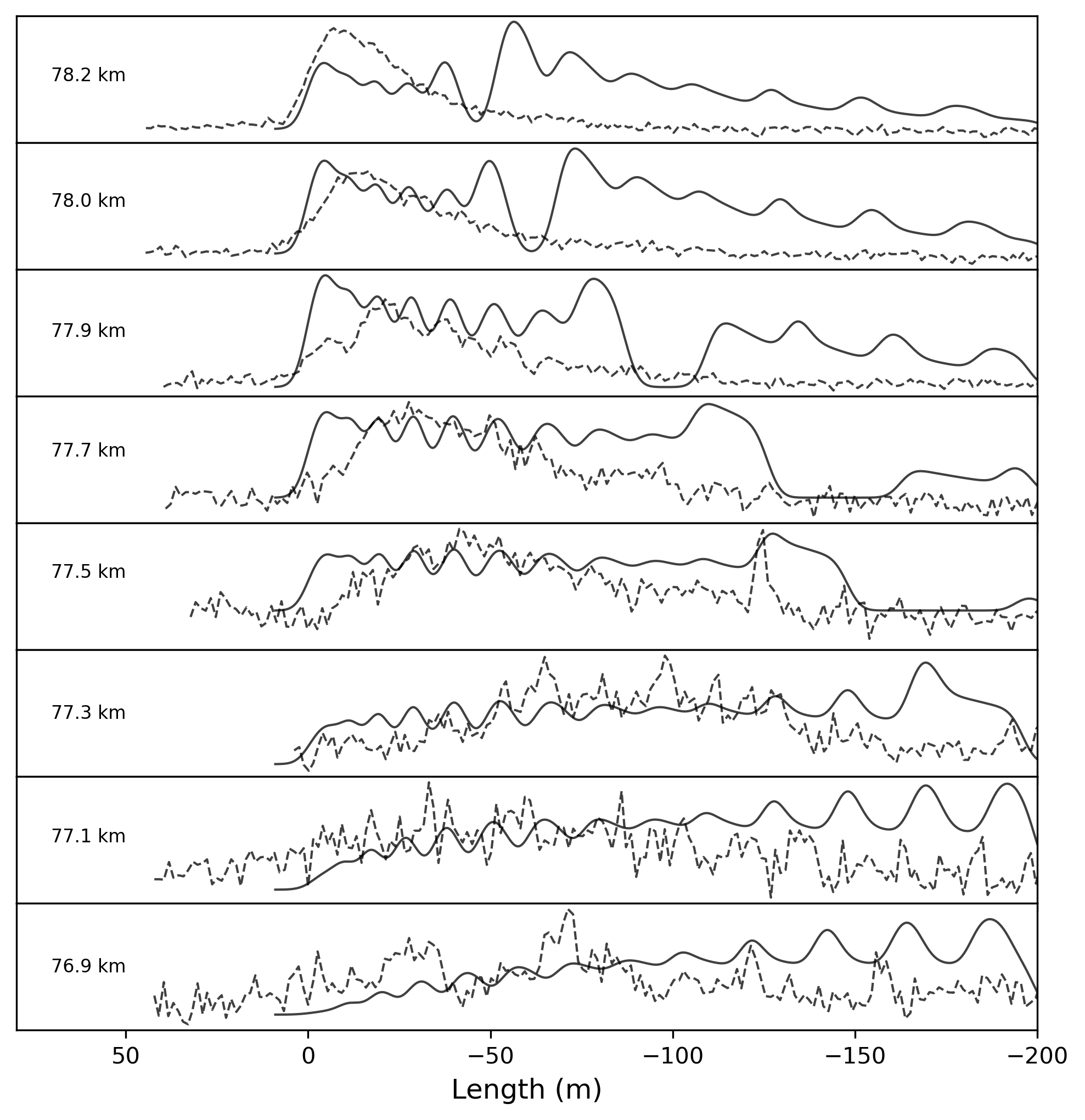}
\end{minipage}\par\smallskip

\begin{minipage}{0.45\linewidth}
   \centering
   \small 20231215\_003736\\
   \includegraphics[width=\linewidth]{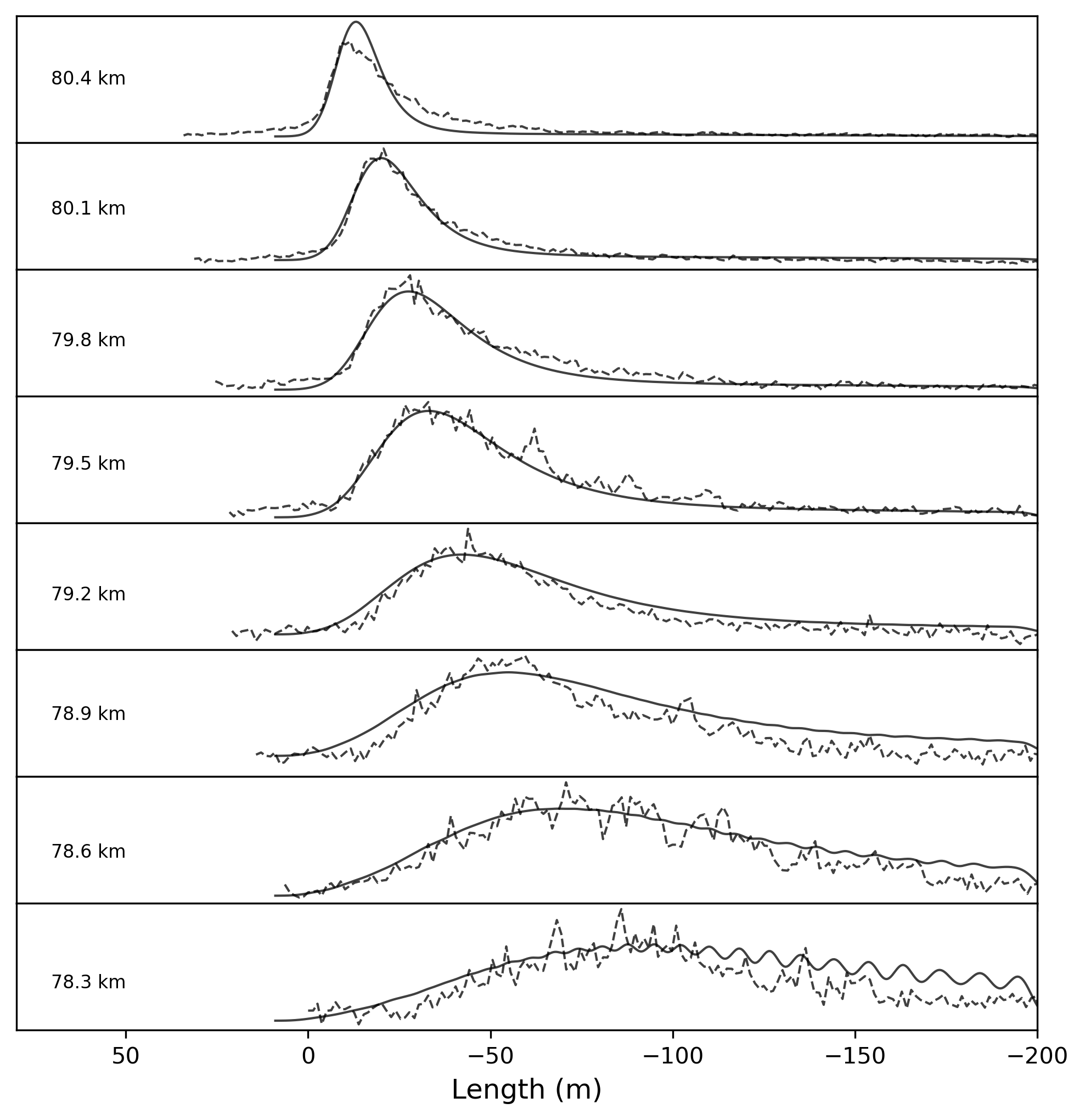}
\end{minipage}
\hfill
\begin{minipage}{0.45\linewidth}
   \centering
   \small 20230919\_034159\\
   \includegraphics[width=\linewidth]{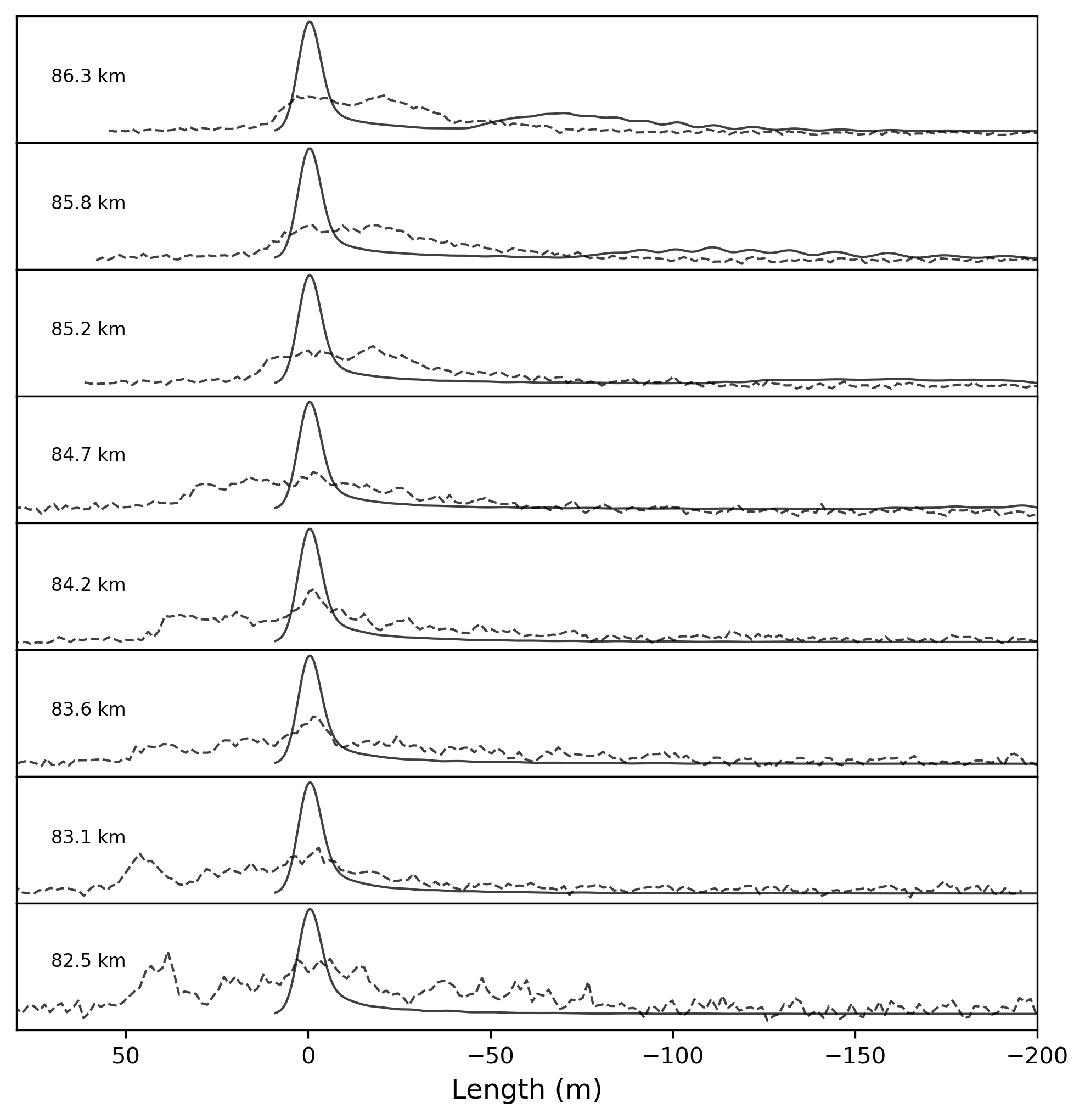}
\end{minipage}
 
 \caption{\change{Wake observations for 6 iron-rich meteors, for the best fit in luminosity and lag, i.e. the simulations with the highest log likelihood for each event.}{Observed (dotted lines) and modeled (solid lines) wake profiles for the six iron meteors with CAMO narrow-field wake measurements, using the maximum-likelihood simulation from the light-curve and lag fit. Intensities are scaled independently in each panel. The wake measurement procedure is described by \citet{Stokan2013, vida2024first}.}}
 \label{fig:wakes_main}
\end{figure}

We also \change{measure wake profiles}{measured wake profiles (i.e. the extended instantaneous luminous ``tail'' of the meteor)} for six events using the \add{CAMO} narrow-field tracking mirrors \change{of CAMO. The wake comparison is shown for the best fit (maximum log-likelihood) simulation selected from the light-curve and dynamic fits; the}{(Figure~\ref{fig:wakes_main}). The} wake was not included in the \change{likelihood function, and all the 6 meteors with wake data are shown in Figure \ref{fig:wakes_main}. Overall, the}{likelihood, so it provides an independent check of the maximum-likelihood simulations. The} model reproduces the observed wake extent and brightness trends to first \change{order. Residuals in}{order, with particularly good agreement for 20231215\_003736 and 20240503\_032805. In} a few cases \change{indicate that the best fit simulation from photometry/dynamics}{the simulation} slightly underestimates the \change{persistence/brightness}{persistence or brightness} of the wake, which \change{can be interpreted}{we interpret} as a difference in the residual refractory fraction of the main \change{fragment relative to the optimum for wake matching.}{fragment. Other samples from the same posteriors match the wake more closely; including the wake in the likelihood would sharpen the posteriors further, but at a steep computational cost.}

\add{The Supplemental Material provides individual posteriors, spectra, and luminous-efficiency sensitivity tests for all 15 meteors.}

\section{Discussion}\label{sec:discussion}

\change{One}{A key} motivation for this study was to reduce the \change{large uncertainty in}{uncertainty in the} daily meteoroid mass influx to \change{Earth}{Earth, and in spacecraft impact risk,} by constraining the physical properties of \change{the dense, Fe-rich meteoroid population that is}{dense, Fe-rich meteoroids, which are} increasingly recognized as an important component of the \remove{meteoroid }influx at low entry speeds \citep{borovivcka2005survey,Capek2019spraying_ablation,Mills2021,kearsley2024cosmic}. In particular, we asked: what are the bulk densities and compositions of \add{the} small iron-rich meteoroids that dominate the Fe-bearing mass input at $v \lesssim 20$~km\,s$^{-1}$, and how do they \change{connect}{relate} to I-type micrometeorites and Fe-bearing meteoritic material recovered on Earth?

\add{Mass-influx and atmospheric metal-chemistry models typically assume chondritic compositions and densities }\citep{Plane2012,Plane2003_earthlayersMeteors}\add{. Spectral surveys and spacecraft impact data already pointed to a substantial Fe-rich component at low speeds and small sizes }\citep{borovivcka2005survey,Mills2021,kearsley2024cosmic}\add{, but direct density constraints were lacking. Our effective bulk densities, $\sim\!4200$–$7400$~kg\,m$^{-3}$, are roughly twice the chondritic value and consistent with Fe-rich material containing Fe–Ni metal and sulfides, possibly with minor silicates, oxides, or porosity; the inversion does not constrain mineral proportions.}

\add{Treating this population as chondritic therefore has several consequences. Spacecraft environment models may underestimate the penetration depth and damage potential of the Fe-bearing component }\citep{Christiansen2001,moorhead2020nasa}\add{; atmospheric models may misplace ablation heights and metal deposition profiles in the mesosphere and lower thermosphere }\citep{helmer1998model,Plane2003_earthlayersMeteors}\add{; and estimates of the meteoritic Fe delivered to the surface and oceans may be biased }\citep{Johnson2001_meteorOceanOrganism}\add{. Incorporating the densities derived here into mass-influx and chemistry models may help reconcile long-standing discrepancies between total influx estimates }\citep{Plane2012}\add{.}

\subsection{Small Iron Meteoroid origins}\label{sec:iron_origins}

Stratospheric micrometeorite collections provide one of the most direct \change{analogues to compare to}{comparisons for} our inferred densities. \citet{love_densities_1994} identified iron–sulfur–nickel (FSN) spherules with densities of 5300, 5400, and 7100~kg\,m$^{-3}$, and noted that troilite (FeS) and nickel sulfide (NiS) have densities of 4700 and 5500~kg\,m$^{-3}$, respectively. These particles are biased toward \change{slow-speed}{slow} meteoroids, the same regime we sample \change{in this study (our meteoroids span}{(most of our meteoroids enter at} 11–22~km\,s$^{-1}$). Deep-sea I-type micrometeorites \change{show bulk densities ranging from 4200 to 5900~kg\,m$^{-3}$ and grain densities from 4500 to 6500~kg\,m$^{-3}$ once tomographic measurements account}{have bulk densities of 4200–5900~kg\,m$^{-3}$ and, once tomography accounts} for an average porosity of $\sim$5\% \change{(0–13\%) \citep{feng_internal_2005}. This overlaps well with the densities inferred for our Fe-rich meteoroids which we assume do not have any}{(0–13\%), grain densities of 4500–6500~kg\,m$^{-3}$ \citep{feng_internal_2005}. Both ranges overlap well with our effective densities, which we model assuming zero} porosity.

On larger scales, carbonaceous and ordinary chondrite-type asteroids dominate the mass of the main belt \citep{DeMeo_Carry_2013}. Some of the associated meteorites \change{are composed of metal-rich chondrules, often}{contain metal-rich impact melt products} up to several millimeters in size \change{\citep{Rubin_1985} \citep{rubin_formation_1999}. comparable to the sizes of}{\citep{Rubin_1985}, and ordinary chondrites also host large metallic Fe–Ni nodules \citep{rubin_formation_1999}, comparable in size to} the meteoroids we observe. \change{\citep{VanNIEKERK_Keil_2011}. These are plausibly the}{Even larger metal-rich grains occur in CB carbonaceous chondrites, and some metal melts in EL3 meteorites reach several millimeters in length \citep{VanNIEKERK_Keil_2011}. These components are a plausible} source population for the mm-sized iron meteoroids we observe at Earth.

In this picture, the parent bodies of such material undergo collisional fragmentation and comminution in space \citep{herzog1999isotopic}, \change{preferentially preserving}{which preferentially preserves} the most refractory and mechanically robust phases, particularly metal and sulfide inclusions. \change{Due to}{Because of} their long collisional \change{lifetimes.}{lifetimes, these products may be over-represented at Earth relative to weaker silicate or carbonaceous material. A cometary example in the same density regime is} Stardust Wild~2 coma particle track \change{98}{98, which} appears to have been composed almost entirely of metallic iron, with an estimated bulk density of $\sim\!5730$~kg\,m$^{-3}$ \change{\citep{iida_threedimensional_2010}, providing a cometary example in the same density regime.}{\citep{iida_threedimensional_2010}. This particle is only 3.92~$\mu$m across, but mm-sized particles, if present, could not have been collected by Stardust.}

These dense Fe-rich grains can survive for \change{extended}{long} periods in interplanetary \change{space,\citep{herzogCosmicRayExposureAges2014}, and can gradually evolving toward near-circular, Earth-crossing orbits through Poynting–Robertson drag.}{space, as also indicated by the higher cosmic-ray exposure ages of iron meteorites \citep{herzogCosmicRayExposureAges2014}, while Poynting–Robertson drag gradually moves them onto near-circular, Earth-crossing orbits.} This offers a natural explanation for why \change{\citep{Vojacek2020} are most abundant below 15~km\,s$^{-1}$, representing nearly 20\% of the total population at these speeds at smaller sizes}{Fe-dominated meteors are more common at small sizes and low speeds: Fe-dominated spectra are found in 3.6\% of cm- to dm-sized fireballs \citep{Vojacek2020}, but in about 20\% of mm-sized meteoroids slower than 15~km\,s$^{-1}$, only a small fraction of which are on cometary orbits} \citep{Mills2021}. Our densities therefore fit \change{comfortably into a picture where the primary mm-sized iron meteoroids we observe,}{a picture in which mm-sized iron meteoroids,} I-type micrometeorites, and dense meteoritic inclusions are different \change{evolutionary manifestations}{stages} of the same collisional and dynamical cascade. % These examples are used as analogues for plausible material density, and not as evidence that the same population dominates at millimetre sizes.

\subsection{Micrometeorite collection biases and meteor detection biases}

\add{Our optical sample is biased toward strongly ablating particles, whereas micrometeorite collections sample survivors that entered slowly enough, or were small enough, to avoid complete destruction. The two populations are therefore only indirectly related.}

\add{Our simulations end once the speed falls below 2.5~km\,s$^{-1}$ or the mass below $10^{-14}$~kg, typically $\sim$5~km after the last luminous detection. The fastest meteoroids are fully ablated, whereas the slowest retain modeled residual masses of typically $\sim10^{-10}$~kg (up to $\sim10^{-8}$~kg in two cases). This final trajectory is unconstrained, so we do not interpret these residuals as surviving material; for typical I-type sizes, any residual luminous flight would be below our detection limit.}

\add{Survival is further complicated by the changing physics after the main luminous phase. Once rapid melting and mass loss have occurred, any remaining droplets or fragments may evolve under conditions where oxidation becomes increasingly important relative to ablation, consistent with the oxide-rich nature of most recovered I-type micrometeorites }\citep{genge2008classification}\add{. Oxidation can strongly suppress evaporation }\citep{genge_OriginsItypeSpherules2016}\add{, potentially increasing survival while lowering the luminous efficiency enough to make such particles undetectable. We therefore cannot exclude that some material survives to the ground as I-type micrometeorites.}

\add{Most I-type micrometeorites, however, likely derive from much smaller precursors than the meteoroids we observe. Primary 10--100~$\mu$m iron particles can melt, oxidize, and survive as w\"ustite--magnetite spherules, with or without relict metal beads, because they decelerate substantially over long ablation intervals }\citep{genge_OriginsItypeSpherules2016, Genge_min_pet_Irons2017}\add{. The Ni--Co, refractory-element, and isotope-corrected Cr--Fe systematics of I-types are also more consistent with oxidized residues of small chondritic FeNi grains than with derivation from much larger pure-iron meteoroids, which would otherwise be expected to produce iron meteorites at the ground }\citep{Genge_min_pet_Irons2017, Rudraswami2014, herzog1999isotopic}\add{.}

\add{Droplets shed by mm-scale iron meteoroids overlap the sizes of I-type cosmic spherules, but they form within an established ablational flow, where vaporization is expected to dominate over oxidation during the brief high-velocity meteor phase }\citep{Capek2019spraying_ablation}\add{. Nevertheless, an unquantified fraction of slower mm-scale iron meteoroids may decelerate enough to leave I-type residues. Thus, while ablation of large iron meteorites is incompatible with I-type production, mm-scale meteoroids generated by collisional grinding of chondritic precursors cannot be excluded as a contributing source. If this population is as large as some studies suggest }\citep[e.g.][]{Mills2021}\add{, residual melt droplets from slow iron meteoroids could account for a significant fraction of I-type micrometeorites.}

\subsection{Orbits and source regions}\label{sec:orbits}

Thirteen of \add{the} fifteen meteors have a \change{Tisserand's}{Tisserand} parameter with respect to Jupiter $T_{\rm J}>3$ \change{(asteroidal-like), with $a\simeq0.87$–$2.37$~AU, fairly circular eccentricities $e\simeq0.12$–$0.61$, $q\simeq0.65$–$1.01$~AU and {$Q\simeq1.01$–$3.81$~AU}, as shown in Table \ref{tab:iron_orbits}.}{(asteroidal), with $a\simeq0.87$–$2.37$~AU, low-to-moderate eccentricities $e\simeq0.12$–$0.61$, $q\simeq0.65$–$1.01$~AU, and $Q\simeq1.01$–$3.81$~AU (Table~\ref{tab:iron_orbits}).} Inclinations are predominantly low (most $i<10^\circ$), consistent with delivery from \change{inner-to-central main-belt pathways into Earth-crossing orbits, followed by PR-drag evolution toward slower, near-circular encounters, as also indicated by the low eccentricity.}{the inner-to-central main belt.} One event is on a Jupiter-family comet \add{(JFC)} orbit with $T_{\rm J}\approx2.50$ (20230919\_034159; $a=3.507$~AU, $e=0.787$, $i=2.78^\circ$), indicating a minor JFC contribution. Another \change{clear outlier is a single meteoroid on a Halley-type with $T_{\rm J}\approx0.39$, retrograde $i\approx174^\circ$, and $v_\infty\approx68$~km\,s$^{-1}$ (20251114\_090102), showing that iron-dominated}{is a clear outlier on a retrograde Halley-type orbit ($T_{\rm J}\approx0.39$, $i\approx174^\circ$, $v_\infty\approx68$~km\,s$^{-1}$; 20251114\_090102), showing that Fe-dominated} spectra can occasionally arrive on HTC-like orbits, in line with \remove{previous findings by }\citet{Mills2021} and \citet{Vojacek2020}.

\change{The Sun-centered ecliptic radiants show that the $T_{\rm J}>3$ group with low orbital inclinations reinforces a common asteroidal class. Events are spread in time and were observed throughout the year, also with no narrow clustering in radiants, giving no evidence of a coherent source.}{The events are spread throughout the year and their radiants show no narrow clustering, giving no evidence of a common source stream; the geocentric radiant distribution is shown in the Supplemental Material.}

\change{Combined with the slow $v_\infty\sim11$–$18$~km\,s$^{-1}$ of the asteroidal group, this supports a scenario of steadily supplied, collisionally processed Fe-bearing material from main-belt sources, with PR drag biasing encounters toward the slow end of the speed distribution, and with occasional admixture from JFC-like and rare HTC-like orbits.}{For mm-sized meteoroids, the present-day orbit is only a snapshot of a long Poynting–Robertson (PR) drag evolution, which circularizes the orbit, raises $T_{\rm J}$, and lowers the encounter speed; $T_{\rm J}$ is therefore diagnostic of source only statistically, not for individual events. Together with the low $v_\infty\sim11$–$18$~km\,s$^{-1}$ of the asteroidal group, the orbits support a steady supply of collisionally processed Fe-bearing material from main-belt sources, with PR drag biasing encounters toward low speeds, and occasional contributions from JFC-like and rare HTC-like orbits.}

\remove{These orbits suggest a very long-lived, highly PR-evolved population, which may have taken millions of years (or longer) to reach Earth from the main-belt. }

\begin{sidewaystable*} 
\centering
\scriptsize
\renewcommand{\arraystretch}{1.4}
\caption{Orbital and physical parameters for observed iron-rich meteors, shown in reverse chronological order. 
Here $v_\infty$ is the pre-atmospheric speed including the effects of gravity, $T_\mathrm{J}$ is the Tisserand parameter with respect to Jupiter,  
$\lambda_\mathrm{g}$ and $\beta_\mathrm{g}$ are the Sun-centered ecliptic geocentric radiant longitude and latitude in the J2000 frame, 
$\lambda_\odot$ is the solar longitude at the time of observation, 
$\rho$ is the effective bulk density with the 95 confidence interval, $m_\mathrm{init}$ is the initial mass, 
$D_\mathrm{init}$ is the initial diameter estimated from our Dynesty modeling, and $\tau$ is the adopted luminous efficiency selected from the energy and temperature admissibility criteria described in the main text.}
\label{tab:iron_orbits}
\begin{tabular}{lcccccccccccccc}
\hline
Meteor & $a$ (AU) & $e$ & $i$ ($^\circ$) & $q$ (AU) & $Q$ (AU) & $v_\infty$ (km s$^{-1}$) & $T_\mathrm{J}$ &
$\lambda_\mathrm{g}$ ($^\circ$) & $\beta_\mathrm{g}$ ($^\circ$) & $\lambda_\odot$ ($^\circ$) &
$\rho$ (kg m$^{-3}$) & $m_\mathrm{init}$ (kg) & $D_\mathrm{init}$ (mm) & $\tau$ (\%) \\
\hline
20251114\_090102 & 3.788 & 0.817 & 173.97 & 0.694 & 6.881 & 68.03 & 0.395 &
159.94 &  -3.03 & 231.89 &
$5159_{-916}^{+1596}$ & $2.33 \cdot 10^{-5}$ & 2.1 & 0.08 \\
20240713\_031407 & 2.371 & 0.605 &   6.14 & 0.936 & 3.806 & 16.09 & 3.263 &
255.14 &  19.28 & 110.90 &
$6404_{-1172}^{+317}$ & $1.06 \cdot 10^{-4}$ & 3.2 & 0.3 \\
20240712\_032806 & 1.759 & 0.424 &   8.98 & 1.013 & 2.505 & 13.64 & 3.999 &
215.48 &  44.11 & 109.95 &
$5510_{-1276}^{+1709}$ & $4.25 \cdot 10^{-4}$ & 5.3 & 0.08 \\
20240503\_032805 & 1.632 & 0.420 &   0.67 & 0.947 & 2.317 & 13.95 & 4.206 &
188.81 &   2.72 &  42.86 &
$5690_{-434}^{+571}$ & $6.64 \cdot 10^{-5}$ & 2.8 & 0.3 \\
20231215\_003736 & 2.231 & 0.572 &   3.06 & 0.954 & 3.508 & 14.22 & 3.405 &
 31.09 & -12.90 & 262.43 &
$6942_{-1056}^{+686}$ & $1.02 \cdot 10^{-4}$ & 3.0 & $\sim$0.3 \\
20230919\_034159 & 3.507 & 0.787 &   2.78 & 0.745 & 6.269 & 21.71 & 2.495 &
341.53 &  -5.11 & 175.64 &
$5903_{-563}^{+935}$ & $6.41 \cdot 10^{-6}$ & 1.3 & 3 \\
20230720\_025144 & 0.870 & 0.217 &   0.30 & 0.681 & 1.058 & 11.98 & 6.781 &
332.91 &  -1.81 & 116.85 &
$4899_{-574}^{+853}$ & $1.92 \cdot 10^{-5}$ & 1.9 & 3 \\
20210813\_022604 & 1.752 & 0.439 &   0.53 & 0.983 & 2.521 & 13.19 & 4.013 &
268.57 &  -2.62 & 140.29 &
$6522_{-1734}^{+1139}$ & $1.84 \cdot 10^{-4}$ & 3.9 & 0.3 \\
20210704\_080241 & 1.213 & 0.206 &   0.22 & 0.964 & 1.463 & 12.07 & 5.235 &
253.21 &  -1.49 & 102.28 &
$4935_{-883}^{+1761}$ & $1.27 \cdot 10^{-4}$ & 3.6 & 0.3 \\
20210314\_052208 & 1.971 & 0.566 &   3.34 & 0.856 & 3.086 & 17.09 & 3.654 &
152.27 &   8.97 & 353.56 &
$4730_{-572}^{+2434}$ & $1.60 \cdot 10^{-4}$ & 4.0 & 0.08 \\
20201012\_071622 & 0.901 & 0.121 &   0.39 & 0.792 & 1.010 & 11.31 & 6.600 &
 76.37 &   5.30 & 199.14 &
$5855_{-1434}^{+1060}$ & $7.26 \cdot 10^{-5}$ & 2.9 & 0.3 \\
20200819\_045737 & 1.581 & 0.435 &   1.33 & 0.894 & 2.268 & 14.64 & 4.284 &
302.31 &   4.65 & 146.40 &
$5524_{-728}^{+971}$ & $3.97 \cdot 10^{-4}$ & 5.2 & 0.08 \\
20200818\_050224 & 1.055 & 0.274 &   7.39 & 0.767 & 1.344 & 14.12 & 5.790 &
329.82 & -25.42 & 145.44 &
$4843_{-770}^{+1050}$ & $4.02 \cdot 10^{-5}$ & 2.5 & 0.3 \\
20190704\_072615 & 1.002 & 0.347 &  20.80 & 0.654 & 1.350 & 18.31 & 5.963 &
301.26 &  42.15 & 101.80 &
$6820_{-1622}^{+951}$ & $5.55 \cdot 10^{-5}$ & 2.5 & $\sim$0.3 \\
20181231\_023918 & 1.510 & 0.386 &   1.18 & 0.927 & 2.093 & 13.34 & 4.440 &
 65.68 &  -5.50 & 279.09 &
$6177_{-1390}^{+1559}$ & $1.14 \cdot 10^{-4}$ & 3.3 & 0.3 \\
\hline
\end{tabular}
\end{sidewaystable*}

 % The asteroidal-like iron meteors share Earth-like perihelia ($q\sim0.7$–$1.0$~AU) and aphelia interior to or not far beyond the main belt ($Q\lesssim3.8$~AU), with modest inclinations. This points to steady-state delivery of dense, Fe-bearing material from inner-belt reservoirs, with occasional admixture from JFC-like orbits and rare HTC injections.
 
\subsection{Model assumptions}
\label{subsec:iron_coeffs}

Our \change{inferences of plausible luminous efficiencies and thus the bulk densities rely on specific}{selection of luminous efficiency, and hence the inferred masses and densities, relies on} assumptions about the thermophysical properties of Fe-rich material and on how aerodynamic heating couples to the body. The effective melting temperature of an \change{“iron meteoroid”}{``iron meteoroid''} is not unique: arc-jet tests on pure iron meteorites show molten surface layers reaching $\sim\!2000$~K in high-enthalpy flow \citep{wang2024study}, whereas troilite (FeS) melts near $\sim\!1100$–1200~K \citep{mare2014restriction}. To avoid speculative tuning and to anchor the model in well-characterized data, we adopt the melting point of pure iron in \change{vacuum as the operational high-temperature threshold,}{vacuum,} a value used in satellite re-entry modeling \citep{ESTIMATE2025}. % and with our emphasis on relatively slow events where Fe-rich phases can remain partially solid/molten along much of the luminous path.

\add{The adopted density bounds also influence several individual posteriors. In the principal analysis, the 2.5th percentile of $\rho$ lies within $\sim$100~kg\,m$^{-3}$ of the 4000~kg\,m$^{-3}$ lower bound for 9 of the 15 events, and the 97.5th percentile of $\rho_2$ lies within $\sim$100~kg\,m$^{-3}$ of the 8000~kg\,m$^{-3}$ upper bound for 9 events; Table~S1 of the Supplemental Material identifies each case. The population density estimate is therefore partly informed by the physically motivated prior, and we do not interpret it as independent of that prior.}

\add{We tested this dependence in the Supplemental Material by re-running all events with a much broader density prior of $2000$--$10000~\mathrm{kg\,m^{-3}}$, a single effective bulk density throughout the trajectory, and event-specific luminous efficiencies estimated from a temperature-dependent specific-heat model for iron. The resulting population posterior still favors high densities (median $7575~\mathrm{kg\,m^{-3}}$; 95\% credible interval $2998$--$9905~\mathrm{kg\,m^{-3}}$) but spans much of the broad prior: the population-level preference for dense meteoroids persists, whereas the densities of several individual events become only weakly identifiable. The upward shift relative to the principal analysis reflects the covariance between luminous efficiency, mass, and density: a higher $\tau$ implies a smaller mass, and the inversion compensates for the resulting stronger deceleration with a higher density. We therefore treat the broad-prior run as a test of prior dependence and parameter degeneracy, not as a more precise alternative density estimate.}

\change{We expect real meteoroids to be heterogeneous (Fe–Ni–S mixtures, metal–sulfide inter-growths), but precise high-temperature thermophysical data for these specific mixtures are scarce. As a pragmatic starting point, we use iron end-member properties and treat plausible Fe–Ni–S variability (heat capacity, latent heat, melt point) as likely to produce of order-tens-of-percent variations.}{Real Fe-rich meteoroids are likely heterogeneous, containing Fe–Ni metal, sulfides, and possibly silicates, oxides, or other phases, but high-temperature thermophysical data for such mixtures are scarce. We therefore use the properties of pure iron as a pragmatic end member. Multi-component material may begin melting over a solidus--liquidus interval below the pure-iron melting point; this would mainly affect the thermal selection of luminous efficiency, and hence the inferred initial mass, but not substantially the density.} % In practice, such variability changes the energy needed to initiate melting by at most order-unity factors, which, given the exponential atmospheric density profile,translates to only a {few kilometers} shift in melt onset. At the encounter speeds here can be relevant for exact timing but not a first-order driver of the inferred bulk densities. % These values should therefore be viewed as a well-motivated {initial guess}; tighter constraints would require dedicated high-$T$ measurements and explicit marginalization over composition, which we defer to future work.

\change{However, at those altitudes the day-to-day}{At the observed altitudes, day-to-day variations in} atmospheric mass density \change{variations are up to $\sim$25\% \citep{Vida2021} which affect the}{reach $\sim$25\% \citep{Vida2021}, affecting} meteoroid deceleration, dynamic pressure, and energy deposition; in our framework, this couples to luminous efficiency and thus to \add{the} inferred bulk density. This \change{is a community-wide systematic that}{community-wide systematic} sets a floor on absolute accuracy. Its impact here is mitigated by jointly fitting photometry and dynamics, \change{simple thermal-admissibility checks, and}{by the thermal admissibility checks, and by} using meteors observed \change{across the year to average out the effects of atmospheric mass density variation.}{throughout the year, which averages out these variations.} % ANY ARGUMENT ABOUT THE DENSITY UNCERTANTY WULD INVALIDATE ANY METEOR RESULTS IN ANY RESEARCH NOT JUST OURS SPECIFCATTELLY AS IN OUR CASE WOULD BATER FOR THE ENRGY BANCE AND TE SELECTION FO THE LUMINOUSE EFFICY BUT ALSO THE FIT WULD VAY POINTING TOWARD OTER RESULTS, LOWER DENSITY ATMOSPHERE WOULD REQUIRE LESS DENSE METEORID AD VICEVERSA, THIS COULD POTENTIALLY INCREASE OUR DENISYT UNCERTANTI AS A WHOLE 

\change{Lastly,}{Finally,} we assume a heat-transfer coefficient \change{$\Lambda=1$ for millimeter-scale bodies.}{$\Lambda=1$.} For compact, dense \change{particles at the observed heights, the flow remains attached and a strong,}{mm-scale particles, a} protective vapor layer is difficult to sustain \change{(iron}{because iron} vapor pressures are low at \change{relevant temperatures), so most}{the relevant temperatures, so most of the} incident kinetic energy is available to heat and ablate the surface \citep{Bronsthen1983}. \change{We conducted a sensitivity analysis with $\Lambda=0.5$, which}{A sensitivity test with $\Lambda=0.5$} showed that very few events \change{reach the required melting temperature}{then reach the melting temperature,} and that the received energy falls short of the \remove{required }heat of fusion; reproducing the observed light curves would \change{then demand a commensurately}{require a correspondingly} higher luminous efficiency. \change{This highlights the expected coupling: lowering $\Lambda$ requires raising $\tau$ to fit the same photometry/thermal thresholds. Given our meteoroid scale-size and composition,}{A lower $\Lambda$ must therefore be compensated by a higher $\tau$. Given the size and composition of our meteoroids,} $\Lambda=1$ remains the most \remove{conservative and }physically motivated choice \citep{khanukaeva2004calculation}, and our \change{conclusions about the bulk density}{density conclusions} are robust to reasonable $\Lambda$–$\tau$ trade-offs.

\section{Conclusions}\label{sec:conclusions}

We modeled 15 Fe-rich meteors observed with CAMO and EMCCD cameras using a Bayesian droplet-spraying erosion model \citep{borovivcka2007atmospheric,Capek2019spraying_ablation,vovk2026inferring}. The model reproduces their light curves and deceleration while satisfying thermal constraints on melting and droplet shedding.

Under the physically motivated principal density prior, inferred effective bulk densities cluster around $5700_{-1400}^{+1700}$~kg\,m$^{-3}$, exceeding typical chondritic values but remaining below pure iron, consistent with Fe-rich mixtures. Thermal admissibility supports luminous efficiencies of 0.08--3\%, with nine events favoring approximately 0.3\%.

The density range overlaps that of Fe-rich micrometeorites \citep{love_densities_1994,feng_internal_2005}, supporting a connection between iron meteors, I-type micrometeorites, and metal-rich meteoritic inclusions. However, optical observations preferentially sample strongly ablating particles, whereas recovered micrometeorites represent surviving material, preventing a direct correspondence.

These results remain conditional on assumptions about luminous efficiency, heat transfer, and density priors. The broader-prior sensitivity test retains the population-level preference for dense solutions but shows that individual density estimates can be weakly identifiable and prior dependent. Further observations and thermophysical constraints are needed to refine these properties. Including this dense population in meteoroid environment models could improve estimates of mass influx, atmospheric metal delivery, and spacecraft impact risk.

\section{Supporting Information}

The Supporting Information provides model fits, parameter estimates, individual posteriors, radiant distributions, and spectra for the 15 iron-rich meteors (Text S1). We also assess the sensitivity of the inferred masses and densities to the adopted luminous efficiency (Text S2) and derive independent, event-specific luminous efficiencies using a thermophysical model for iron. These estimates are applied in a validation analysis with broader density priors and a single effective bulk density using a temperature-dependent specific heat capacity \citep{shomate1946thermodynamic}, to test the robustness of the inferred high-density population (Text S3).

\clearpage

\section*{Open Research}

The complete dataset and software used in this study are publicly
available together in the Mendeley Data archive
\textit{Physical Parameters of Iron Meteoroids}, Version 3 [{Dataset and Software}]
\citep{Vovk2026IronMeteoroidsData}, at
\url{https://doi.org/10.17632/cwtk32p8rm.3}.
This contains both the research data and ZIP archives
of the WesternMeteorPyLib and RMS source code used in this work.
The same DOI therefore serves as the persistent identifier for
both the dataset and the archived software.
The corresponding software development repositories are available at
\url{https://github.com/wmpg/WesternMeteorPyLib} and
\url{https://github.com/CroatianMeteorNetwork/RMS}.

\section*{Declaration of generative AI and AI-assisted technologies in the writing process}

During the preparation of this work the authors used ChatGPT in order to improve language and readability. After using this tool/service, the authors reviewed and edited the content as needed and take full responsibility for the content of the publication.

\section*{Conflict of Interest declaration}
The authors declare there are no conflicts of interest for this manuscript.
%Please include a comprehensive conflict of interest statement that reflect all conflicts of interest for all involved authors. If there are no conflicts of interest please state, “The authors declare there are no conflicts of interest for this manuscript.”

\acknowledgments
MVo, PGBr, DVi, MCa and MMa were supported in part by the NASA Meteoroid Environment Office under cooperative agreement 80NSSC24M0060 and also MVo by the European Space Agency (ESA) through Contract Number 4000145350, as part of the ESA Initial Support for Innovation (EISI) program. The authors would like to thank Dr. Bill Cooke, Dr. Mark Millinger and Dr. Daeyoung Lee for providing insight and expertise that assisted the research. We thank Z. Krzeminski for help in optical data reduction and R.~L.~Dewsnap for the help with the spectra data extraction.

%, RLDe
      
\clearpage

%%%%%%%%%%%%%%%%%%%%%%%%%%%%%%%%%%%%%%%%%%%%%%%
% REFERENCES and BIBLIOGRAPHY
%
% \bibliography{<name of your .bib file>} don't specify the file extension
% don't specify bibliographystyle
%
%%%%%%%%%%%%%%%%%%%%%%%%%%%%%%%%%%%%%%%%%%%%%%%

\bibliography{references}

% Supporting information is included in the same PDF, after the references.
\clearpage
% Included by Main-rev3.tex after the bibliography; compile Main-rev3.tex.
% This file deliberately has no standalone preamble or document environment.
\begingroup
\setcounter{figure}{0}
\setcounter{table}{0}
\setcounter{equation}{0}
\renewcommand{\thefigure}{S\arabic{figure}}
\renewcommand{\thetable}{S\arabic{table}}
\renewcommand{\theequation}{S\arabic{equation}}
\section*{Supporting Information}

%% ------------------------------------------------------------------------ %%
%
%  TEXT
%
%% ------------------------------------------------------------------------ %%

\noindent\textbf{Contents of this file}
%%%Remove or add items as needed%%%
\begin{enumerate}
\item Text S1: Main-analysis results for the 15 iron-rich meteors
\item Text S2: Sensitivity to the adopted luminous efficiency
\item Text S3: Independent thermophysical estimate of luminous efficiency and broad-prior validation
\item Tables \ref{tab:phys-prop-x-case} and \ref{tab:phys_validation_broadpriortable}
\item Figures \ref{fig:all_fits_2} to \ref{fig:posteriordistribwide}
% %if Tables are larger than 1 page, upload as separate excel file
% \end{enumerate}
% \noindent\textbf{Additional Supporting Information (Files uploaded separately)}
% \begin{enumerate}
% \item Captions for Datasets S1 to Sx
% \item Captions for large Tables S1 to Sx (if larger than 1 page, upload as separate excel file)
% \item Captions for Movies S1 to Sx
% \item Captions for Audio S1 to Sx
\end{enumerate}

\noindent\textbf{Introduction} 
%Type or paste your text here. The introduction gives a brief overview of the supporting information. You should include information %about as many of the following as possible (when appropriate):
% 1. a general overview of the kind of data files;
% 2. information about when and how the data were collected or created;
% 3. a general description of processing steps used;
% 4. any known imperfections or anomalies in the data.

Here we present supplementary material that supports and extends the analysis in the main text. Text S1 presents the detailed supplementary results for the 15 iron-rich meteors under the principal analysis, including their population-level radiant distribution, spectral context where available, summary physical parameters, and the individual posterior distributions used to assess how well each event is constrained. Text S2 examines how the inferred mass and density distributions respond to the three fixed luminous-efficiency hypotheses used in the principal analysis. Text S3 provides an independent thermophysical estimate of luminous efficiency and uses these event-specific values in a broad-prior, single-density validation to test the robustness of the inferred high-density population.

\noindent\textbf{Text S1. Main-analysis results for the 15 iron-rich meteors}
\label{sec:15-meteor}

The results presented in this section correspond to the principal analysis described in the main paper. Each of the 15 meteors was independently modeled using the three fixed luminous-efficiency hypotheses $\tau=0.08\%$, $\tau=0.3\%$, and $\tau=3\%$. The preferred solution for each event was selected using the combined photometric, dynamical, temperature, and energy admissibility criteria described in the main text. The purpose of this section is to provide a more complete population-level and event-level view of those preferred solutions than can be included in the main manuscript.

Figures~\ref{fig:all_fits_2} and \ref{fig:all_fits_3} present the best fit model results (i.e. the simulation with the highest log likelihood) for the other 10 events not shown in the main text. Each panel compares the observed and simulated trajectories, including luminosity, absolute magnitude, velocity, and lag as functions of height. The labels indicate the camera used: cameras marked with {G} are EMCCD, those with {K} are CAMO wide-field, and those with {T} are CAMO narrow-field. These plots highlight the overall quality of the fits achieved with the hybrid iron erosion model, demonstrating consistent agreement across multiple meteors. % introduced in Section~\ref{sec:iron_model}
%The table \ref{tab:phys_prop_x_case} shows the median and 95 credible interval of the posterior distribution of each physical parameter for all of the 15 meteors.

The Sun-centered ecliptic radiant distribution is shown in Figure~\ref{fig:radiantGEO}. The 15 iron-rich meteors are broadly distributed across the sporadic radiant background and do not define a distinct compact source. There is a mild tendency for the events to lie closer to the ecliptic plane, but the sample does not show evidence for a single dominant radiant concentration. This supports the interpretation in the main text that the observed iron-rich meteoroids are part of the broader sporadic population rather than members of one obvious common stream or source region.

The spectral observations provide an independent compositional context for the modeled physical properties. Spectra are available for six events and are shown in Figure~\ref{fig:spectra}. These events show Fe-dominated emission, although the signal quality and the relative strength of the weaker lines vary between meteors. The spectral measurements are used as independent evidence that these objects are Fe-rich; the density inversion itself does not uniquely determine mineralogical composition.

Table~\ref{tab:phys-prop-x-case} summarizes the preferred principal-analysis solution for all 15 meteors. For each event, the table reports the adopted luminous efficiency together with the median and $95\%$ credible interval of the fitted physical parameters. The table therefore provides the numerical summary of the same solutions discussed in the main manuscript while allowing the event-to-event variation in mass, density, erosion behaviour, and uncertainty to be inspected directly.

The complete individual posterior distributions are shown in Figures~\ref{fig:posterior-20181231-023918}--\ref{fig:posterior-20251114-090102}. These plots are included to show information that is not visible from the population medians alone. In particular, they allow the width of the posterior distributions, covariance between parameters, possible multimodality, and proximity to the adopted prior limits to be evaluated separately for each meteor. Some events are tightly constrained in several parameters, whereas others retain broader density, ablation, or erosion solutions despite providing satisfactory fits to the observed luminosity and dynamics.

The event-level posteriors are also important for interpreting the population density result. The principal analysis was designed as a common framework for the full iron-rich sample rather than as a separate physical model optimized for each individual meteor. Consequently, the posterior width varies according to the amount and quality of observational information available for each event. Meteors with more measurable deceleration and better coverage of the luminosity evolution generally provide stronger constraints, while events with weaker dynamical leverage can retain broad or correlated density solutions. The individual posterior plots therefore complement the combined density distribution and prevent the population median from being interpreted as an equally precise density measurement for every meteor.

Taken together, the radiant distribution, spectral observations, numerical posterior summaries, and individual posterior distributions provide the detailed supporting context for the 15 principal-analysis solutions. They show that the sample is compositionally and dynamically consistent with a population of Fe-rich, comparatively dense sporadic meteoroids, while also making clear that the precision of the recovered physical parameters differs from event to event.

\noindent\textbf{Text S2. Sensitivity to the adopted luminous efficiency}
\label{sec:supp-alltau-rho}

Before selecting the preferred luminous efficiency using the temperature and energy admissibility criteria described in the main text, all 15 meteors were independently modeled using the three fixed luminous-efficiency hypotheses $\tau=0.08\%$, $\tau=0.3\%$, and $\tau=3\%$. The model configuration and density priors were otherwise unchanged. These three runs therefore provide a direct test of the influence of luminous efficiency on the inferred mass and density distributions before applying any thermophysical selection criterion.

The strongest dependence is seen in the inferred initial mass. The median population mass decreases from $3.64\times10^{-4}~\mathrm{kg}$ for $\tau=0.08\%$, to $1.01\times10^{-4}~\mathrm{kg}$ for $\tau=0.3\%$, and to $1.11\times10^{-5}~\mathrm{kg}$ for $\tau=3\%$. A lower luminous efficiency requires a larger meteoroid mass to reproduce the same observed luminosity, whereas a higher luminous efficiency requires less mass.

The density parameters vary much less strongly. The median first-stage density changes from $5375~\mathrm{kg\,m^{-3}}$ for $\tau=0.08\%$, to $5531~\mathrm{kg\,m^{-3}}$ for $\tau=0.3\%$, and to $5703~\mathrm{kg\,m^{-3}}$ for $\tau=3\%$. The corresponding median second-stage density changes from $6774~\mathrm{kg\,m^{-3}}$, to $6920~\mathrm{kg\,m^{-3}}$, and to $7376~\mathrm{kg\,m^{-3}}$, respectively. Thus, increasing the luminous efficiency produces a strong reduction in inferred mass but only a moderate shift toward higher density. This behaviour is expected because a smaller body produced by a higher luminous efficiency must remain sufficiently dense to reproduce the measured deceleration.

Figure~\ref{fig:density-3LumEff} shows the corresponding mass-weighted effective-density distributions for the three fixed luminous efficiencies. These results are consistent with the mass--density luminous efficiency relation described in \cite{vovk2026inferring}. They also provide the context for the independent continuous luminous-efficiency calculation described in Text~S3, where the thermophysical properties of iron are used to estimate an event-specific value of $\tau$ rather than selecting only among the three discrete hypotheses.

\noindent\textbf{Text S3. Independent thermophysical estimate of luminous efficiency and broad-prior validation}
\label{sec:supp-tau-energy}

The principal analysis selected among the three discrete luminous-efficiency hypotheses using the temperature and energy admissibility criteria described in the main text. As an additional validation, we independently estimated a continuous luminous efficiency for each meteor using a temperature-dependent specific-heat model for iron.

The calculation assumes that the rapid increase in luminosity at the modeled erosion height $h\sb{e}$ corresponds approximately to the point at which the meteoroid has absorbed sufficient energy to heat the Fe-rich material to the melting temperature of iron and provide the latent heat required for fusion. The specific energy required for this transition is

\begin{equation}
q\sb{\mathrm{Fe}}
=
\int\sb{T\sb{0}}^{T\sb{f}}
c\sb{p,\mathrm{Fe}}(T)\,dT
+
L\sb{f},
\label{eq:iron-required-specific-energy}
\end{equation}

where $T\sb{0}$ is the initial meteoroid temperature, $T\sb{f}=1811~\mathrm{K}$ is the adopted melting temperature of iron, $L\sb{f}$ is the latent heat of fusion, and $c\sb{p,\mathrm{Fe}}(T)$ is the temperature-dependent specific heat capacity of iron from the Shomate Equation \cite{shomate1946thermodynamic}. For a meteoroid with initial mass $m\sb{0}$, the corresponding total energy requirement is

\begin{equation}
E\sb{\mathrm{Fe}}
=
m\sb{0}q\sb{\mathrm{Fe}}.
\label{eq:iron-required-total-energy}
\end{equation}

The luminous efficiency determines the mass required to reproduce the observed luminosity. The meteor luminosity is related to the kinetic-energy loss rate through

\begin{equation}
I(t)
=
\tau
\left(
-\frac{dE\sb{k}}{dt}
\right),
\label{eq:lum-eff-energy-relation}
\end{equation}

where $I(t)$ is the observed meteor luminosity and $E\sb{k}$ is the meteoroid kinetic energy. A lower luminous efficiency therefore requires a larger initial mass to reproduce the same measured luminosity, whereas a higher luminous efficiency requires a smaller mass.

% For each meteor, the luminous efficiency was varied and the corresponding initial mass and pre-erosion energy deposition were recalculated. 
The cumulative energy absorbed by the meteoroid before reaching the erosion height is denoted by

\begin{equation}
E\sb{\mathrm{abs}}(h\sb{e};\tau).
\end{equation}

The thermophysically estimated luminous efficiency, $\tau\sb{\mathrm{Fe}}$, was defined by the condition

\begin{equation}
E\sb{\mathrm{abs}}
\left(
h\sb{e};
\tau\sb{\mathrm{Fe}}
\right)
=
m\sb{0}
\left(
\tau\sb{\mathrm{Fe}}
\right)
\left[
\int\sb{T\sb{0}}^{T\sb{f}}
c\sb{p,\mathrm{Fe}}(T)\,dT
+
L\sb{f}
\right].
\label{eq:tau-energy-condition}
\end{equation}

Thus, $\tau\sb{\mathrm{Fe}}$ is the luminous efficiency for which the modeled meteoroid receives sufficient energy to heat and melt the Fe-rich material at the erosion height associated with the observed rapid increase in luminosity. This provides an independent estimate of luminous efficiency based on the observed erosion height and the adopted thermophysical properties of iron.

This calculation differs from the original discrete selection procedure in two main respects. First, the specific heat of iron is evaluated as a function of temperature rather than represented by a single average value. Second, the luminous efficiency is allowed to vary continuously instead of being restricted to $\tau=0.08\%$, $\tau=0.3\%$, and $\tau=3\%$. It therefore provides an alternative thermophysical estimate under an iron-dominated end-member assumption.

Figure~\ref{fig:tau-energy-comparison} compares these continuous thermophysical estimates with the discrete luminous efficiencies selected in the principal analysis. The continuous values range from $0.194\%$ to $3.243\%$, with a median of $0.323\%$ and a mean of $0.698\%$. Most events have inferred luminous efficiencies between approximately $0.2\%$ and $0.7\%$, close to the intermediate hypothesis of $\tau=0.3\%$. Two events, \texttt{20231215\_003736} and \texttt{20190704\_072615}, require substantially higher values of $2.557\%$ and $3.243\%$, respectively, closer to the $\tau=3\%$ hypothesis.

The continuous luminous-efficiency values were then used in a second validation designed to test the influence of the adopted density-prior range. For this calculation, all 15 meteors were rerun with a substantially broader uniform density prior from $2000$ to $10000~\mathrm{kg\,m^{-3}}$. A single effective bulk density was used throughout the trajectory rather than separate $\rho$ and $\rho\sb{2}$ parameters. This removes the imposed ordering between the two density stages and provides a deliberately weakly constrained test of how strongly the observations alone determine bulk density. The posterior distribution per event is shown in Table \ref{tab:phys_validation_broadpriortable}.

The resulting combined posterior distribution is shown in Figure~\ref{fig:posteriordistribwide}. The broad-prior calculation has a median density of $7575~\mathrm{kg\,m^{-3}}$, a mean of $7143~\mathrm{kg\,m^{-3}}$ and a $95\%$ credible interval of $2998$--$9905~\mathrm{kg\,m^{-3}}$. The central value remains close to the density range obtained in the principal analysis, and the posterior remains concentrated toward high-density solutions. This demonstrates that density is only weakly identifiable for some individual events when the independent physical information used to define the principal prior is removed.

Two events found lower-density solutions. Meteor \texttt{20240503\_032805} has a dominant low-density solution with a median of $4066~\mathrm{kg\,m^{-3}}$, although the 95CI of the full posterior also contains a higher-density solution near $5500~\mathrm{kg\,m^{-3}}$. Meteor \texttt{20201012\_071622} has a lower median of $3204~\mathrm{kg\,m^{-3}}$, but its broad posterior extends through approximately $5000$--$6000~\mathrm{kg\,m^{-3}}$. Conversely, several events move toward the upper edge of the broad prior, with median densities above $8000~\mathrm{kg\,m^{-3}}$. The expanded prior therefore reveals both low- and high-density degeneracies rather than a simple systematic shift of the population however the peak for some is still at around $6000~\mathrm{kg\,m^{-3}}$ that has weaken from the broadening to nonphysical range of densities.

The six meteors with spectra provide an important independent physical check on these extreme solutions. Their emission is Fe-dominated, so solutions at the most extreme ends of the $2000$--$10000~\mathrm{kg\,m^{-3}}$ interval are not equally plausible descriptions of the bulk material. In particular, very low effective densities are difficult to reconcile with a compact Fe-rich body in the strong-melting regime, while solutions approaching the upper prior boundary are also difficult to reconcile with the expected bulk density of Fe-rich metallic material. These spectroscopic constraints are independent of the density inversion itself.

This point is important because the observations constrain the meteoroid most strongly once intense heating, melting, and erosion have begun. The pre-luminous or weakly heated body is not directly sampled with sufficient precision to determine an unconstrained bulk density independently of the other model parameters. Once strong melting is observed, however, extremely low effective densities become physically less plausible because the modeled material is already in the compact, strongly heated regime. Thus, a very broad mathematical prior admits solutions that can reproduce the light curve and dynamics through covariance with mass, luminous efficiency, and erosion parameters, even when those solutions are difficult to reconcile with the independently known composition and thermal state.

We therefore interpret the $2000$--$10000~\mathrm{kg\,m^{-3}}$ calculation as a sensitivity test rather than as a replacement for the principal inference. It shows that the population peak remains similar to the main result, while also demonstrating that individual density posteriors can become poorly constrained when physically motivated bounds are removed. The comparison emphasizes the importance of using scientifically justified priors based on independent compositional and thermophysical information, while clearly distinguishing those prior assumptions from the information supplied by the meteor dynamics alone.

The principal limitation of the continuous luminous-efficiency calculation is the assumption that the energy threshold at $h\sb{e}$ can be represented using the thermophysical properties of iron. Fe-rich meteoroids may contain Fe--Ni metal, sulfides, silicates, oxides, or other phases with different specific heats, melting temperatures, and latent heats. Such materials may begin melting over a solidus--liquidus interval rather than at the single melting temperature adopted here. The resulting values should therefore be interpreted as effective luminous efficiencies under an iron-dominated end-member assumption rather than as composition-independent direct measurements.

Taken together, Figure~\ref{fig:tau-energy-comparison} and~\ref{fig:posteriordistribwide} provide two complementary sensitivity tests. The three fixed-$\tau$ runs isolate the effect of luminous efficiency while retaining the same priors and model structure, whereas the continuous-$\tau$ calculation tests an independently estimated luminous efficiency together with a broader density prior and a single-density parameterization. Both analyses retain a population-level preference for comparatively dense meteoroids, while showing that luminous efficiency has an influence on inferred mass and bulk density.

\begin{sidewaystable*}
\centering
\scriptsize
\renewcommand{\arraystretch}{1.9}
\setlength{\tabcolsep}{3pt}
\caption{A summary of the estimated median values and 95\% credible intervals obtained via Dynamic Nested Sampling using the Dynesty software code for all 15 meteors in our main study.}
\label{tab:phys-prop-x-case}
\resizebox{\textwidth}{!}{%
\begin{tabular}{lccccccccccccccccc}
\hline
Meteor & $\tau$ (\%) & $v_0$ [km/s] & $m_0$ [kg] & $\rho$ [kg/m$^3$] & $\sigma$ [kg/MJ] & $h_e$ [km] & $\eta$ [kg/MJ] & $s$ & $m_{l}$ [kg] & $m_{u}$ [kg] & $h_{e2}$ [km] & $\rho_{2}$ [kg/m$^3$] & $\sigma_{2}$ [kg/MJ] & $\eta_{2}$ [kg/MJ] & $\sigma_{lag}$ [m] & $\sigma_{lum}$ [W]\\
\hline
20181231\_023918 & 0.3 & $13.28_{-0.08}^{+0.15}$ & $0.000114_{-7.57e-06}^{+9.9e-06}$ & $5462_{-1392}^{+1829}$ & $0.0578_{-0.0119}^{+0.0185}$ & $78.60_{-0.18}^{+0.78}$ & $7.28_{-7.28}^{+6.11}$ & $2.23_{-0.92}^{+0.66}$ & $4.46e-10_{-3.06e-10}^{+4.81e-10}$ & $2.51e-08_{-2.05e-08}^{+6.71e-08}$ & $76.07_{-1.89}^{+2.57}$ & $6324_{-1491}^{+1487}$ & $0.0428_{-0.0396}^{+0.036}$ & $0.222_{-0.222}^{+15}$ & $38.1_{-7.53}^{+8.33}$ & $6.6_{-1.46}^{+2.44}$\\
20190704\_072615 & $\sim$0.3 & $18.57_{-0.01}^{+0.04}$ & $5.55e-05_{-2.86e-06}^{+4.35e-06}$ & $6632_{-2025}^{+1108}$ & $0.0195_{-0.0086}^{+0.0113}$ & $87.15_{-0.18}^{+0.19}$ & $1.66_{-0.486}^{+0.332}$ & $1.83_{-0.77}^{+1.05}$ & $5.48e-11_{-4.82e-11}^{+3.72e-10}$ & $7.18e-09_{-6.82e-09}^{+7.93e-08}$ & $84.16_{-0.08}^{+0.12}$ & $7620_{-1162}^{+367}$ & $0.0866_{-0.0367}^{+0.0128}$ & $0.00498_{-0.00498}^{+0.152}$ & $26.1_{-3.86}^{+5.78}$ & $3.67_{-0.682}^{+1.06}$\\
20200818\_050224 & 0.3 & $14.60_{-0.13}^{+0.05}$ & $4.02e-05_{-1.33e-06}^{+2.75e-06}$ & $4832_{-772}^{+1054}$ & $0.00925_{-0.00377}^{+0.00685}$ & $84.88_{-0.04}^{+0.04}$ & $39.4_{-13.7}^{+50.4}$ & $2.33_{-0.83}^{+0.63}$ & $8.89e-12_{-3.75e-12}^{+1.86e-11}$ & $4.84e-10_{-3.74e-10}^{+4.31e-09}$ & $84.50_{-0.04}^{+0.09}$ & $7424_{-758}^{+526}$ & $0.0663_{-0.0543}^{+0.0309}$ & $0.000399_{-0.000397}^{+0.152}$ & $36_{-6.1}^{+6.52}$ & $1.58_{-0.371}^{+0.391}$\\
20200819\_045737 & 0.08 & $14.80_{-0.00}^{+0.10}$ & $0.000397_{-3.39e-05}^{+3.39e-05}$ & $4866_{-813}^{+1292}$ & $0.0676_{-0.0356}^{+0.0284}$ & $80.98_{-0.10}^{+0.06}$ & $6.96_{-2.12}^{+10.6}$ & $2.07_{-0.61}^{+0.74}$ & $6.77e-11_{-5.49e-11}^{+1.99e-10}$ & $3.07e-08_{-3.02e-08}^{+6.46e-08}$ & $80.51_{-0.14}^{+0.14}$ & $7134_{-1494}^{+816}$ & $0.0774_{-0.0549}^{+0.0213}$ & $1.93_{-1.93}^{+0.408}$ & $12.5_{-3.66}^{+5.7}$ & $20.7_{-4.94}^{+7.46}$\\
20201012\_071622 & 0.3 & $11.59_{-0.12}^{+0.11}$ & $7.26e-05_{-4.84e-06}^{+1.3e-05}$ & $4329_{-313}^{+1832}$ & $0.0519_{-0.025}^{+0.0456}$ & $75.99_{-0.08}^{+0.62}$ & $6.92_{-5.44}^{+6.02}$ & $1.85_{-0.83}^{+0.42}$ & $6.34e-11_{-5.81e-11}^{+3.14e-10}$ & $5.05e-09_{-2.02e-09}^{+6.55e-08}$ & $74.87_{-1.46}^{+0.92}$ & $7044_{-2361}^{+887}$ & $0.0407_{-0.0347}^{+0.0484}$ & $0.00199_{-0.00199}^{+28.3}$ & $19.7_{-3.24}^{+6.35}$ & $7.04_{-2.42}^{+2.69}$\\
20210314\_052208 & 0.08 & $17.69_{-0.24}^{+0.04}$ & $0.00016_{-3.68e-06}^{+3.52e-06}$ & $4633_{-587}^{+2510}$ & $0.00831_{-0.00122}^{+0.00221}$ & $82.41_{-0.19}^{+0.09}$ & $1.91_{-0.209}^{+0.468}$ & $1.17_{-0.16}^{+0.42}$ & $3.01e-10_{-2.66e-10}^{+6.33e-10}$ & $4.58e-08_{-1.68e-08}^{+3.77e-08}$ & $79.62_{-9.72}^{+0.21}$ & $6693_{-1681}^{+1220}$ & $0.0543_{-0.0336}^{+0.0351}$ & $8.99_{-8.99}^{+78.9}$ & $67.9_{-10.4}^{+9.85}$ & $1.9_{-0.287}^{+0.403}$\\
20210704\_080241 & 0.3 & $12.35_{-0.05}^{+0.05}$ & $0.000127_{-5.63e-06}^{+5.7e-06}$ & $4934_{-883}^{+1762}$ & $0.0218_{-0.0105}^{+0.0133}$ & $81.44_{-0.01}^{+0.02}$ & $16.7_{-4.06}^{+7.37}$ & $1.82_{-0.78}^{+1.02}$ & $7.66e-11_{-5.99e-11}^{+2.84e-10}$ & $1.13e-09_{-8.99e-10}^{+2e-08}$ & $81.02_{-0.06}^{+0.08}$ & $5886_{-1250}^{+1501}$ & $0.0435_{-0.0406}^{+0.0529}$ & $0.00353_{-0.00352}^{+0.105}$ & $30.2_{-4.66}^{+5.97}$ & $4.59_{-0.439}^{+0.714}$\\
20210813\_022604 & 0.3 & $13.41_{-0.03}^{+0.05}$ & $0.000184_{-1.47e-05}^{+2.6e-05}$ & $6336_{-1859}^{+1283}$ & $0.0334_{-0.0172}^{+0.0129}$ & $81.27_{-0.09}^{+0.07}$ & $4.89_{-1.47}^{+2.12}$ & $1.18_{-0.18}^{+0.81}$ & $5.76e-10_{-4.49e-10}^{+4.05e-10}$ & $6.45e-08_{-5.44e-08}^{+3.38e-08}$ & $80.53_{-0.14}^{+0.12}$ & $7147_{-1477}^{+810}$ & $0.0355_{-0.0329}^{+0.0445}$ & $6.01e-05_{-5.89e-05}^{+0.0191}$ & $23.5_{-3.3}^{+3.89}$ & $5.62_{-0.632}^{+0.96}$\\
20230720\_025144 & 3 & $12.69_{-0.02}^{+0.02}$ & $1.92e-05_{-1.72e-06}^{+1.66e-06}$ & $4869_{-677}^{+816}$ & $0.0286_{-0.0135}^{+0.0147}$ & $79.66_{-0.03}^{+0.03}$ & $3.35_{-1.03}^{+1.55}$ & $2.12_{-1.04}^{+0.71}$ & $4.53e-10_{-3.24e-10}^{+4.35e-10}$ & $3.5e-08_{-3.37e-08}^{+5.91e-08}$ & $79.33_{-0.03}^{+0.04}$ & $5463_{-710}^{+1839}$ & $0.0111_{-0.00966}^{+0.0317}$ & $0.114_{-0.114}^{+0.126}$ & $24.1_{-2.83}^{+4.52}$ & $7.25_{-0.551}^{+1.74}$\\
20230919\_034159 & 3 & $22.10_{-0.04}^{+0.02}$ & $6.41e-06_{-3.89e-07}^{+6.08e-07}$ & $4624_{-565}^{+1710}$ & $0.0377_{-0.0161}^{+0.0171}$ & $89.00_{-0.06}^{+0.05}$ & $1.03_{-0.43}^{+1.08}$ & $1.62_{-0.60}^{+1.09}$ & $5.48e-10_{-4.37e-10}^{+4.26e-10}$ & $3.91e-08_{-3.25e-08}^{+5.62e-08}$ & $88.33_{-0.27}^{+0.09}$ & $7223_{-952}^{+718}$ & $0.0781_{-0.0349}^{+0.0201}$ & $0.0937_{-0.0919}^{+0.0508}$ & $9.97_{-1.07}^{+1.36}$ & $5.99_{-0.549}^{+0.606}$\\
20231215\_003736 & $\sim$0.3 & $14.37_{-0.06}^{+0.02}$ & $0.000102_{-3.38e-06}^{+4.18e-06}$ & $6328_{-1325}^{+1066}$ & $0.0812_{-0.0607}^{+0.018}$ & $83.51_{-0.61}^{+0.74}$ & $0.428_{-0.274}^{+0.581}$ & $1.17_{-0.15}^{+0.37}$ & $2.04e-10_{-1.96e-10}^{+6.31e-10}$ & $5.74e-08_{-3.29e-08}^{+3.94e-08}$ & $81.45_{-0.07}^{+0.12}$ & $7328_{-1278}^{+637}$ & $0.0953_{-0.0129}^{+0.00453}$ & $32.2_{-14.5}^{+58.9}$ & $27.9_{-3.98}^{+5.69}$ & $4.82_{-1.51}^{+1}$\\
20240503\_032805 & 0.3 & $14.28_{-0.00}^{+0.00}$ & $6.64e-05_{-6.99e-06}^{+8.75e-06}$ & $5458_{-499}^{+650}$ & $0.0787_{-0.0247}^{+0.0196}$ & $79.98_{-0.05}^{+0.06}$ & $2.59_{-0.433}^{+0.601}$ & $1.97_{-0.92}^{+0.97}$ & $2.73e-10_{-2.4e-10}^{+5.99e-10}$ & $1.05e-09_{-7.5e-10}^{+7.37e-09}$ & $78.92_{-0.13}^{+0.08}$ & $7059_{-1337}^{+897}$ & $0.0114_{-0.0101}^{+0.0484}$ & $1.55_{-0.356}^{+0.453}$ & $5.51_{-0.868}^{+1.19}$ & $8.48_{-1.47}^{+1.83}$\\
20240712\_032806 & 0.08 & $14.06_{-0.07}^{+0.04}$ & $0.000425_{-4.71e-05}^{+6.28e-05}$ & $5447_{-1340}^{+1738}$ & $0.056_{-0.0387}^{+0.0392}$ & $78.60_{-0.13}^{+0.09}$ & $8.74_{-5.37}^{+25.2}$ & $2.04_{-0.93}^{+0.90}$ & $7.31e-11_{-6.72e-11}^{+7.92e-10}$ & $1.28e-08_{-1.26e-08}^{+7.62e-08}$ & $77.74_{-1.37}^{+0.48}$ & $6515_{-1396}^{+1383}$ & $0.0434_{-0.0392}^{+0.0506}$ & $0.000357_{-0.000355}^{+1.2}$ & $24.6_{-3.94}^{+5.07}$ & $26.8_{-6.98}^{+11.9}$\\
20240713\_031407 & 0.3 & $16.43_{-0.00}^{+0.06}$ & $0.000106_{-3.87e-06}^{+2.63e-06}$ & $6315_{-1862}^{+303}$ & $0.0013_{-0.000284}^{+0.00153}$ & $81.78_{-0.27}^{+0.17}$ & $0.547_{-0.116}^{+0.0717}$ & $1.99_{-0.94}^{+0.96}$ & $8.21e-11_{-4.65e-11}^{+8.06e-11}$ & $1.52e-10_{-4.88e-11}^{+6.33e-09}$ & $79.24_{-0.12}^{+0.11}$ & $6555_{-585}^{+523}$ & $0.0564_{-0.0116}^{+0.0255}$ & $0.305_{-0.05}^{+0.0186}$ & $7.89_{-0.902}^{+1.11}$ & $5.9_{-0.711}^{+0.754}$\\
20251114\_090102 & 0.08 & $68.16_{-0.03}^{+0.04}$ & $2.33e-05_{-1.1e-06}^{+3.09e-06}$ & $5014_{-950}^{+1661}$ & $0.0331_{-0.0107}^{+0.0601}$ & $104.56_{-0.11}^{+0.10}$ & $11.3_{-2.48}^{+3.54}$ & $1.42_{-0.40}^{+0.91}$ & $1.63e-10_{-1.56e-10}^{+7e-10}$ & $1.73e-08_{-1.48e-08}^{+6.93e-08}$ & $104.21_{-0.12}^{+0.10}$ & $6077_{-1444}^{+1694}$ & $0.0865_{-0.0745}^{+0.0129}$ & $0.000925_{-0.000924}^{+0.0706}$ & $21.6_{-2.72}^{+3.26}$ & $17.9_{-2.25}^{+2.87}$\\
\hline
\end{tabular}}
\end{sidewaystable*}

\begin{figure}[p]
 \centering
 % 2023--2021
 \includegraphics[width=0.7\linewidth]{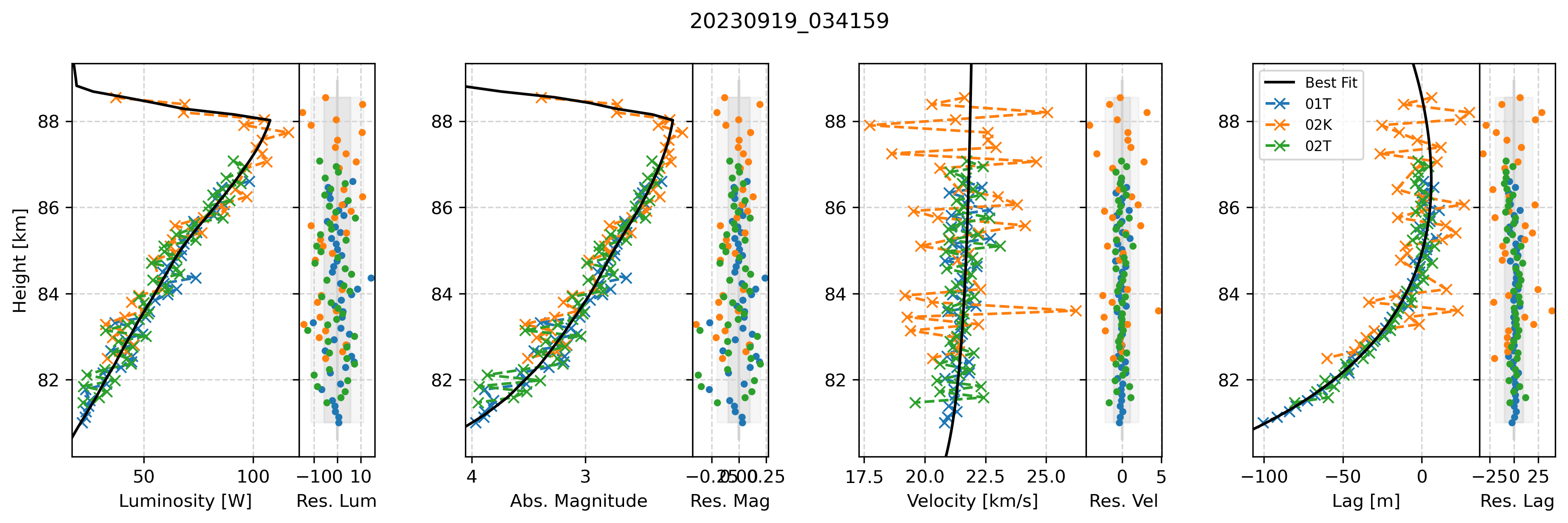}
 \includegraphics[width=0.7\linewidth]{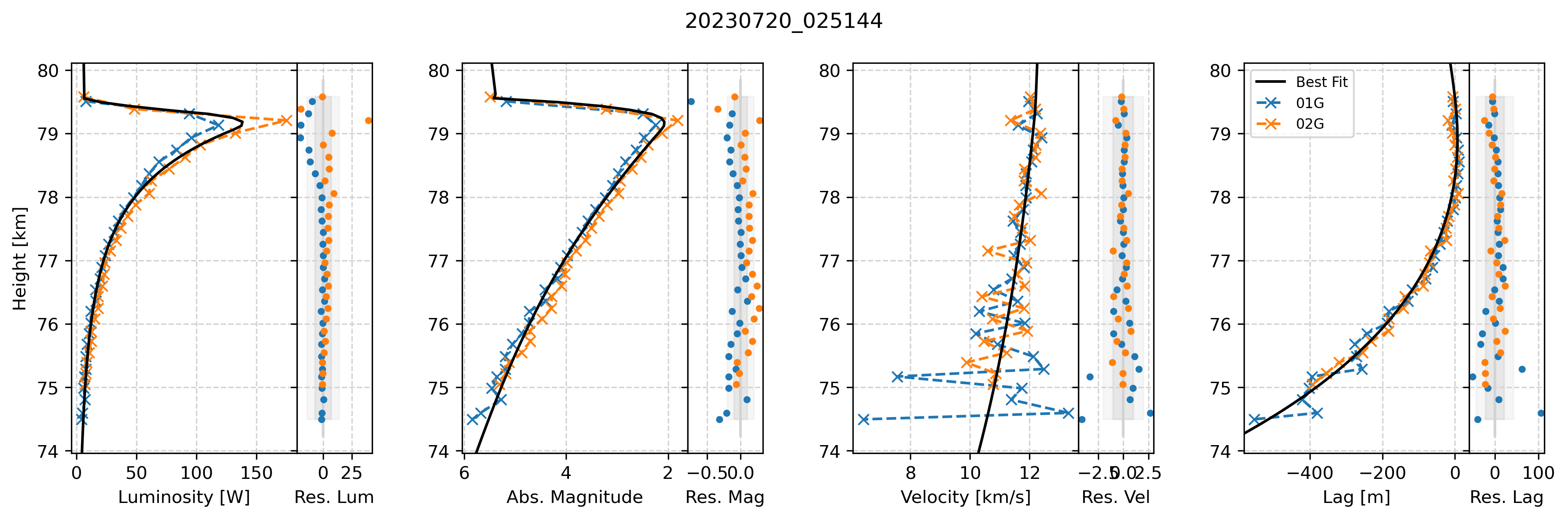}
 \includegraphics[width=0.7\linewidth]{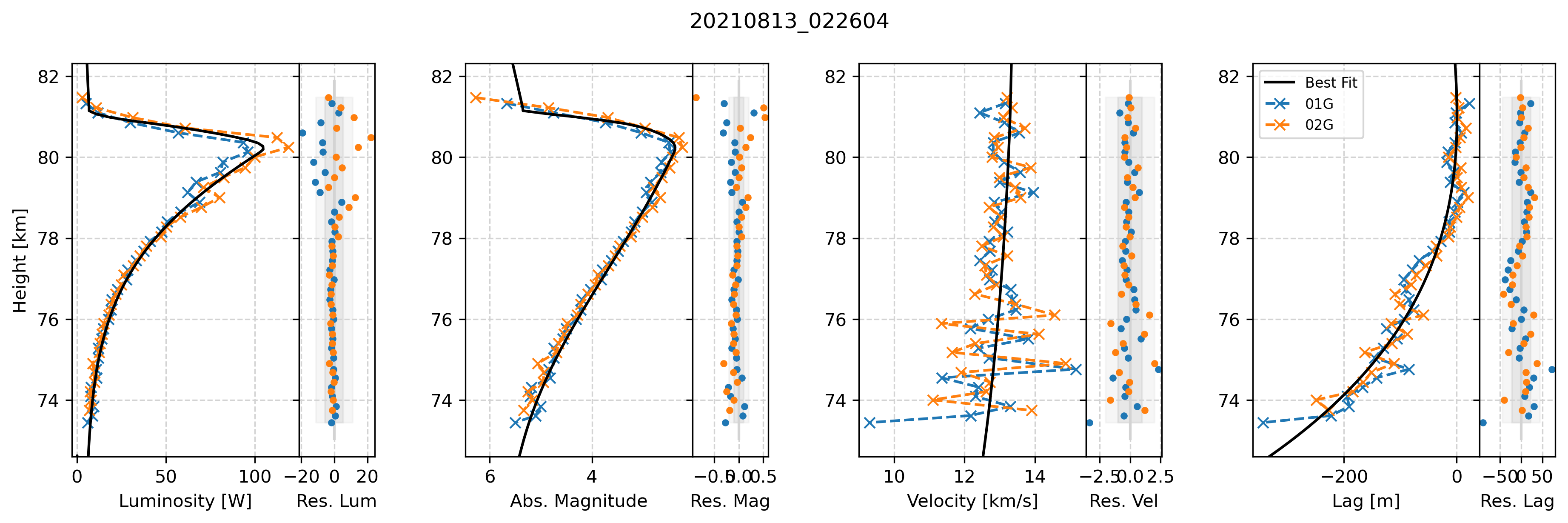}
 \includegraphics[width=0.7\linewidth]{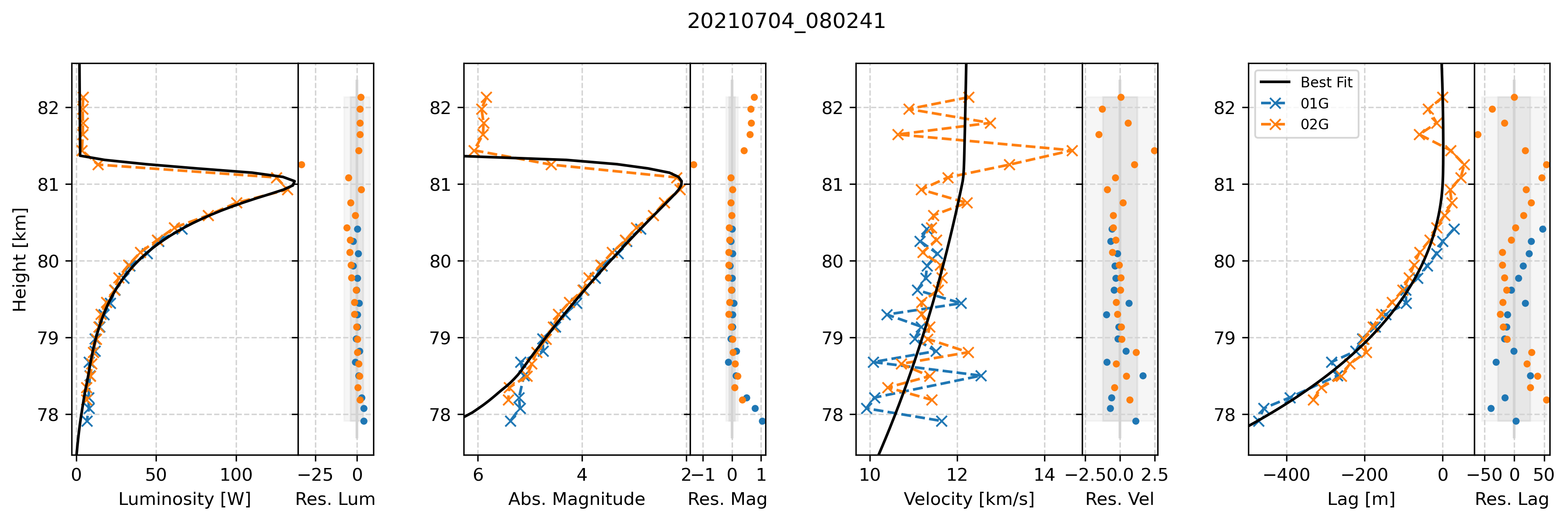}
 \includegraphics[width=0.7\linewidth]{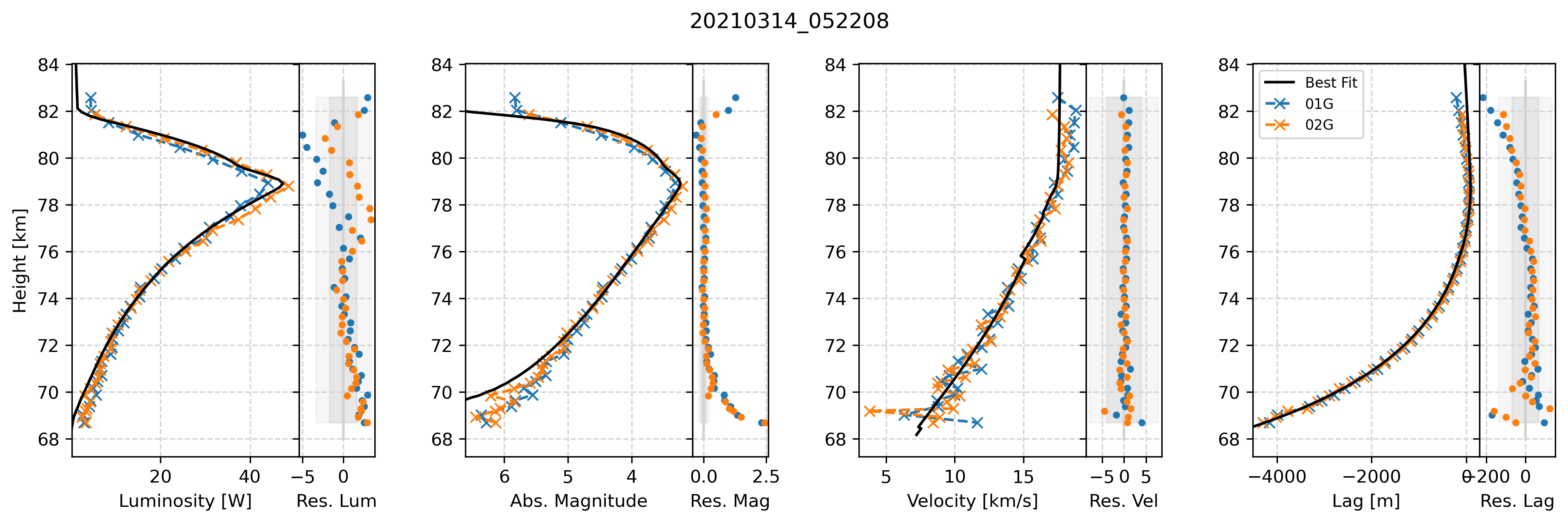}
 \caption{Best-fit results for five iron-rich meteors observed between 2021 and 2023. Each panel shows height-dependent observables: luminosity, absolute magnitude, velocity, and lag.}
 \label{fig:all_fits_2}
\end{figure}

\begin{figure}[p]
 \centering
 % 2020--2018
 \includegraphics[width=0.7\linewidth]{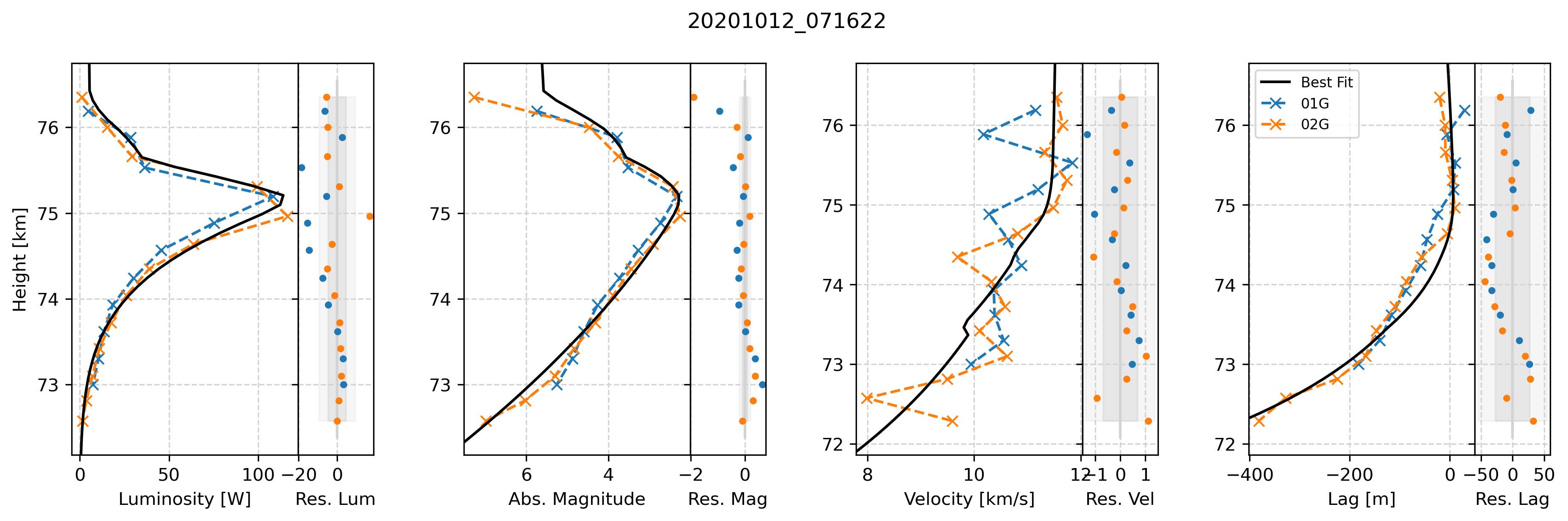}
 \includegraphics[width=0.7\linewidth]{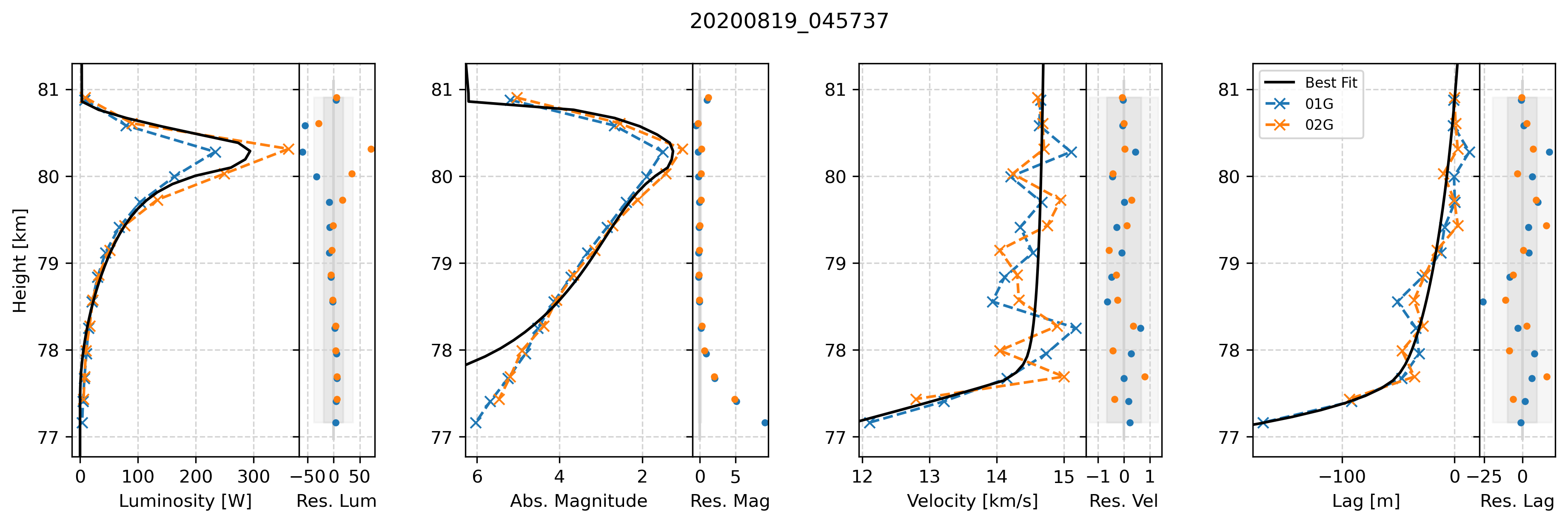}
 \includegraphics[width=0.7\linewidth]{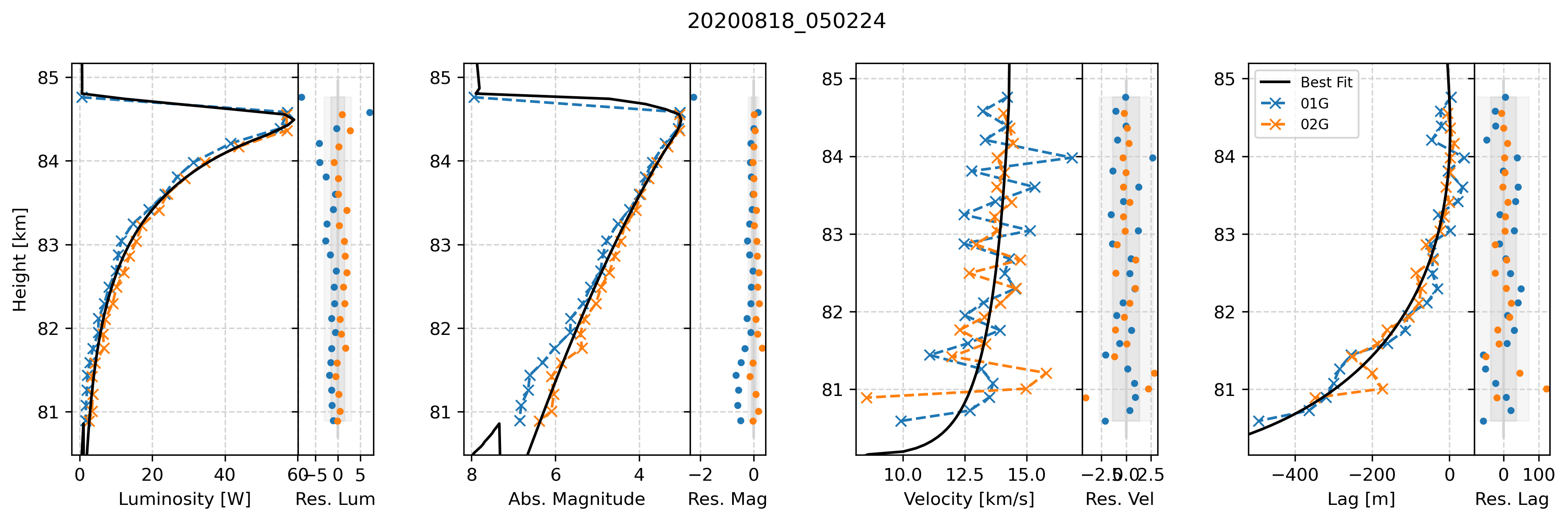}
 \includegraphics[width=0.7\linewidth]{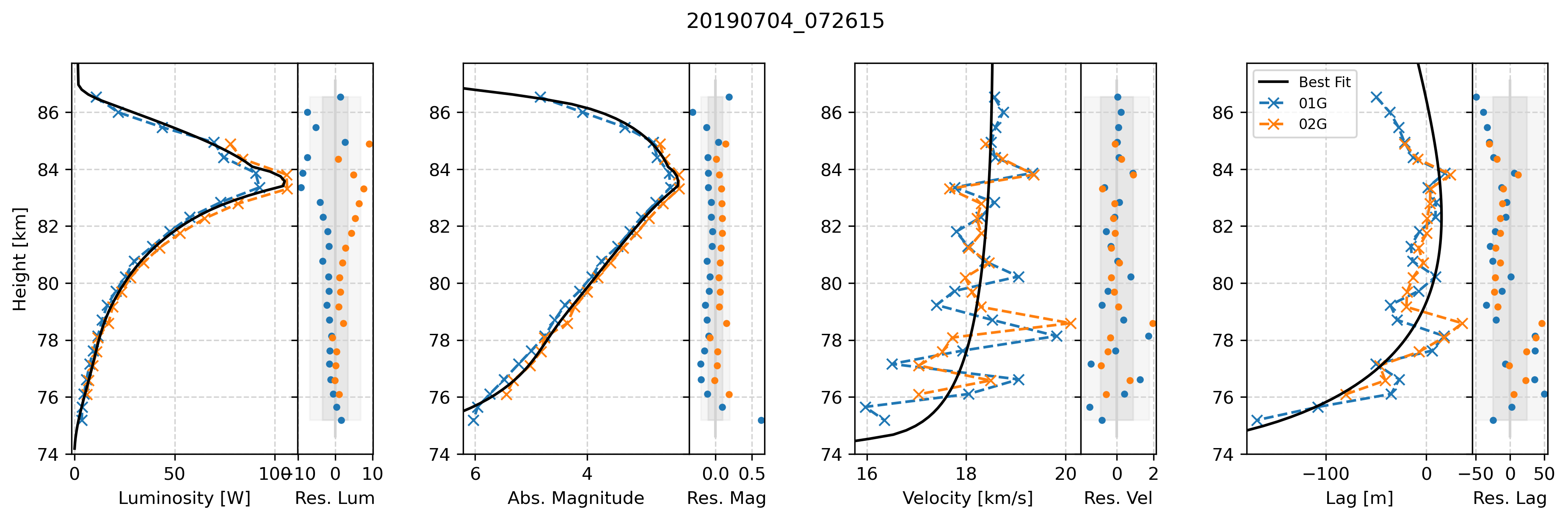}
 \includegraphics[width=0.7\linewidth]{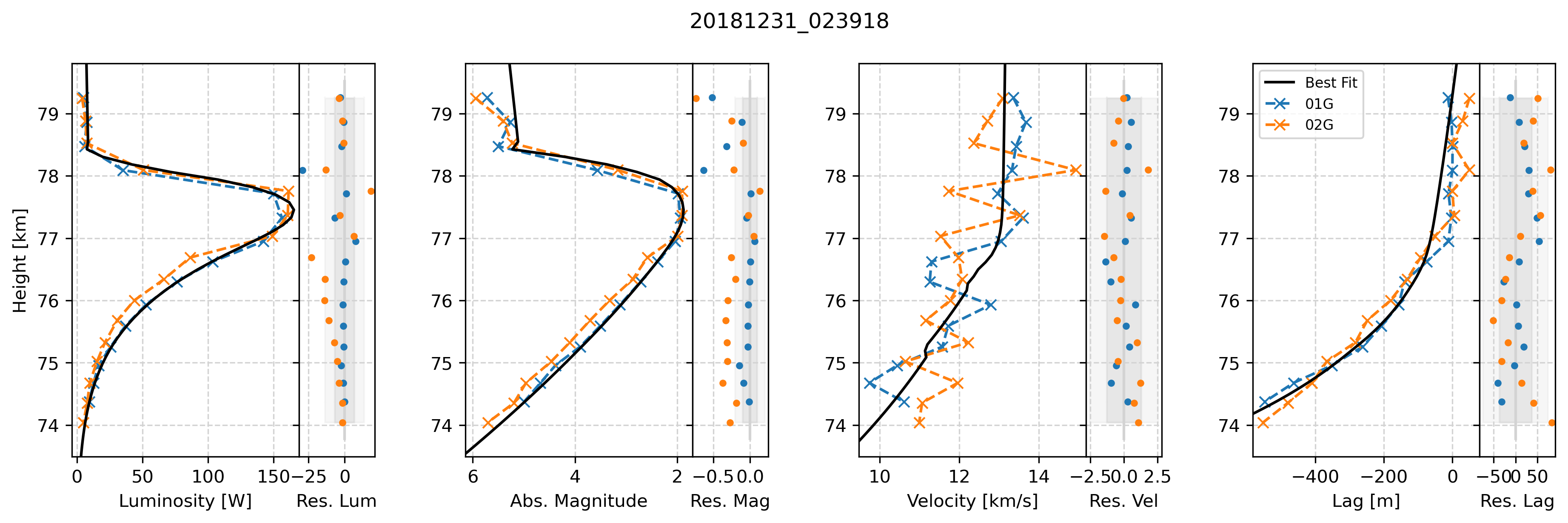}
 \caption{Best-fit results for five iron-rich meteors observed between 2018 and 2020. Each panel shows height-dependent observables: luminosity, absolute magnitude, velocity, and lag.}
 \label{fig:all_fits_3}
\end{figure}

\begin{figure}
 \centering
 \includegraphics[width=\linewidth]{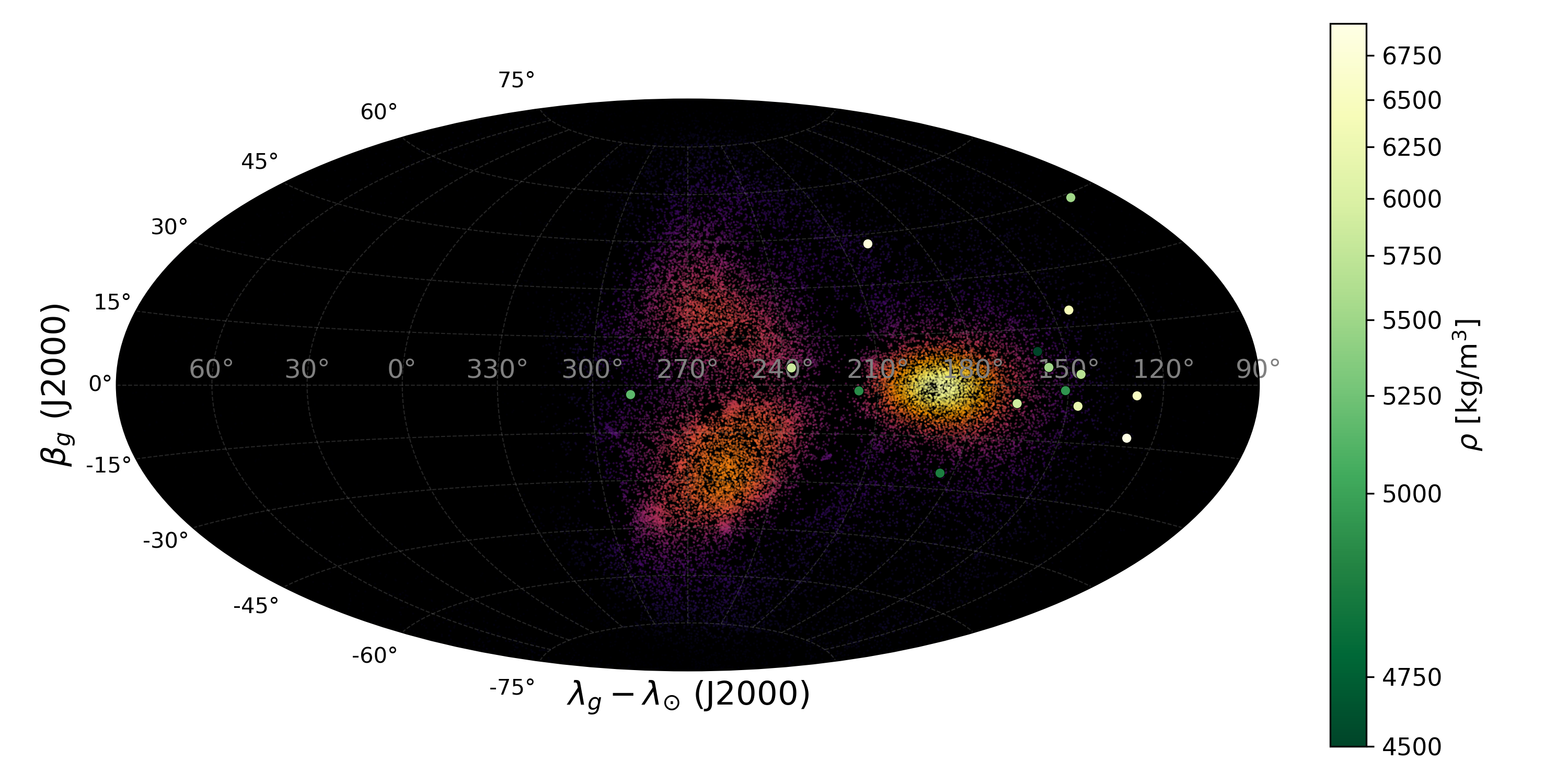}
 \caption{Sun-centered ecliptic radiant distribution of the 15 analyzed iron events; symbol color encodes the posterior median bulk density (kg\,m$^{-3}$). The background density map shows the radiants of 29{,}480 sporadic meteors recorded by GMN in February~2024, highlighting the canonical sporadic sources (Apex and Antihelion).}
 \label{fig:radiantGEO}
\end{figure}

\begin{figure}[!ht]
 \centering

 % Row 1 (2023-09 → 2023-12)
 \begin{minipage}{0.45\linewidth}
   \centering
   \small 20230919\_034159\\
   \includegraphics[width=\linewidth]{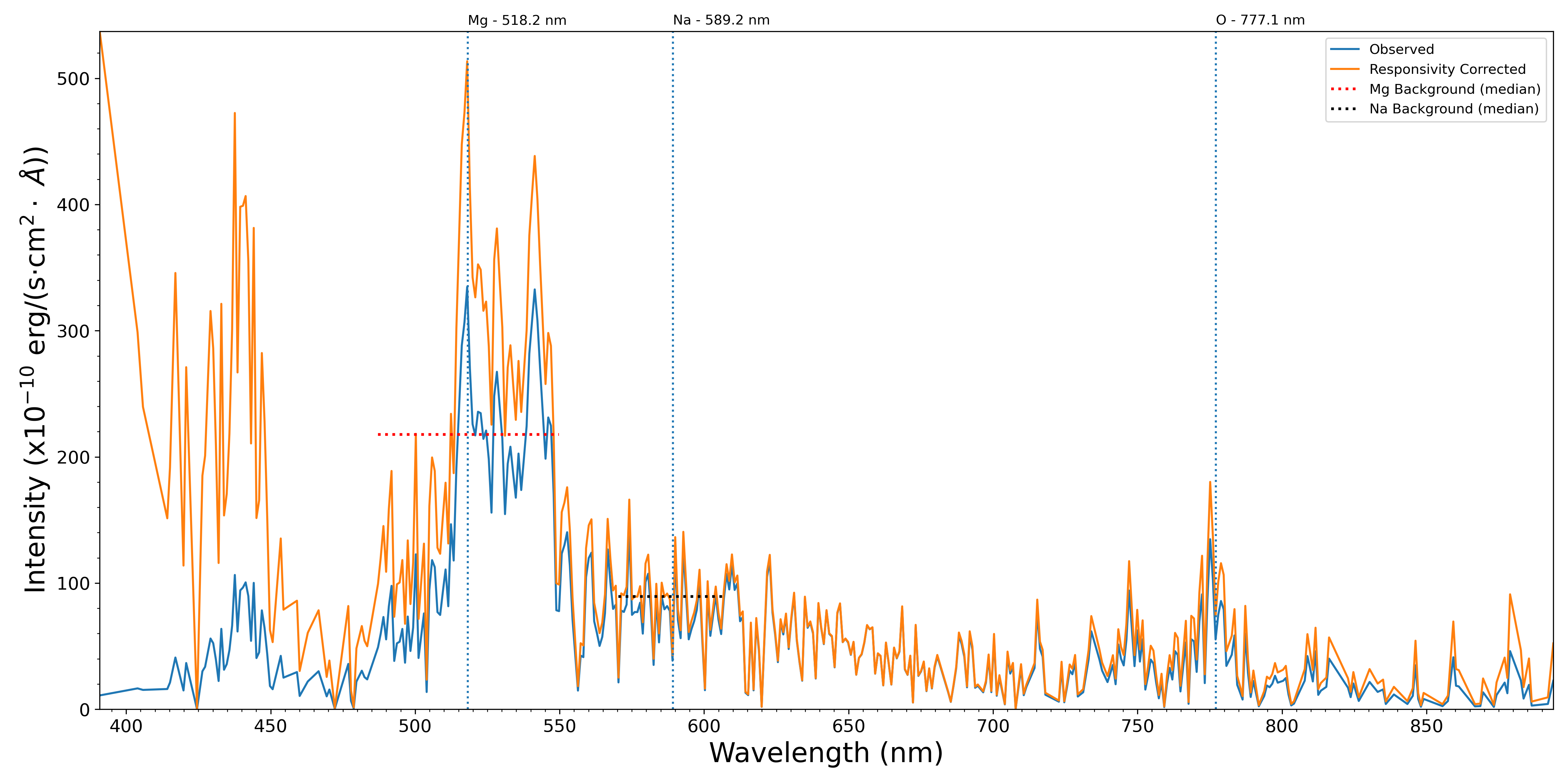}
 \end{minipage}
 \hfill
 \begin{minipage}{0.45\linewidth}
   \centering
   \small 20231215\_003736\\
   \includegraphics[width=\linewidth]{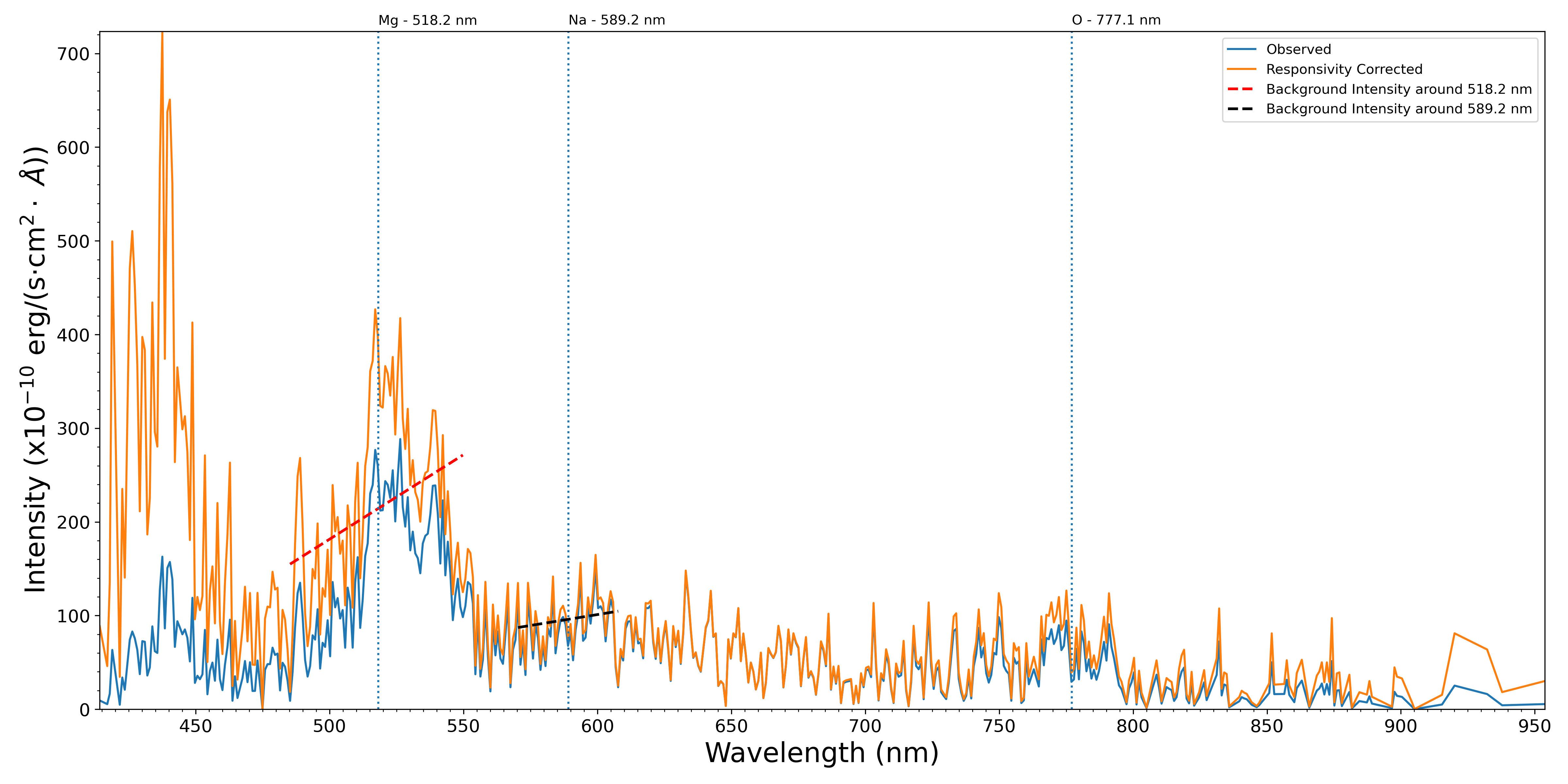}
 \end{minipage}

\par\vspace{0.8em}

 % Row 2 (2024-05 → 2024-07-12)
 \begin{minipage}{0.45\linewidth}
   \centering
   \small 20240503\_032805\\
   \includegraphics[width=\linewidth]{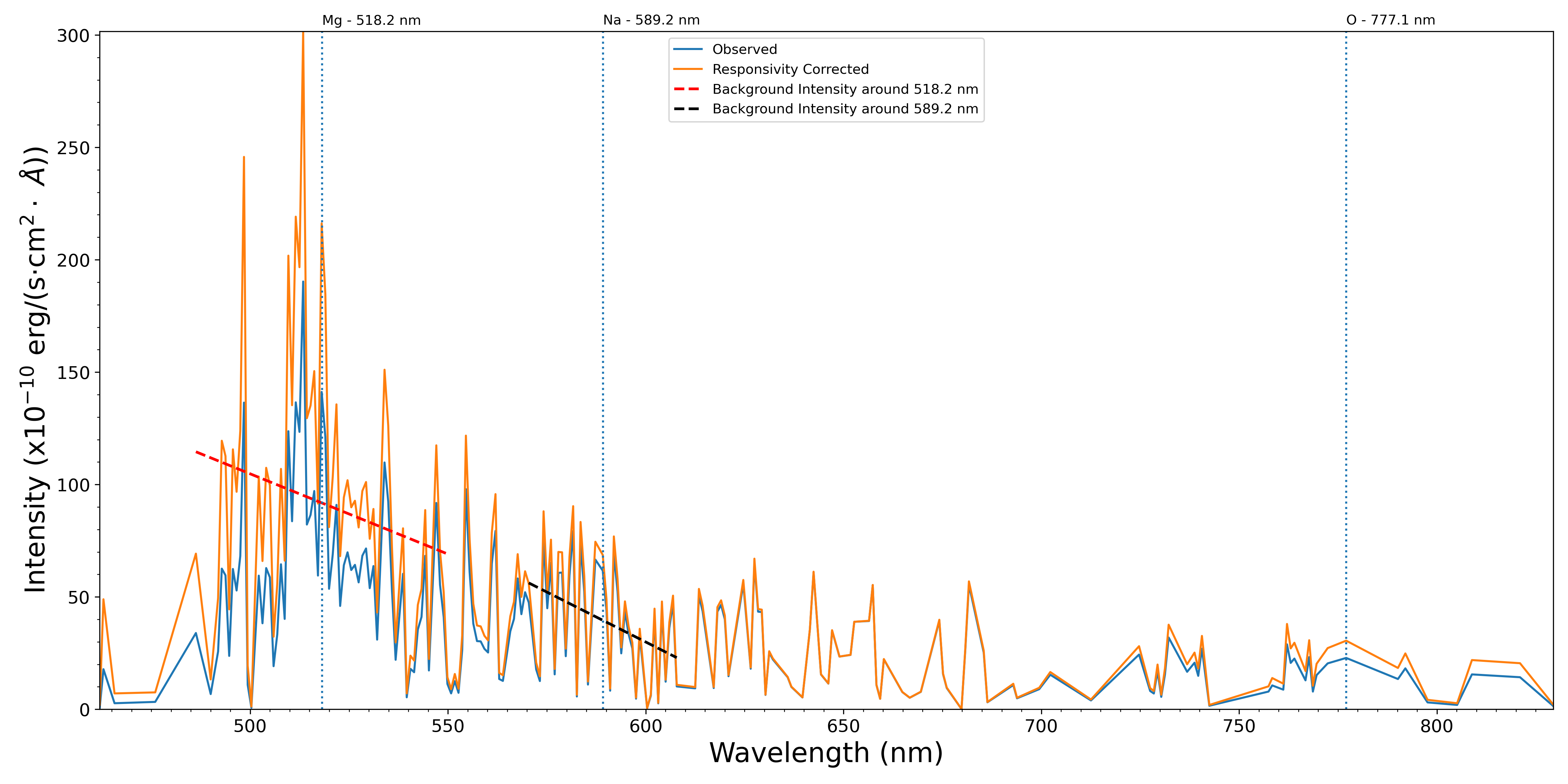}
 \end{minipage}
 \hfill
 \begin{minipage}{0.45\linewidth}
   \centering
   \small 20240712\_032806\\
   \includegraphics[width=\linewidth]{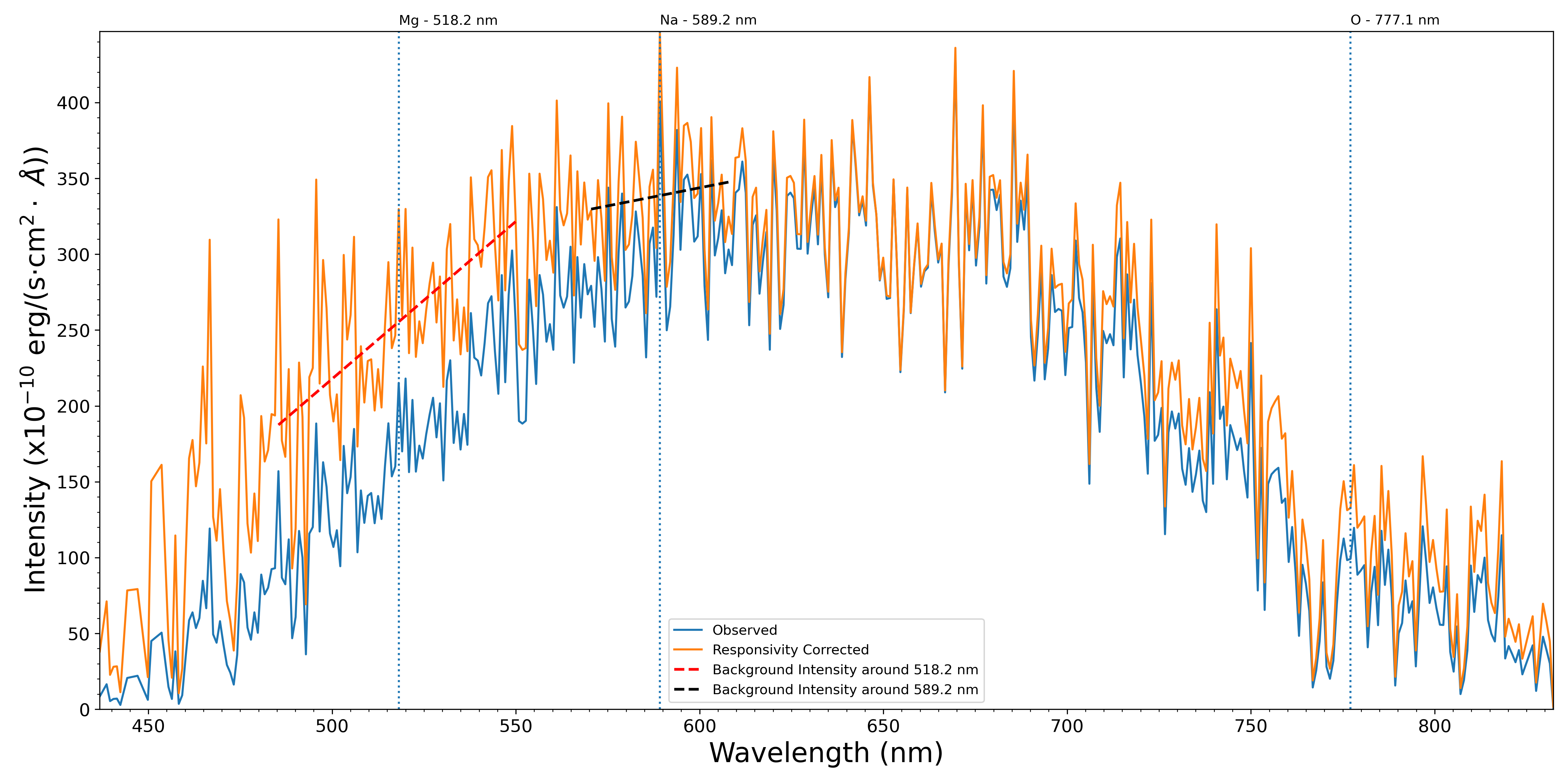}
 \end{minipage}

\par\vspace{0.8em}

 % Row 3 (2024-07-13 → 2025-11)
 \begin{minipage}{0.45\linewidth}
   \centering
   \small 20240713\_031407\\
   \includegraphics[width=\linewidth]{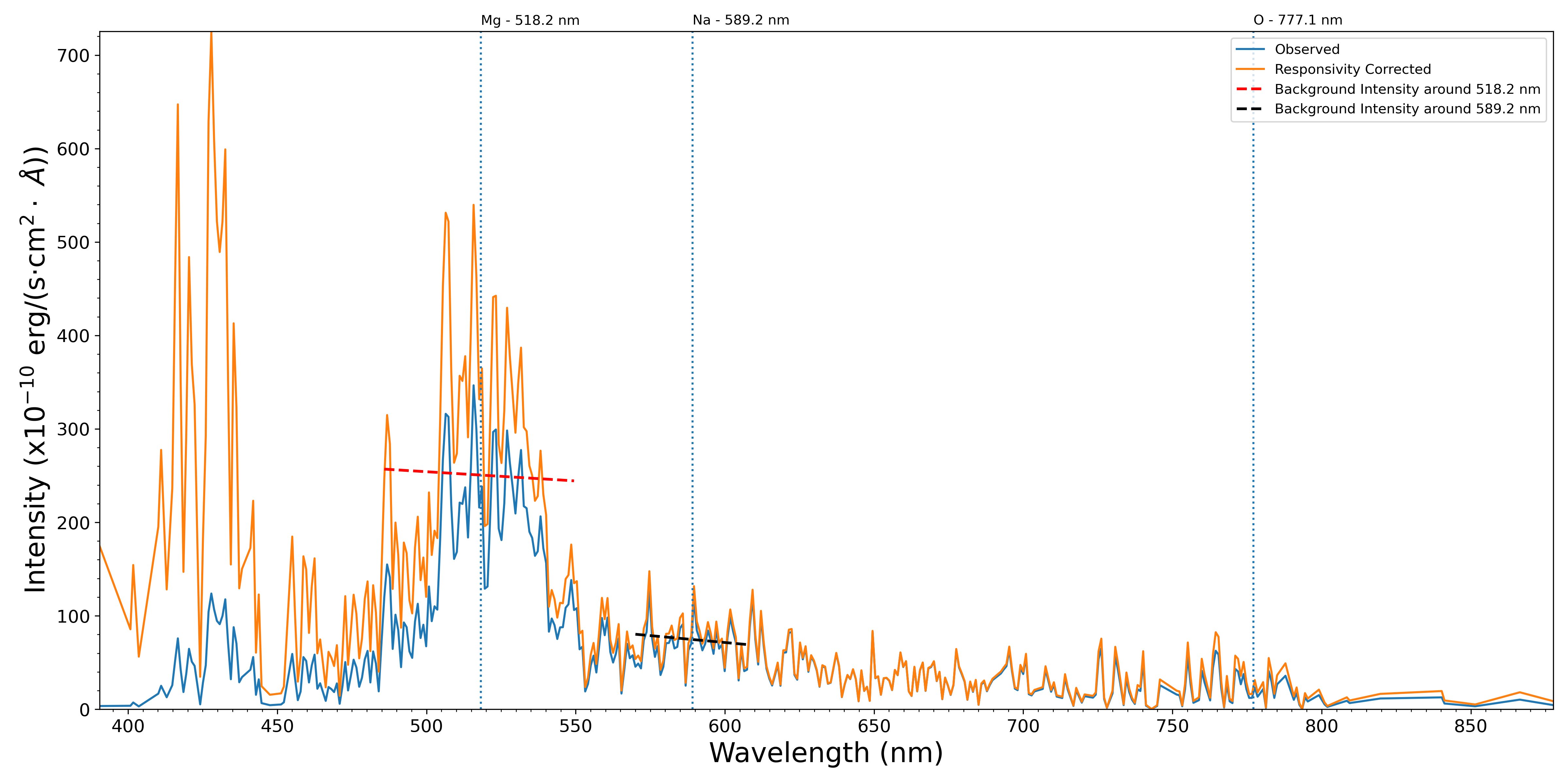}
 \end{minipage}
 \hfill
 \begin{minipage}{0.45\linewidth}
   \centering
   \small 20251114\_090102\\
   \includegraphics[width=\linewidth]{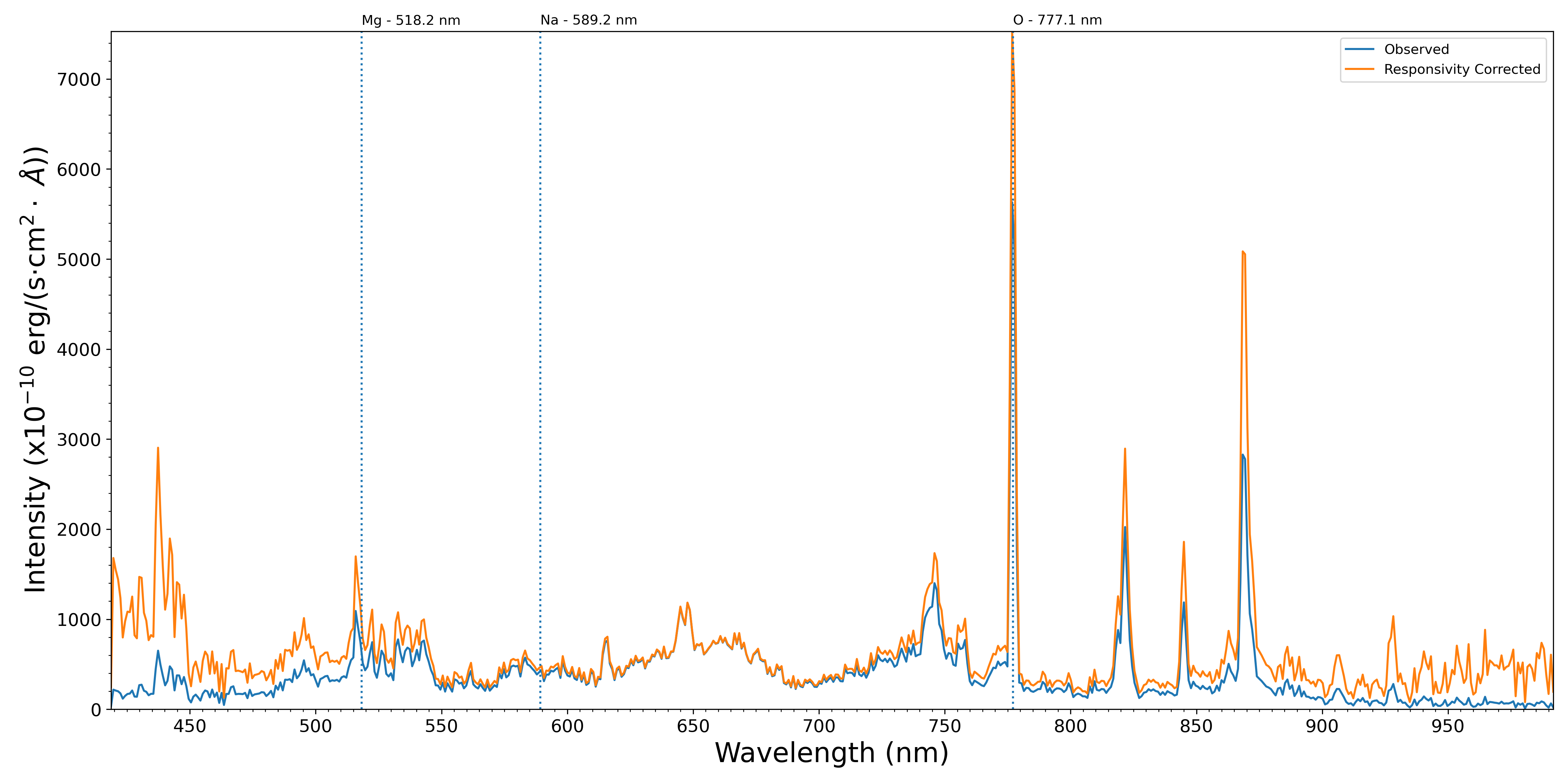}
 \end{minipage}

 \caption{Spectra for the six iron-rich meteors, showing a strong Fe emission lines. All show a clearer stronger emission in the Fe line, but out of the 6 20240503\_032805 is the one that had the highest noise so these Fe lines are not as clear.}
 \label{fig:spectra}
\end{figure}

\begin{figure}[htbp]
\centering
\includegraphics[width=\linewidth]{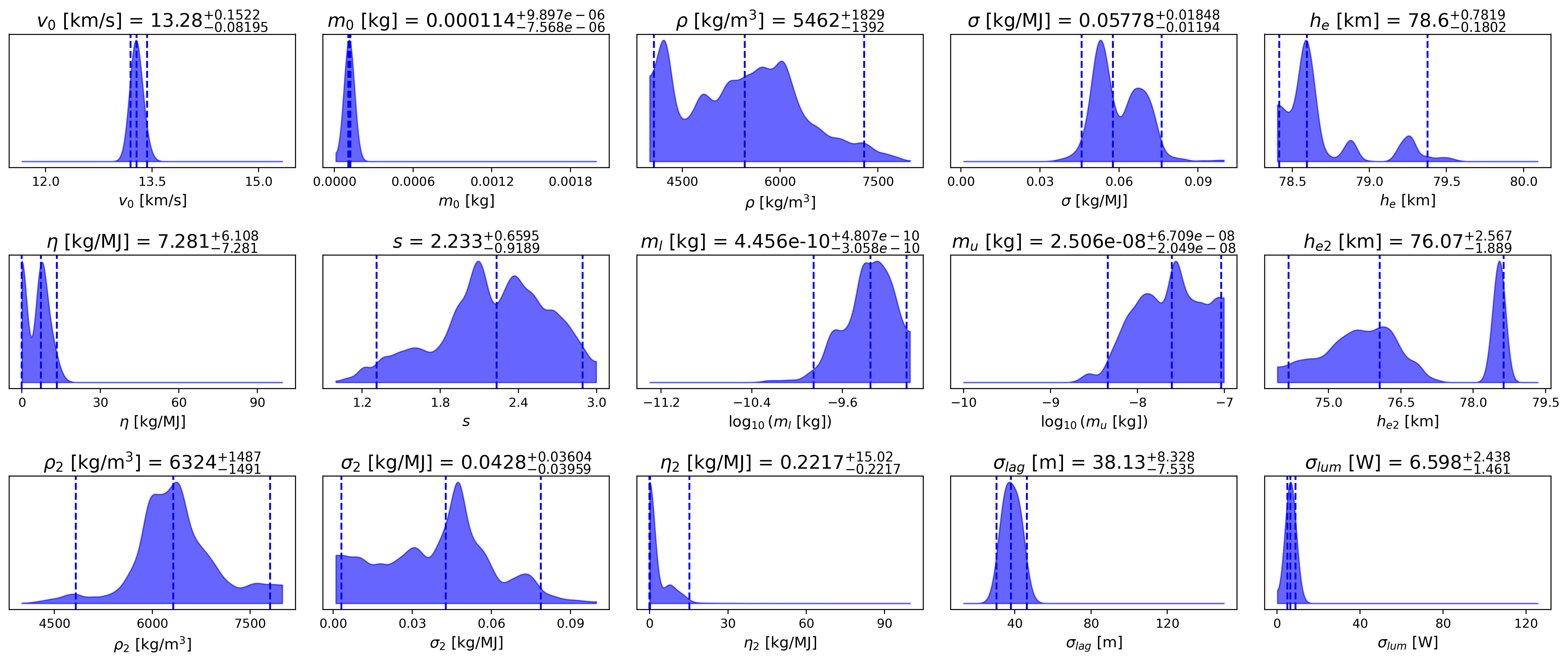}
\caption{Individual posterior distributions for meteor \texttt{20181231\_023918} with luminous efficiency $\tau=0.3\%$.}
\label{fig:posterior-20181231-023918}
\end{figure}

\begin{figure}[htbp]
\centering
\includegraphics[width=\linewidth]{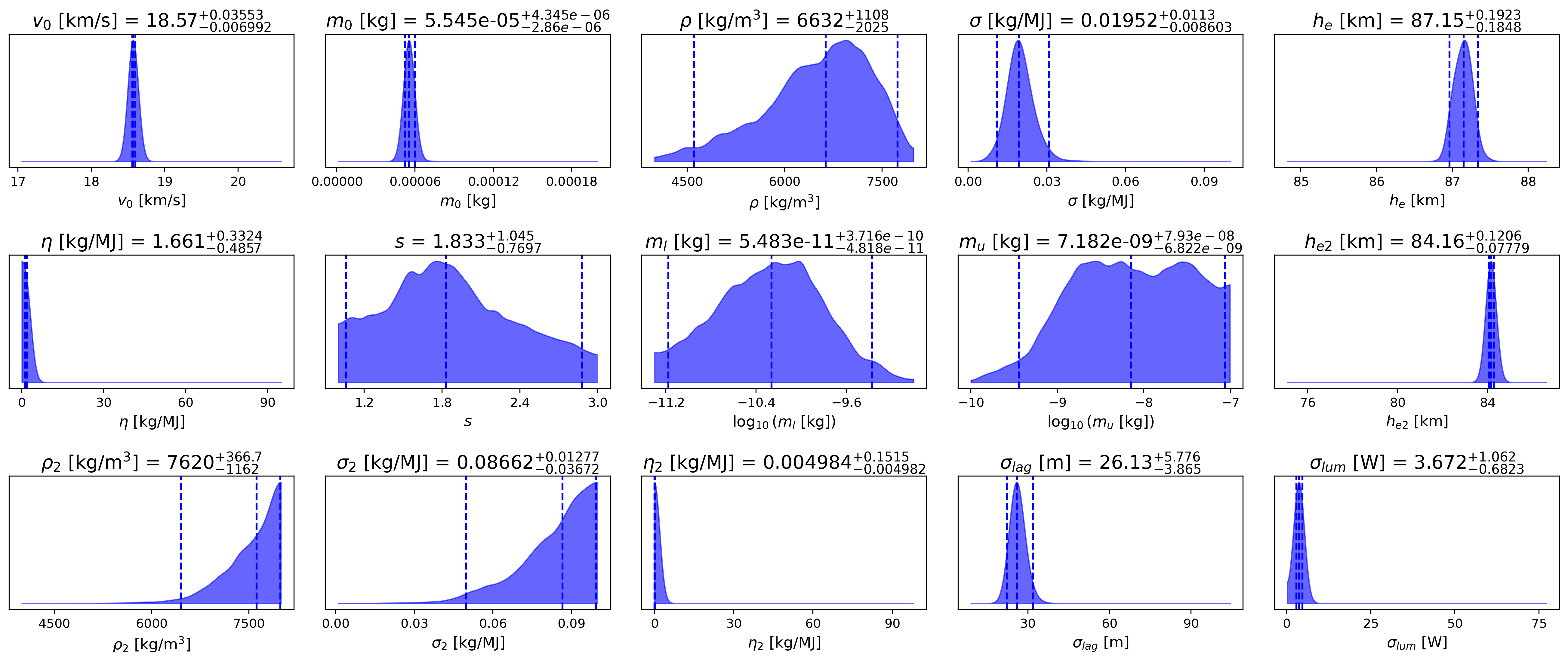}
\caption{Individual posterior distributions for meteor \texttt{20190704\_072615} with luminous efficiency $\tau\sim0.3\%$.}
\label{fig:posterior-20190704-072615}
\end{figure}

\begin{figure}[htbp]
\centering
\includegraphics[width=\linewidth]{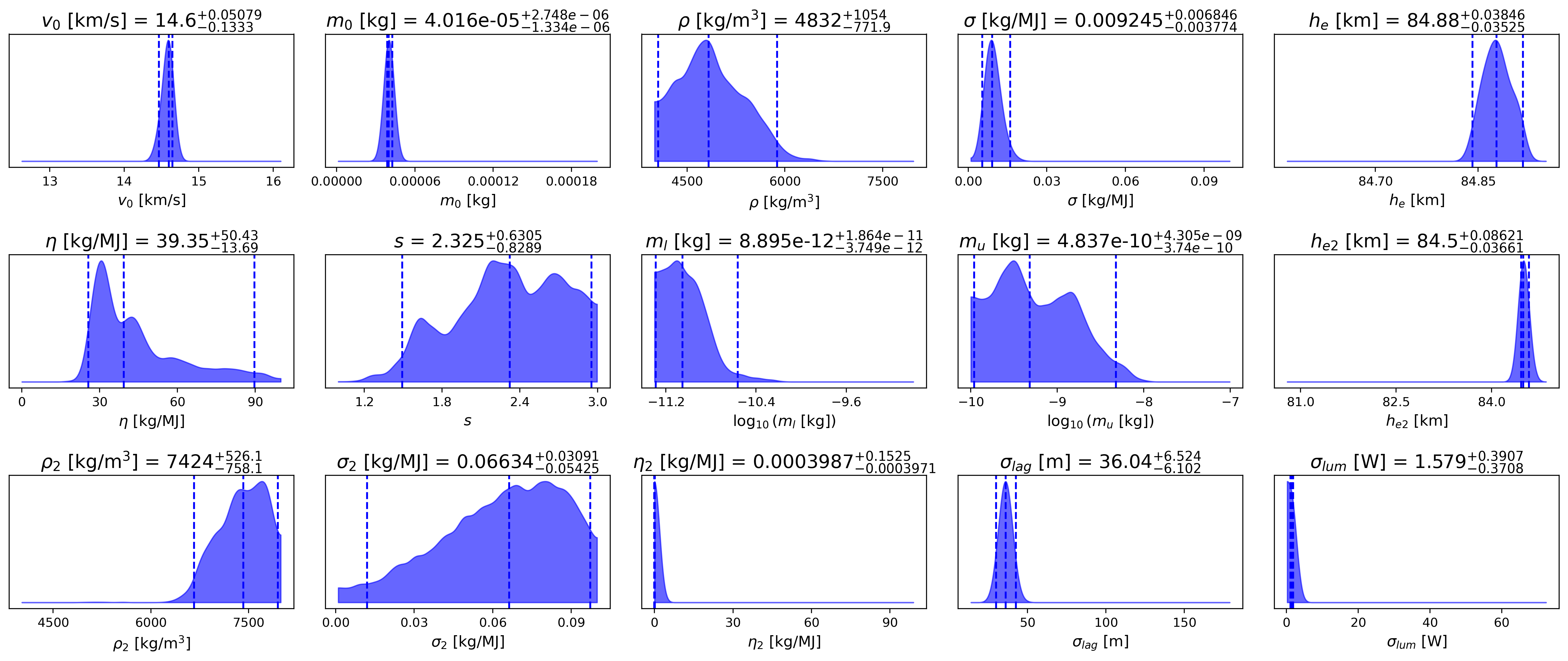}
\caption{Individual posterior distributions for meteor \texttt{20200818\_050224} with luminous efficiency $\tau=0.3\%$.}
\label{fig:posterior-20200818-050224}
\end{figure}

\begin{figure}[htbp]
\centering
\includegraphics[width=\linewidth]{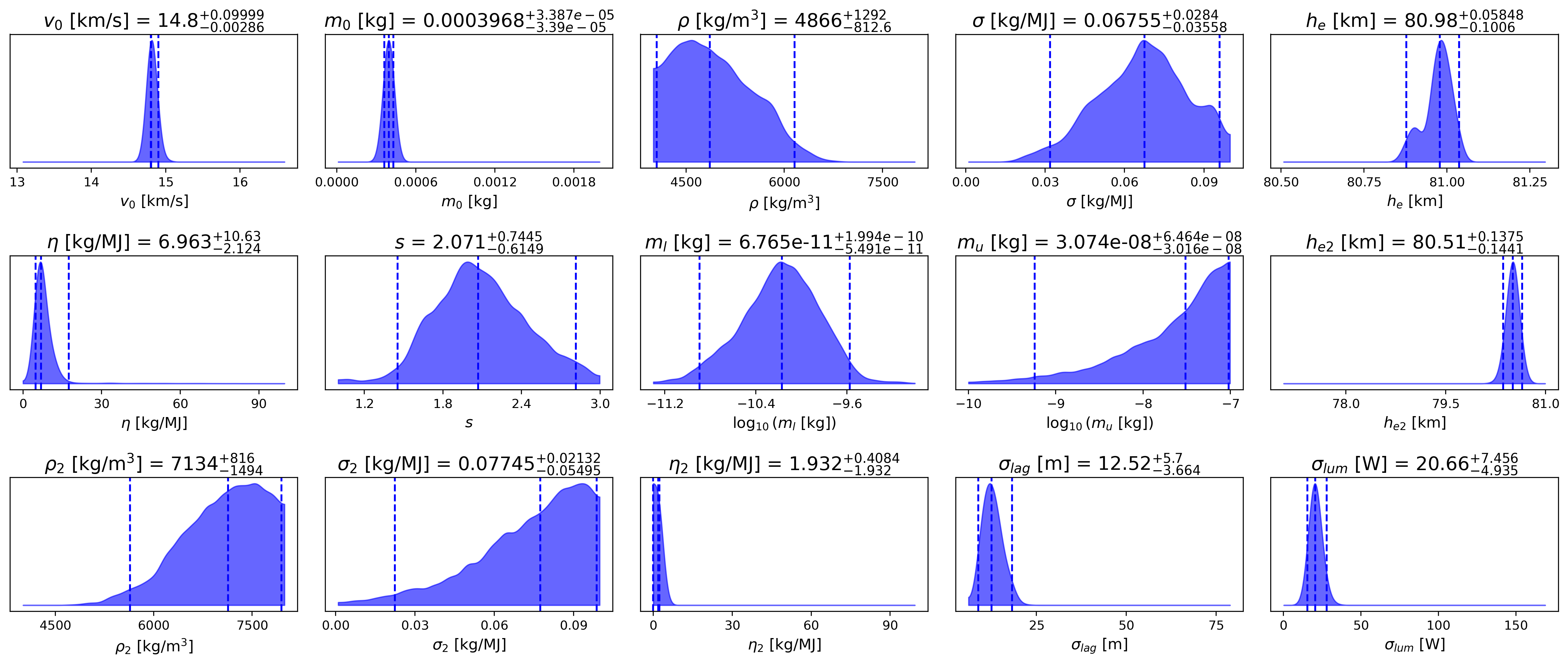}
\caption{Individual posterior distributions for meteor \texttt{20200819\_045737} with luminous efficiency $\tau=0.08\%$.}
\label{fig:posterior-20200819-045737}
\end{figure}

\begin{figure}[htbp]
\centering
\includegraphics[width=\linewidth]{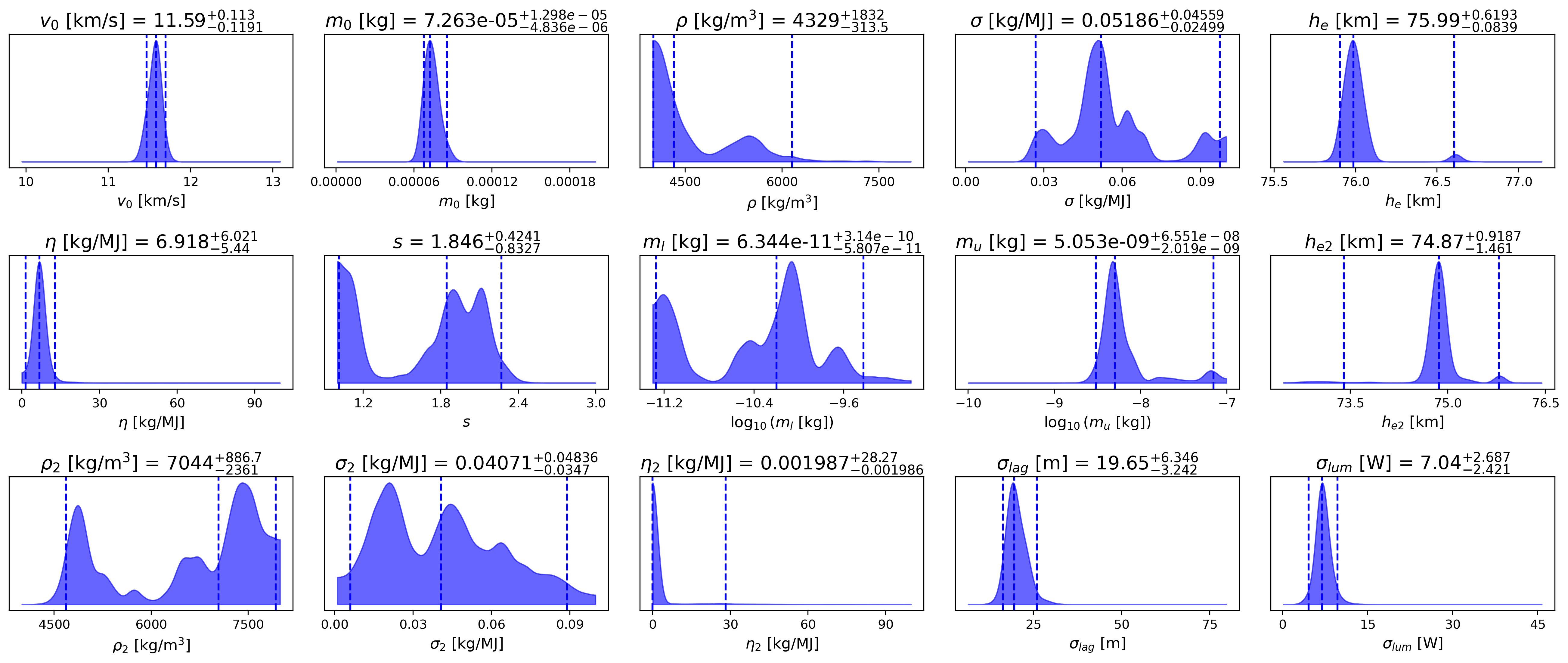}
\caption{Individual posterior distributions for meteor \texttt{20201012\_071622} with luminous efficiency $\tau=0.3\%$.}
\label{fig:posterior-20201012-071622}
\end{figure}

\begin{figure}[htbp]
\centering
\includegraphics[width=\linewidth]{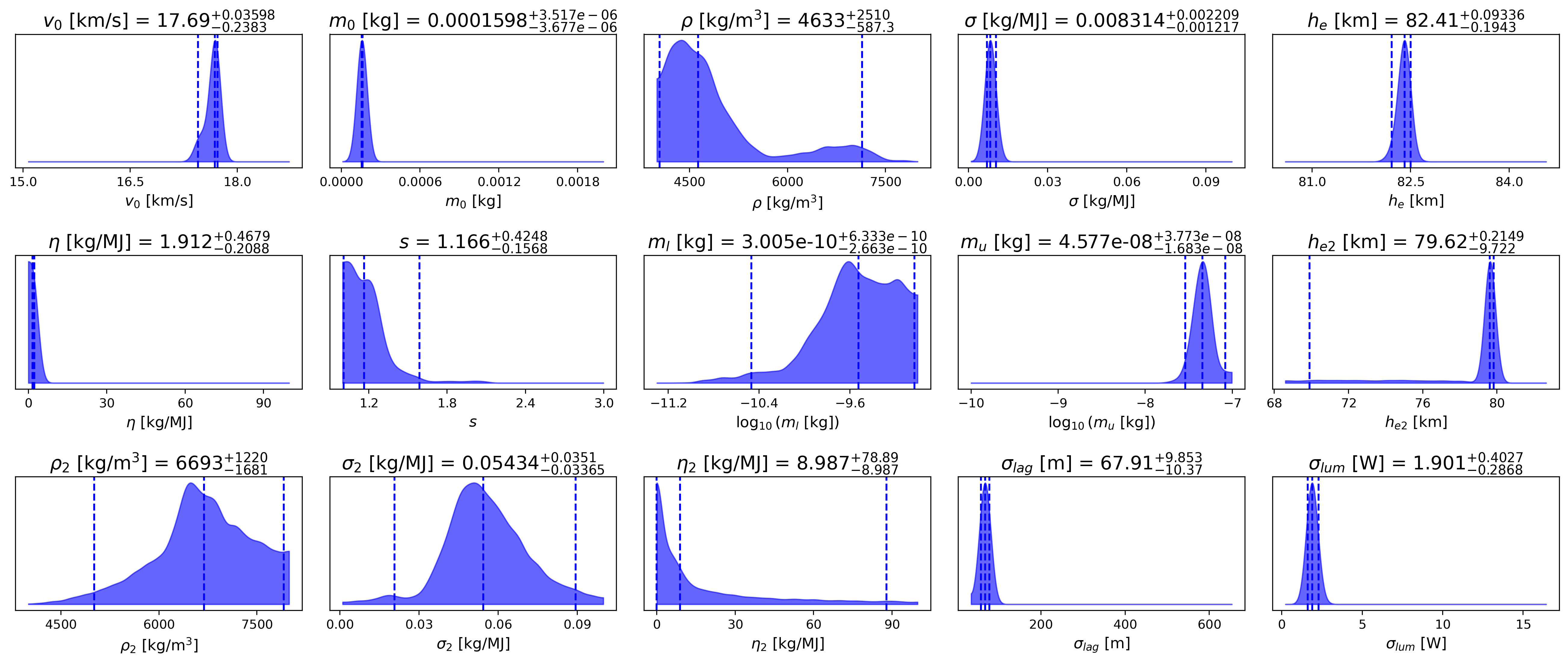}
\caption{Individual posterior distributions for meteor \texttt{20210314\_052208} with luminous efficiency $\tau=0.08\%$.}
\label{fig:posterior-20210314-052208}
\end{figure}

\begin{figure}[htbp]
\centering
\includegraphics[width=\linewidth]{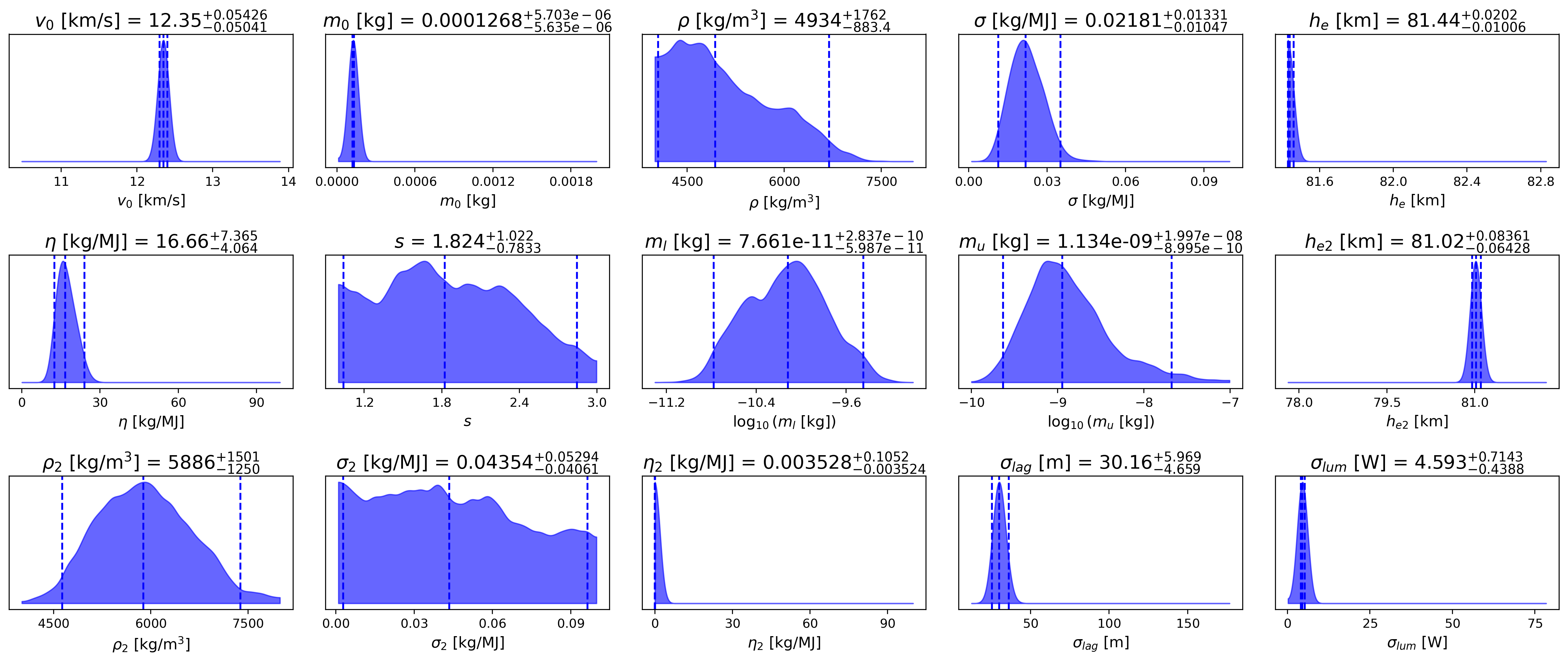}
\caption{Individual posterior distributions for meteor \texttt{20210704\_080241} with luminous efficiency $\tau=0.3\%$.}
\label{fig:posterior-20210704-080241}
\end{figure}

\begin{figure}[htbp]
\centering
\includegraphics[width=\linewidth]{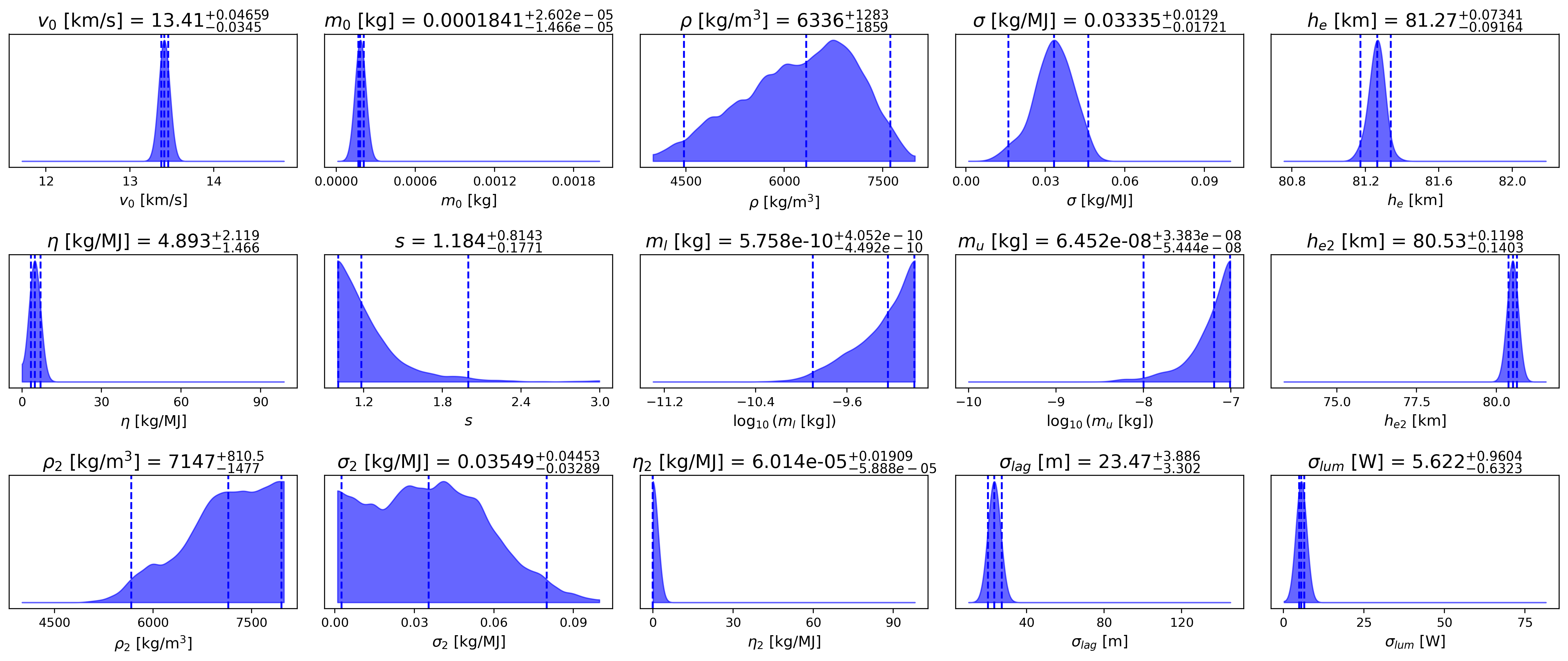}
\caption{Individual posterior distributions for meteor \texttt{20210813\_022604} with luminous efficiency $\tau=0.3\%$.}
\label{fig:posterior-20210813-022604}
\end{figure}

\begin{figure}[htbp]
\centering
\includegraphics[width=\linewidth]{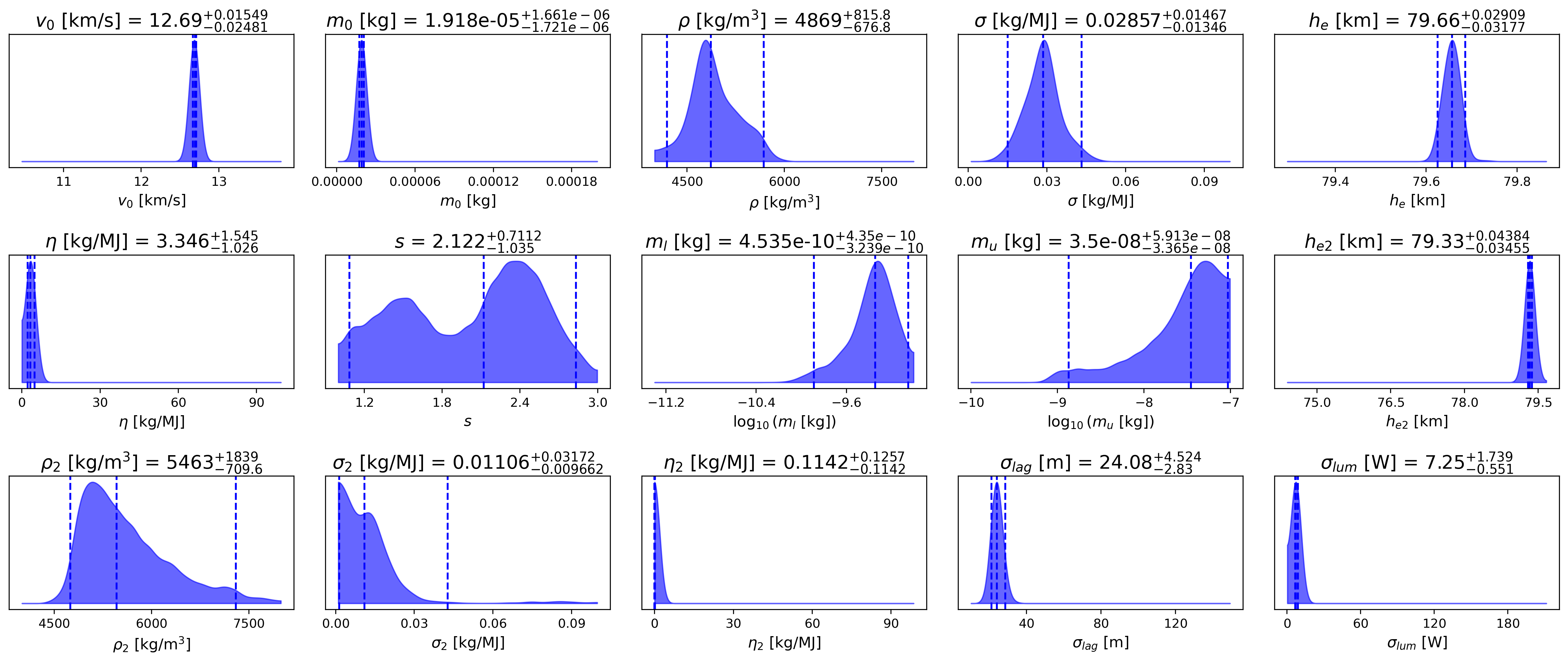}
\caption{Individual posterior distributions for meteor \texttt{20230720\_025144} with luminous efficiency $\tau=3\%$.}
\label{fig:posterior-20230720-025144}
\end{figure}

\begin{figure}[htbp]
\centering
\includegraphics[width=\linewidth]{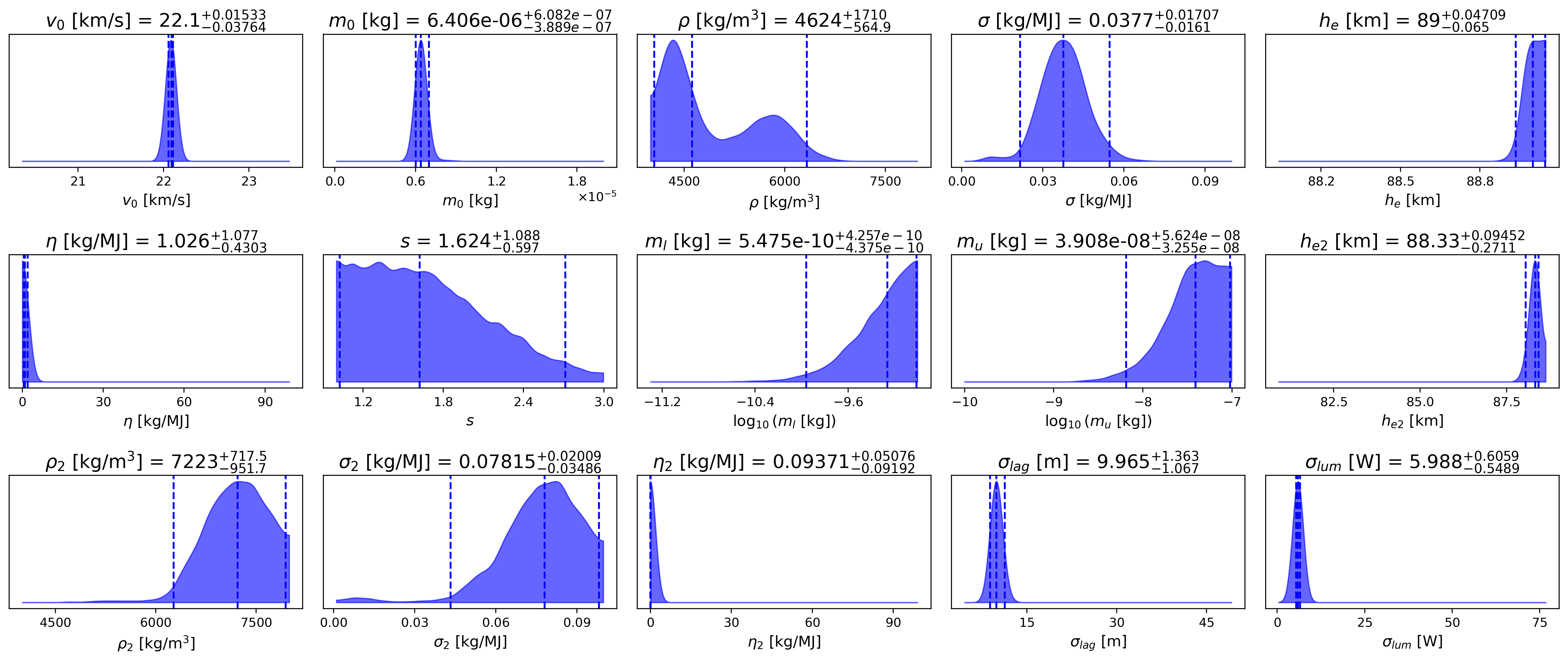}
\caption{Individual posterior distributions for meteor \texttt{20230919\_034159} with luminous efficiency $\tau=3\%$.}
\label{fig:posterior-20230919-034159}
\end{figure}

\begin{figure}[htbp]
\centering
\includegraphics[width=\linewidth]{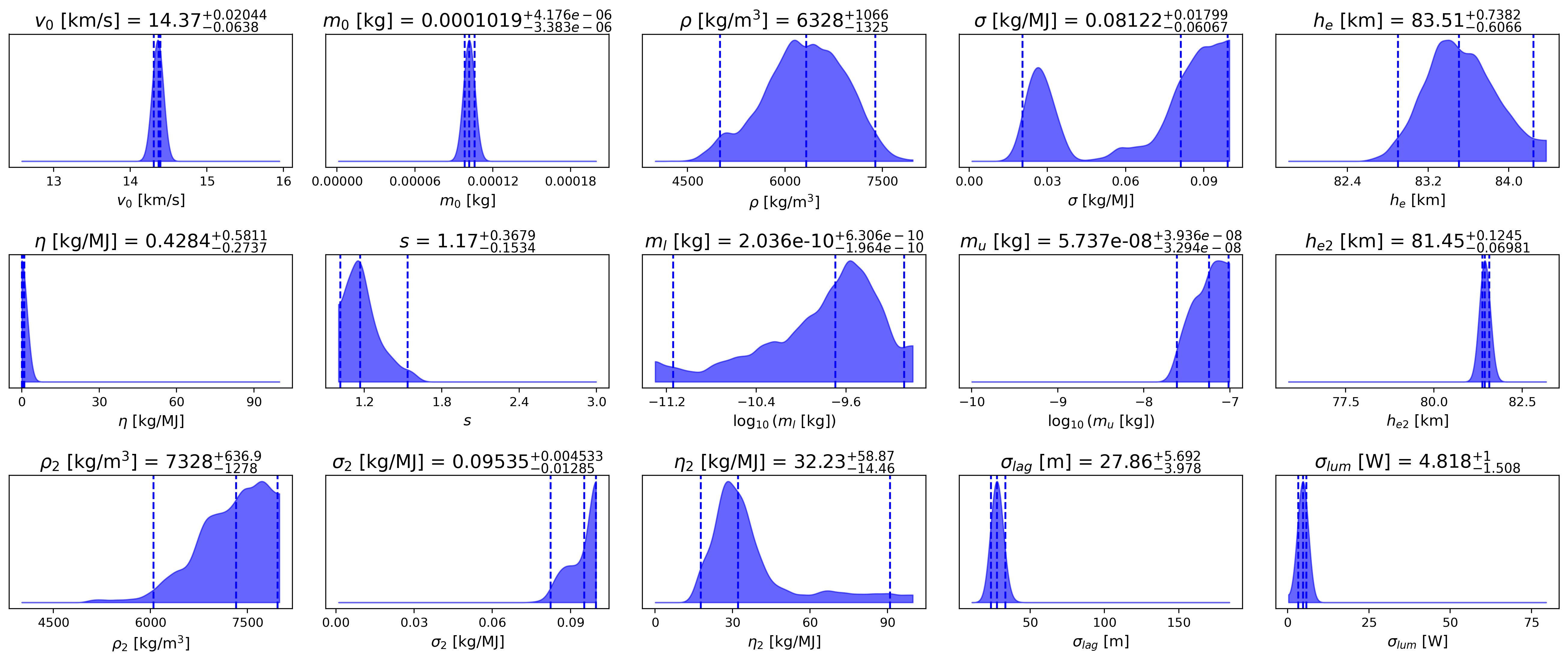}
\caption{Individual posterior distributions for meteor \texttt{20231215\_003736} with luminous efficiency $\tau\sim0.3\%$.}
\label{fig:posterior-20231215-003736}
\end{figure}

\begin{figure}[htbp]
\centering
\includegraphics[width=\linewidth]{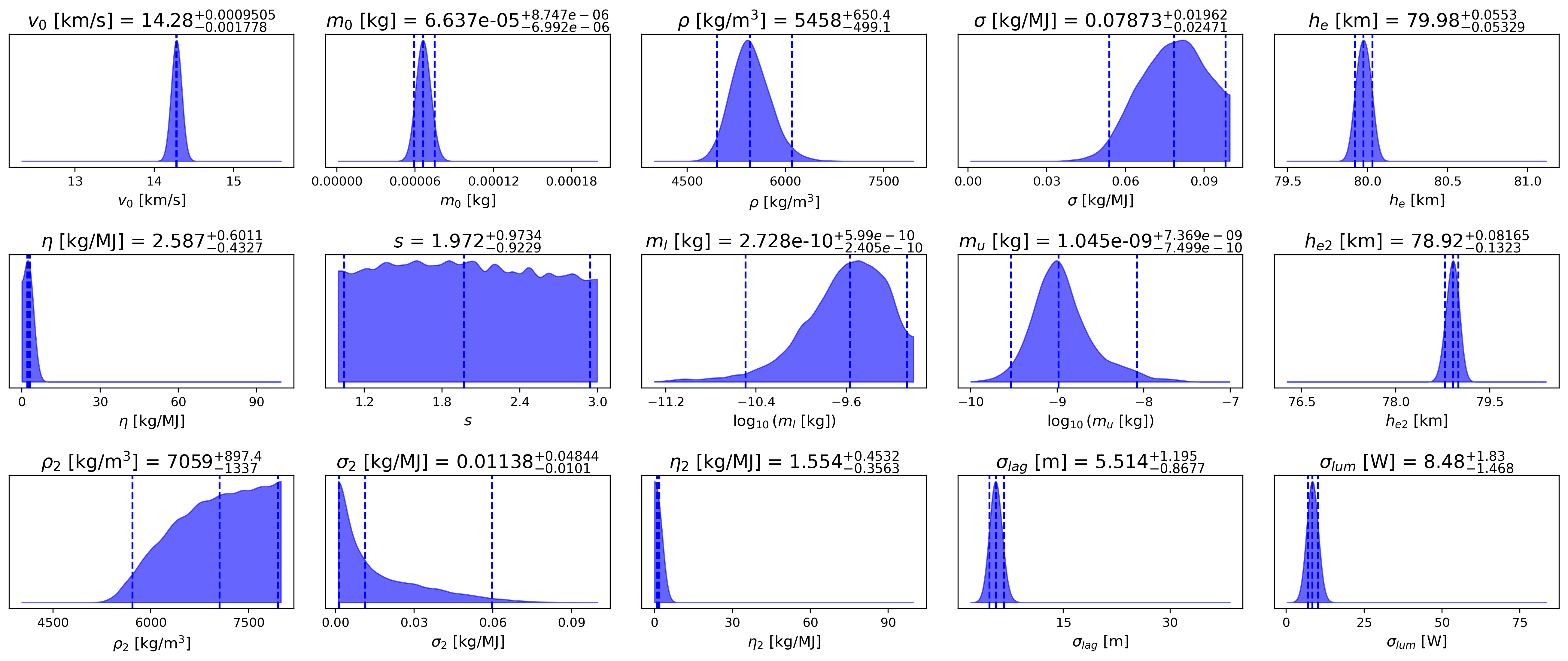}
\caption{Individual posterior distributions for meteor \texttt{20240503\_032805} with luminous efficiency $\tau=0.3\%$.}
\label{fig:posterior-20240503-032805}
\end{figure}

\begin{figure}[htbp]
\centering
\includegraphics[width=\linewidth]{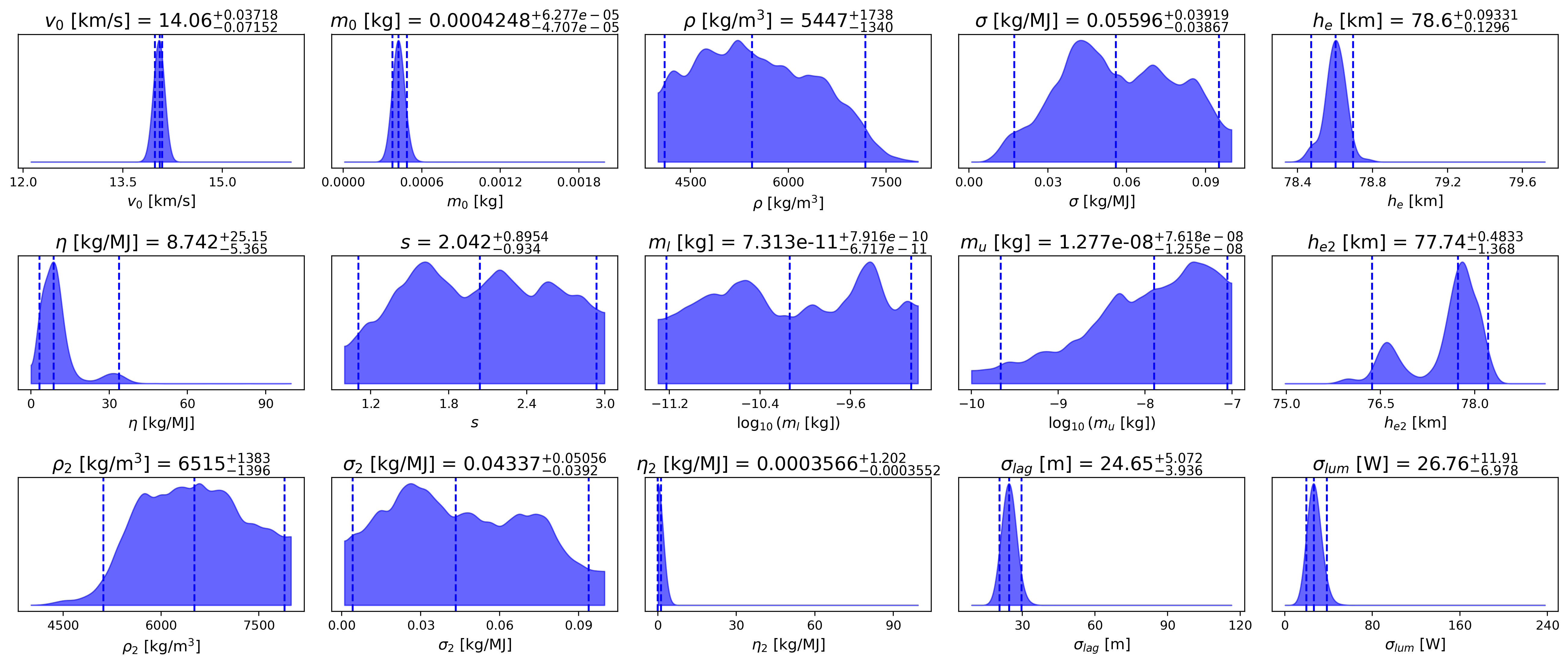}
\caption{Individual posterior distributions for meteor \texttt{20240712\_032806} with luminous efficiency $\tau=0.08\%$.}
\label{fig:posterior-20240712-032806}
\end{figure}

\begin{figure}[htbp]
\centering
\includegraphics[width=\linewidth]{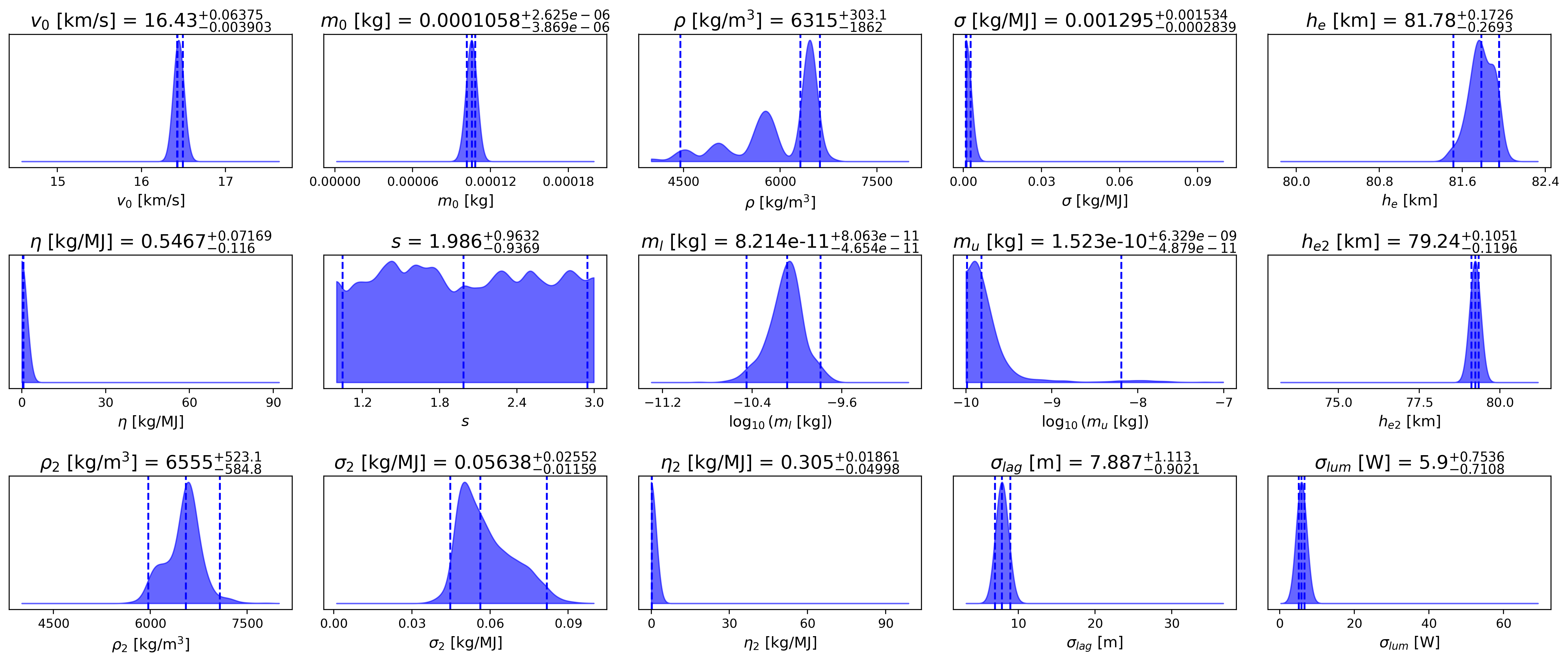}
\caption{Individual posterior distributions for meteor \texttt{20240713\_031407} with luminous efficiency $\tau=0.3\%$.}
\label{fig:posterior-20240713-031407}
\end{figure}

\begin{figure}[htbp]
\centering
\includegraphics[width=\linewidth]{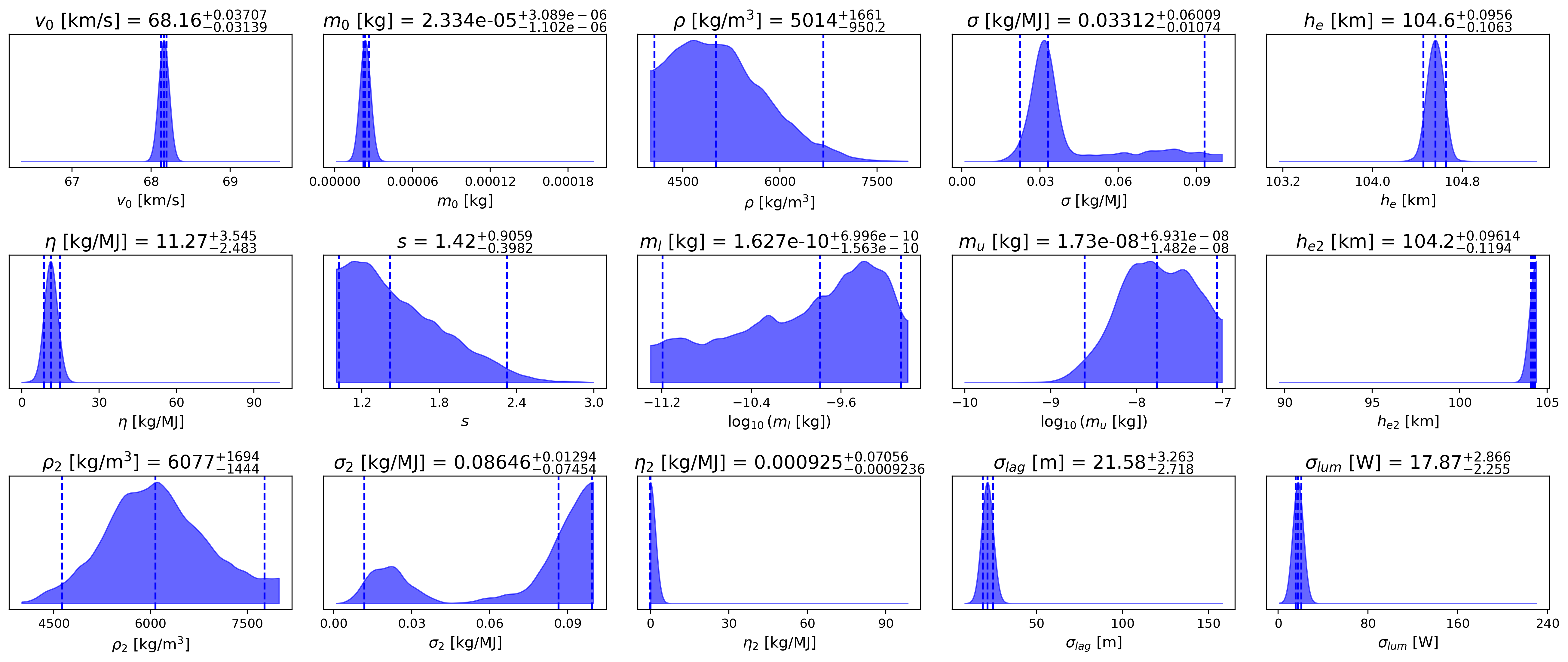}
\caption{Individual posterior distributions for meteor \texttt{20251114\_090102} with luminous efficiency $\tau=0.08\%$.}
\label{fig:posterior-20251114-090102}
\end{figure}

\begin{figure}%[htbp]
\centering
\includegraphics[width=0.30\linewidth]{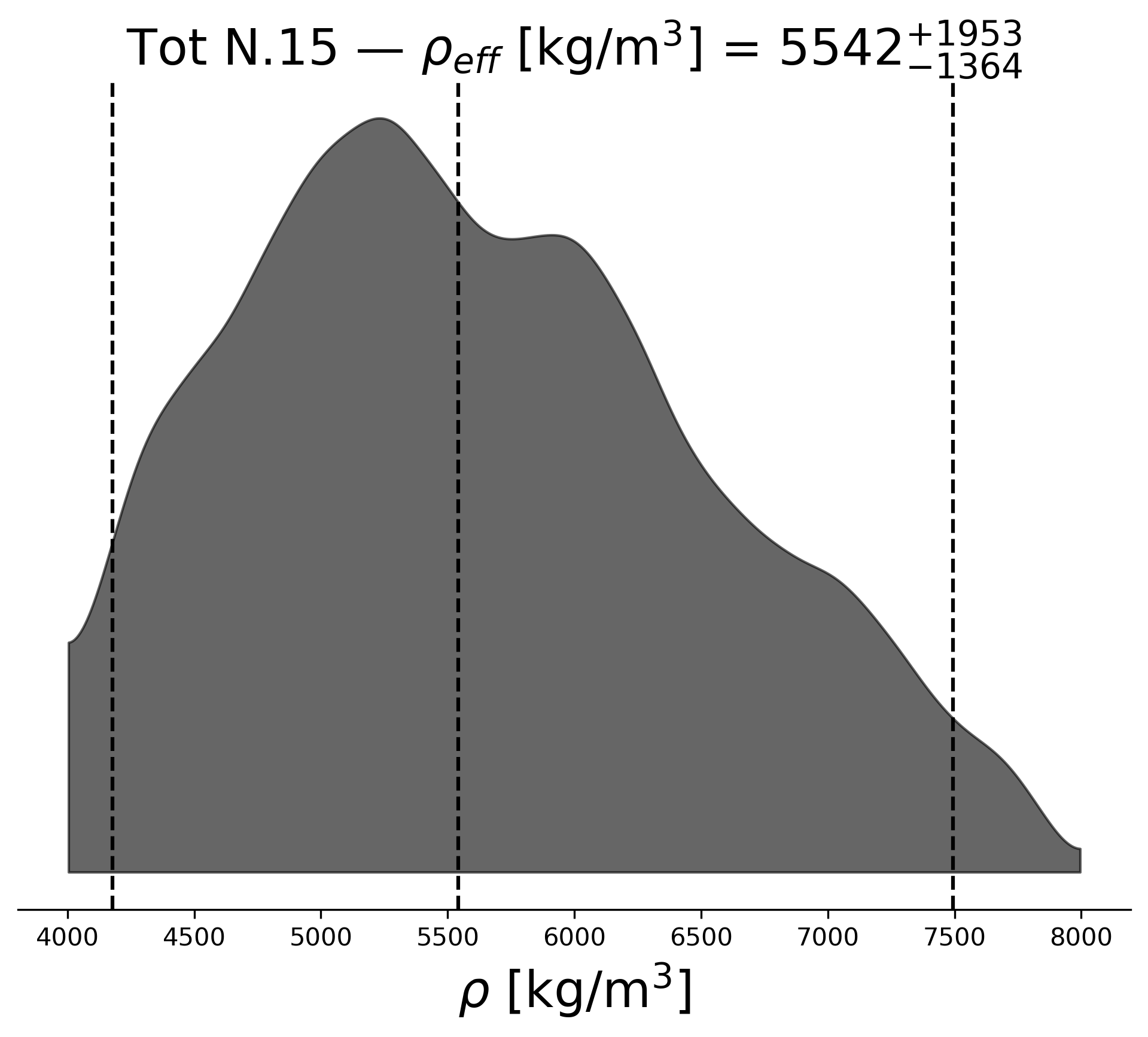}
\includegraphics[width=0.30\linewidth]{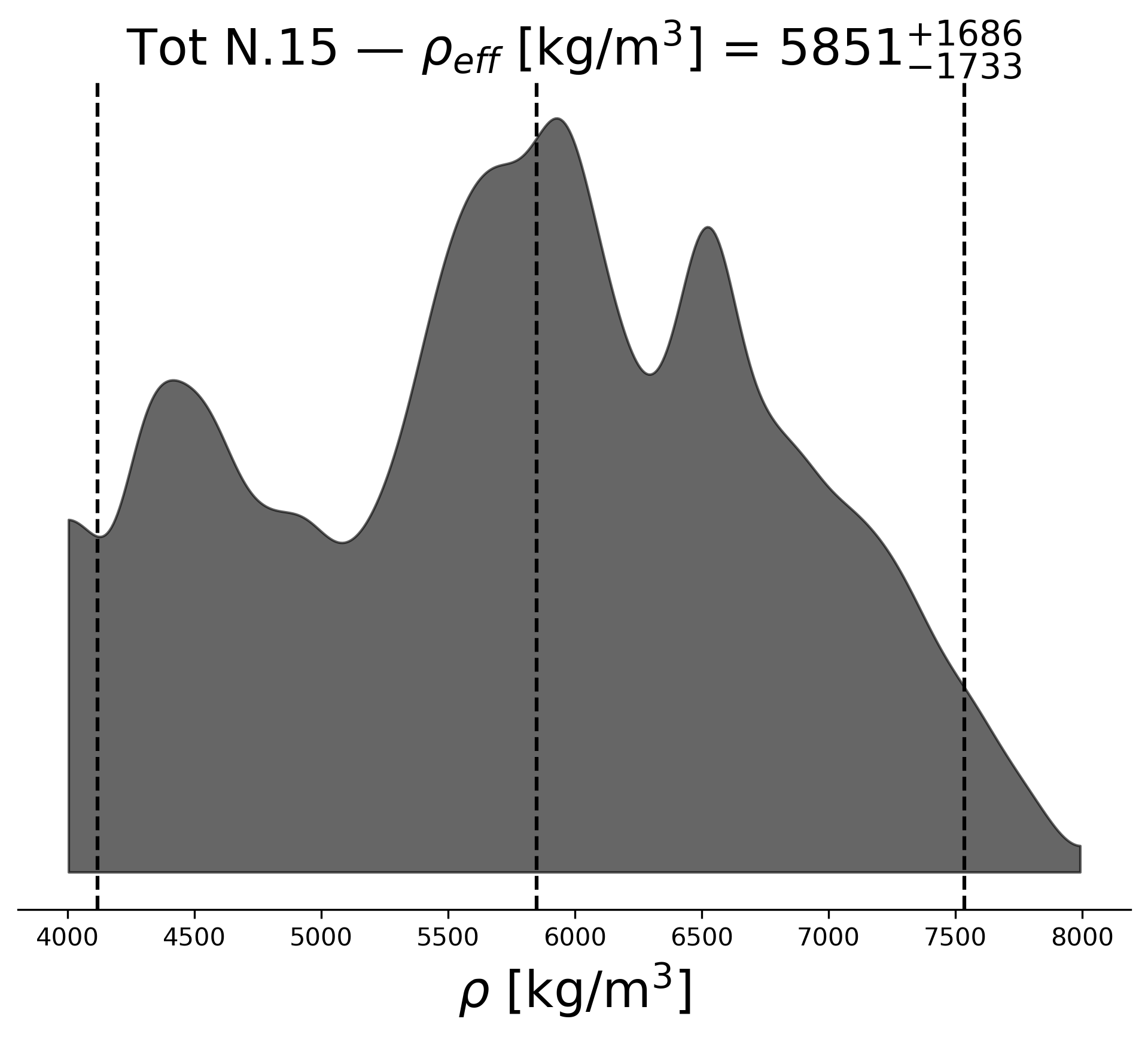}
\includegraphics[width=0.30\linewidth]{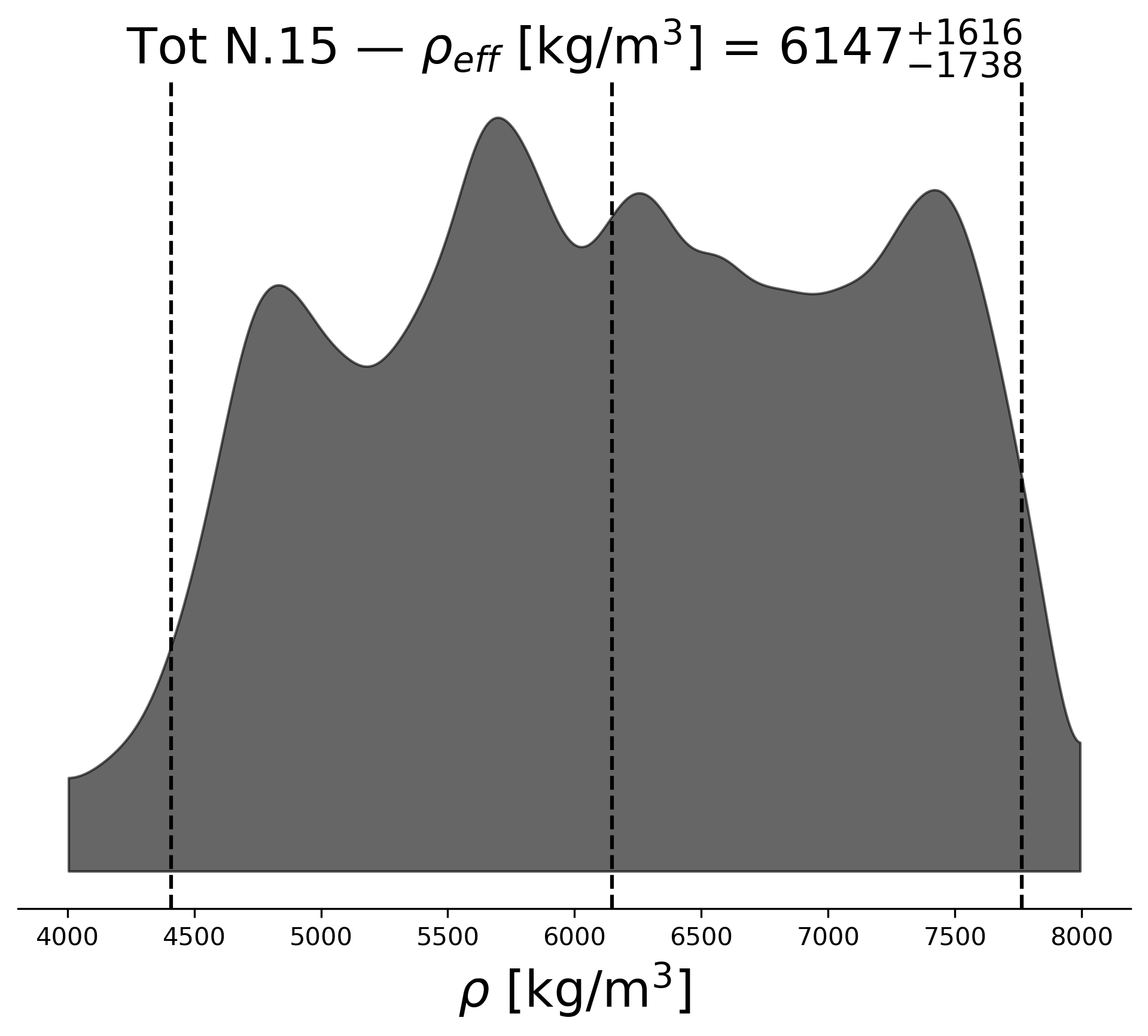}
\caption{Mass-weighted effective bulk-density distributions obtained when all 15 meteors are modeled using the three fixed luminous-efficiency hypotheses $\tau=0.08\%$, $\tau=0.3\%$, and $\tau=3\%$, respectively. The model structure and density priors are unchanged between the three runs. The distributions strongly overlap, showing that the inferred density changes much less than the inferred mass as luminous efficiency is varied.}
\label{fig:density-3LumEff}
\end{figure}

% Copy/paste for multiples of each file type as needed.

% \begin{figure}
% \noindent\includegraphics[width=\linewidth]{Iron_compare_tau_runs.png}
% \caption{Posterior distributions and the 95\% Credible interval with the median value as a dot of the same color for each of the 3 luminous efficiency used.}
% \label{fig:confront_tau}
% \end{figure}

\begin{figure}%[htbp]
\centering
\includegraphics[width=0.95\linewidth]{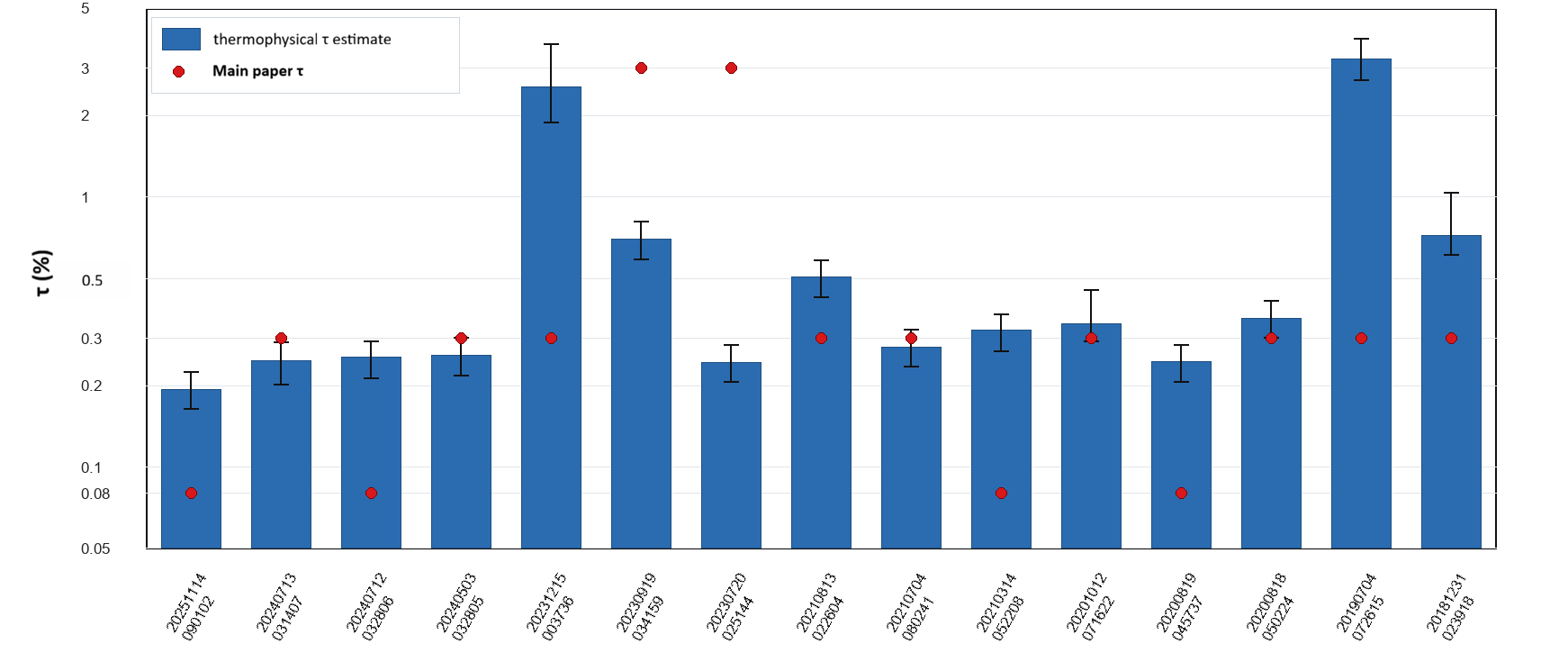}
\caption{Comparison between the event-specific luminous efficiencies obtained using the continuous thermophysical model for iron and the discrete values (0.08\%, 0.3\%, 3\%) using temperature and energy admissibility criteria adopted in the principal analysis. The blue bars show the continuous thermophysical estimates, $\tau\sb{\mathrm{Fe}}$, while the red points show the luminous efficiencies selected from the three hypotheses $\tau=0.08\%$, $\tau=0.3\%$, and $\tau=3\%$ using the temperature and energy admissibility criteria described in the main text.}
\label{fig:tau-energy-comparison}
\end{figure}

\begin{figure}%[htbp]
\centering
\includegraphics[width=0.85\linewidth]{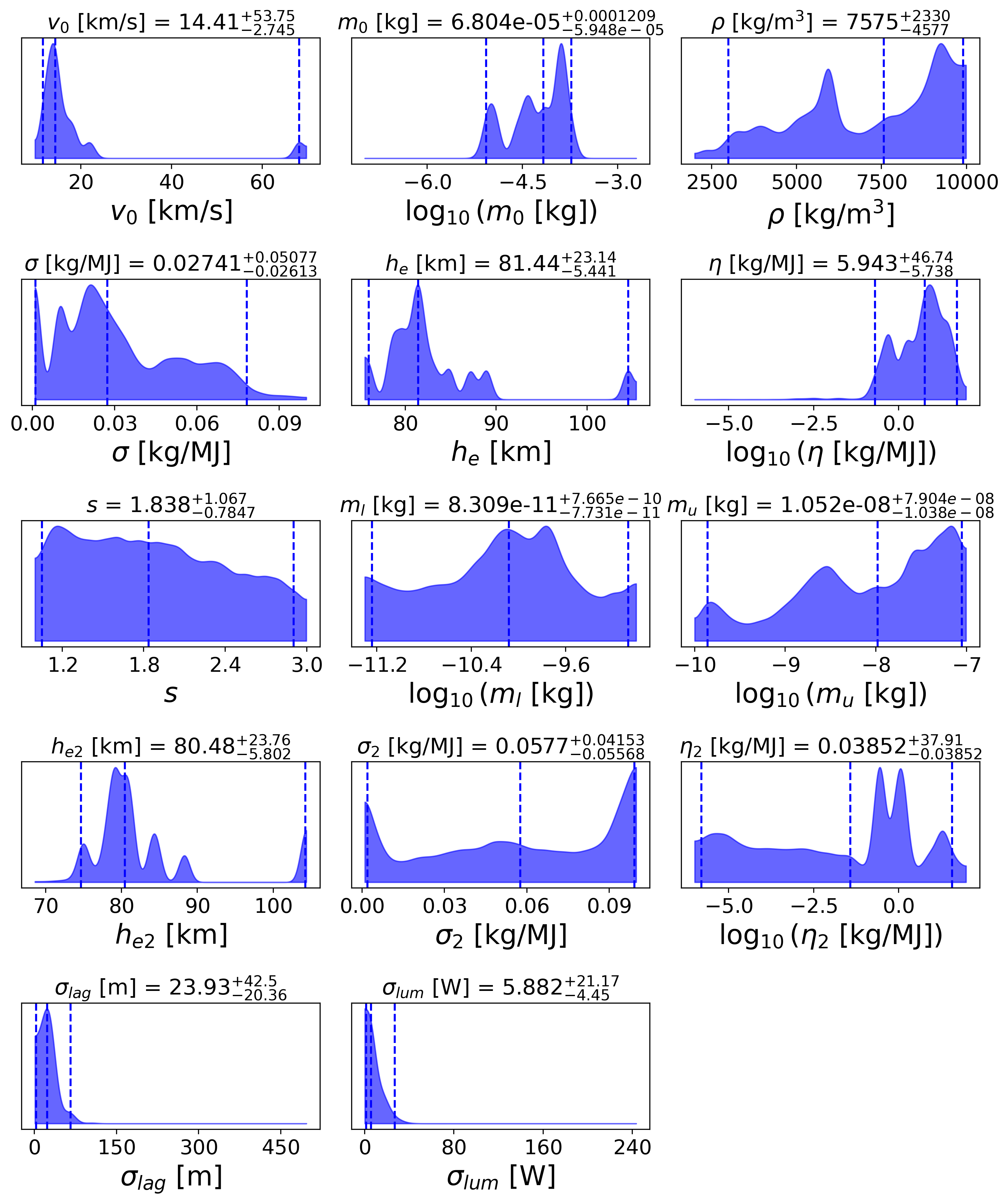}
\caption{Combined posterior distributions for all 15 iron-rich meteoroid candidates using the event-specific continuous luminous efficiencies, a uniform bulk-density prior from $2000$ to $10000~\mathrm{kg\,m^{-3}}$, and a single effective bulk density throughout the trajectory. Dashed lines mark the 2.5th percentile, median, and 97.5th percentile, and the values above each panel report the median and $95\%$ credible interval.}
\label{fig:posteriordistribwide}
\end{figure}

%  Dashed lines mark the 2.5th percentile, median, and 97.5th percentile, and the values above each panel report the median and $95\%$ credible interval.

\begin{sidewaystable*}
\centering
\scriptsize
\renewcommand{\arraystretch}{1.9}
\setlength{\tabcolsep}{3pt}
\caption{A summary of the broad prior range and singe density of meteors posterior with the estimated median values and 95\% credible intervals.}
\label{tab:phys_validation_broadpriortable}
\resizebox{\textwidth}{!}{%
\begin{tabular}{lcccccccccccccc}
\hline
Meteor & $v_0$ [km/s] & $m_0$ [kg] & $\rho$ [kg/m$^3$] & $\sigma$ [kg/MJ] & $h_e$ [km] & $\eta$ [kg/MJ] & $s$ & $m_{l}$ [kg] & $m_{u}$ [kg] & $h_{e2}$ [km] & $\sigma_{2}$ [kg/MJ] & $\eta_{2}$ [kg/MJ] & $\sigma_{lag}$ [m] & $\sigma_{lum}$ [W]\\
\hline
20181231\_023918 & $13.37_{-0.15}^{+0.16}$ & $4.73e-05_{-4.89e-06}^{+3.48e-06}$ & $5595_{-2105}^{+3979}$ & $0.0516_{-0.0329}^{+0.0152}$ & $78.57_{-0.15}^{+1.27}$ & $6.08_{-6.07}^{+3.88}$ & $1.70_{-0.65}^{+1.07}$ & $1.98e-10_{-1.89e-10}^{+7.55e-10}$ & $1.3e-08_{-1.04e-08}^{+7.16e-08}$ & $76.16_{-2.06}^{+2.37}$ & $0.0541_{-0.0488}^{+0.0437}$ & $0.464_{-0.464}^{+42.8}$ & $34.2_{-6.4}^{+9.65}$ & $7.05_{-1.61}^{+2.08}$\\
20190704\_072615 & $18.61_{-0.03}^{+0.06}$ & $8.94e-06_{-1.84e-06}^{+2.56e-06}$ & $9396_{-1705}^{+577}$ & $0.0209_{-0.007}^{+0.0126}$ & $87.21_{-0.28}^{+0.27}$ & $0.485_{-0.136}^{+0.153}$ & $1.88_{-0.80}^{+1.03}$ & $3.4e-11_{-2.81e-11}^{+1.35e-10}$ & $3.23e-09_{-2.96e-09}^{+7.52e-08}$ & $84.01_{-0.21}^{+0.22}$ & $0.00302_{-0.00193}^{+0.00598}$ & $5.59e-05_{-5.46e-05}^{+0.00356}$ & $26.7_{-4.48}^{+6.58}$ & $4.53_{-0.781}^{+1.25}$\\
20200818\_050224 & $14.37_{-0.01}^{+0.11}$ & $3.47e-05_{-1.56e-06}^{+1.11e-06}$ & $5688_{-948}^{+1761}$ & $0.0117_{-0.0042}^{+0.00607}$ & $84.87_{-0.04}^{+0.03}$ & $47.2_{-15.8}^{+21.2}$ & $1.86_{-0.38}^{+0.68}$ & $6.67e-12_{-1.6e-12}^{+5.62e-12}$ & $1.15e-09_{-1.04e-09}^{+1.13e-08}$ & $84.67_{-0.12}^{+0.04}$ & $0.0883_{-0.0377}^{+0.0112}$ & $0.255_{-0.229}^{+0.0571}$ & $37.7_{-6.23}^{+6.83}$ & $1.49_{-0.259}^{+0.298}$\\
20200819\_045737 & $14.82_{-0.01}^{+0.00}$ & $0.000128_{-1.18e-05}^{+2.51e-05}$ & $9179_{-1674}^{+778}$ & $0.0483_{-0.0221}^{+0.0245}$ & $80.92_{-0.06}^{+0.03}$ & $14.4_{-3.54}^{+4.22}$ & $2.60_{-0.88}^{+0.38}$ & $2.39e-11_{-1.8e-11}^{+8.23e-11}$ & $7.54e-09_{-7.39e-09}^{+8.2e-08}$ & $80.61_{-0.04}^{+0.05}$ & $0.0269_{-0.0235}^{+0.0385}$ & $1.35_{-0.262}^{+0.275}$ & $11.3_{-2.52}^{+3.05}$ & $17_{-2.93}^{+5.7}$\\
20201012\_071622 & $11.67_{-0.18}^{+0.06}$ & $6.83e-05_{-8.44e-06}^{+5.13e-06}$ & $3204_{-1030}^{+3537}$ & $0.022_{-0.0104}^{+0.0344}$ & $76.03_{-0.13}^{+0.07}$ & $5.39_{-1.53}^{+5.79}$ & $2.67_{-1.12}^{+0.29}$ & $6.61e-11_{-4.87e-11}^{+1.6e-10}$ & $2.83e-09_{-2.18e-09}^{+7.05e-08}$ & $75.01_{-0.18}^{+0.14}$ & $0.0407_{-0.0346}^{+0.0196}$ & $0.00404_{-0.00404}^{+0.126}$ & $19.8_{-2.8}^{+4.41}$ & $8.17_{-1.44}^{+2.75}$\\
20210314\_052208 & $17.72_{-0.18}^{+0.13}$ & $3.94e-05_{-1.28e-06}^{+8.77e-07}$ & $5885_{-1262}^{+3682}$ & $0.00977_{-0.00304}^{+0.00186}$ & $82.23_{-0.22}^{+0.61}$ & $1.43_{-0.171}^{+0.382}$ & $1.17_{-0.15}^{+0.91}$ & $5.9e-11_{-4.92e-11}^{+8.84e-10}$ & $5.96e-08_{-5.06e-08}^{+3.56e-08}$ & $79.48_{-9.24}^{+0.85}$ & $0.0642_{-0.0557}^{+0.0331}$ & $7.29_{-7.29}^{+77.7}$ & $64.7_{-9.21}^{+40.9}$ & $1.96_{-0.58}^{+0.384}$\\
20210704\_080241 & $12.28_{-0.04}^{+0.05}$ & $0.000135_{-6.73e-06}^{+9.12e-06}$ & $8046_{-2804}^{+1823}$ & $0.0267_{-0.0164}^{+0.0244}$ & $81.44_{-0.01}^{+0.02}$ & $24.7_{-8.57}^{+6.11}$ & $1.84_{-0.75}^{+1.08}$ & $2.44e-11_{-1.87e-11}^{+1.12e-10}$ & $5.18e-09_{-4.95e-09}^{+7.59e-08}$ & $81.01_{-0.05}^{+0.07}$ & $0.0718_{-0.0599}^{+0.0269}$ & $9.97e-05_{-9.85e-05}^{+0.0552}$ & $32_{-5.75}^{+7.32}$ & $6_{-0.589}^{+1.37}$\\
20210813\_022604 & $13.41_{-0.02}^{+0.08}$ & $0.000111_{-9.15e-06}^{+2.55e-05}$ & $8679_{-3853}^{+1258}$ & $0.0346_{-0.0148}^{+0.0288}$ & $81.27_{-0.11}^{+0.10}$ & $4.69_{-2.24}^{+1.9}$ & $1.22_{-0.21}^{+0.78}$ & $4.33e-10_{-3.83e-10}^{+5.37e-10}$ & $4.85e-08_{-4.06e-08}^{+4.95e-08}$ & $80.48_{-0.12}^{+0.17}$ & $0.0221_{-0.0205}^{+0.0549}$ & $0.000584_{-0.000582}^{+0.0532}$ & $22.9_{-3.03}^{+4.61}$ & $5.62_{-0.522}^{+0.925}$\\
20230720\_025144 & $12.41_{-0.02}^{+0.02}$ & $0.000188_{-4.85e-06}^{+4.48e-06}$ & $9223_{-430}^{+490}$ & $0.0223_{-0.00625}^{+0.00829}$ & $79.57_{-0.03}^{+0.01}$ & $29.3_{-2.14}^{+3.16}$ & $2.35_{-0.40}^{+0.34}$ & $1.93e-10_{-8.3e-11}^{+1.64e-10}$ & $2.64e-09_{-1.66e-09}^{+3.66e-09}$ & $79.19_{-0.03}^{+0.02}$ & $0.0969_{-0.00737}^{+0.00303}$ & $4.61e-06_{-3.51e-06}^{+2.52e-05}$ & $24.7_{-1.72}^{+2.98}$ & $3.98_{-0.367}^{+0.412}$\\
20230919\_034159 & $21.96_{-0.01}^{+0.04}$ & $2.54e-05_{-6.9e-07}^{+1.67e-06}$ & $8516_{-2786}^{+1418}$ & $0.0228_{-0.012}^{+0.0278}$ & $88.95_{-0.09}^{+0.09}$ & $9.31_{-7.62}^{+3.01}$ & $1.46_{-0.42}^{+1.08}$ & $2.34e-10_{-2.14e-10}^{+6.95e-10}$ & $3.1e-08_{-2.77e-08}^{+6.21e-08}$ & $88.35_{-0.38}^{+0.10}$ & $0.08_{-0.0621}^{+0.0189}$ & $5.26e-05_{-5.14e-05}^{+0.343}$ & $10.2_{-1.19}^{+1.38}$ & $5.7_{-0.576}^{+0.805}$\\
20231215\_003736 & $14.43_{-0.02}^{+0.03}$ & $1.22e-05_{-3.62e-07}^{+6.12e-07}$ & $9056_{-1603}^{+916}$ & $0.0626_{-0.0173}^{+0.0284}$ & $83.27_{-0.55}^{+0.82}$ & $0.246_{-0.218}^{+0.143}$ & $1.37_{-0.25}^{+0.28}$ & $1.86e-10_{-1.34e-10}^{+3.88e-10}$ & $4.15e-08_{-1.87e-08}^{+4.39e-08}$ & $81.43_{-0.06}^{+0.12}$ & $0.0963_{-0.00769}^{+0.00357}$ & $21.7_{-10.3}^{+56.2}$ & $31_{-5.53}^{+7.65}$ & $4.21_{-0.469}^{+1.15}$\\
20240503\_032805 & $14.42_{-0.09}^{+0.03}$ & $7.58e-05_{-8.81e-06}^{+8.86e-06}$ & $4066_{-722}^{+1464}$ & $0.0714_{-0.0156}^{+0.0165}$ & $79.98_{-0.11}^{+0.15}$ & $2.14_{-0.662}^{+0.933}$ & $1.95_{-0.41}^{+0.42}$ & $1.21e-10_{-6.91e-11}^{+1.87e-10}$ & $4.08e-08_{-3.42e-08}^{+5.27e-08}$ & $78.84_{-0.29}^{+0.27}$ & $0.0371_{-0.0201}^{+0.0355}$ & $0.984_{-0.28}^{+0.595}$ & $3.64_{-0.398}^{+0.418}$ & $12.7_{-2.05}^{+5.49}$\\
20240712\_032806 & $14.10_{-0.11}^{+0.19}$ & $0.000135_{-1.48e-05}^{+1.86e-05}$ & $7255_{-4329}^{+2543}$ & $0.0498_{-0.0256}^{+0.0429}$ & $78.60_{-0.10}^{+0.08}$ & $7.51_{-4.69}^{+53}$ & $1.75_{-0.65}^{+1.17}$ & $7.56e-11_{-6.96e-11}^{+7.94e-10}$ & $5.71e-09_{-5.23e-09}^{+6.37e-08}$ & $77.96_{-0.44}^{+0.28}$ & $0.0461_{-0.0435}^{+0.0509}$ & $0.176_{-0.176}^{+1.27}$ & $23.9_{-3.15}^{+5.79}$ & $25.5_{-6.67}^{+11.8}$\\
20240713\_031407 & $16.43_{-0.02}^{+0.02}$ & $0.000127_{-3.82e-06}^{+3.59e-06}$ & $5953_{-525}^{+607}$ & $0.0014_{-0.000389}^{+0.00146}$ & $81.68_{-0.18}^{+0.16}$ & $0.586_{-0.0566}^{+0.0773}$ & $1.98_{-0.93}^{+0.97}$ & $7.4e-11_{-4.46e-11}^{+4.71e-11}$ & $1.65e-10_{-5.63e-11}^{+6.09e-10}$ & $79.19_{-0.08}^{+0.15}$ & $0.0579_{-0.0163}^{+0.0266}$ & $0.3_{-0.0341}^{+0.0255}$ & $7.92_{-0.837}^{+1.07}$ & $5.82_{-0.605}^{+0.807}$\\
20251114\_090102 & $68.16_{-0.02}^{+0.07}$ & $9.54e-06_{-4.08e-07}^{+4.47e-06}$ & $8569_{-5584}^{+1330}$ & $0.0299_{-0.0139}^{+0.0446}$ & $104.56_{-0.08}^{+0.09}$ & $11.2_{-6.02}^{+2.01}$ & $1.93_{-0.80}^{+0.89}$ & $9.89e-11_{-9.06e-11}^{+2.75e-10}$ & $9.32e-09_{-8.62e-09}^{+7.71e-08}$ & $104.22_{-0.12}^{+0.09}$ & $0.0825_{-0.0787}^{+0.0164}$ & $0.000329_{-0.000328}^{+0.0419}$ & $21.6_{-2.88}^{+3.5}$ & $17.4_{-2.22}^{+2.79}$\\
\hline
\end{tabular}}
\end{sidewaystable*}

\clearpage
\endgroup

%Reference citation instructions and examples:
%
% Please use ONLY \cite and \citeA for reference citations.
% \cite for parenthetical references
% ...as shown in recent studies (Simpson et al., 2019)
% \citeA for in-text citations
% ...Simpson et al. (2019) have shown...
%
%
%...as shown by \citeA{jskilby}.
%...as shown by \citeA{lewin76}, \citeA{carson86}, \citeA{bartoldy02}, and \citeA{rinaldi03}.
%...has been shown \cite{jskilbye}.
%...has been shown \cite{lewin76,carson86,bartoldy02,rinaldi03}.
%... \cite <i.e.>[]{lewin76,carson86,bartoldy02,rinaldi03}.
%...has been shown by \cite <e.g.,>[and others]{lewin76}.
%
% apacite uses < > for prenotes and [ ] for postnotes
% DO NOT use other cite commands (e.g., \citet, \citep, \citeyear, \nocite, \citealp, etc.).
%

\end{document}